\pdfoutput=1
\documentclass[a4paper,UKenglish,cleveref,autoref,thm-restate]{lipics-v2021}

\hideLIPIcs
\nolinenumbers

\usepackage{amsmath,amssymb,mathtools,stmaryrd}
\usepackage{booktabs}
\usepackage{array}
\usepackage{tikz}
\usetikzlibrary{arrows.meta,positioning,fit,calc,decorations.pathreplacing,shapes.geometric}

\newcommand{\FO}{\mathrm{FO}}
\newcommand{\MOD}{\mathrm{MOD}}
\newcommand{\EXPSPACE}{\mathrm{EXPSPACE}}
\newcommand{\EXPTIME}{\mathrm{EXPTIME}}
\newcommand{\PSPACE}{\mathrm{PSPACE}}
\newcommand{\NL}{\mathrm{NL}}
\newcommand{\coNL}{\mathrm{coNL}}
\newcommand{\TOWER}{\mathrm{TOWER}}
\newcommand{\Eram}{\exists^{\mathrm{ram}}}
\newcommand{\Einf}{\exists^{\infty}}
\newcommand{\Eunc}{\exists^{>\aleph_0}}
\newcommand{\DTA}{\mathrm{D}{\uparrow}\mathrm{TA}}
\newcommand{\NFTA}{\mathrm{NFTA}}
\newcommand{\NFA}{\mathrm{NFA}}
\newcommand{\NBA}{\mathrm{NBA}}
\newcommand{\NPTA}{\mathrm{NPTA}}
\newcommand{\dom}{\mathrm{dom}}
\newcommand{\rk}{\mathrm{rk}}
\newcommand{\fv}{\mathrm{fv}}
\newcommand{\val}{\mathrm{val}}
\newcommand{\addr}{\mathrm{addr}}
\newcommand{\bit}{\mathrm{bit}}
\newcommand{\conv}{\otimes}
\newcommand{\pad}{\diamond}
\newcommand{\expk}[1]{\mathrm{exp}_{#1}}
\newcommand{\N}{\mathbb{N}}
\newcommand{\calS}{\mathcal{S}}
\newcommand{\calM}{\mathcal{M}}
\newcommand{\calT}{\mathcal{T}}
\newcommand{\calQ}{\mathcal{Q}}
\newcommand{\btype}{\mathrm{type}}
\newcommand{\one}{\mathbf{1}}

\title{The Exact Complexity of Generalized Quantifiers in Word-, Tree-, and \texorpdfstring{$\omega$}{omega}-Automatic Structures}
\titlerunning{Complexity of Generalized Quantifiers in Automatic Structures}

\author{Honglin Wang}{School of Computer Science and Technology, University of Chinese Academy of Sciences, Beijing, China}{wanghonglin241@mails.ucas.ac.cn}{}{}
\author{Weiqiang Wang\texorpdfstring{\footnote{Corresponding author.}}{}}{School of Computer Science and Technology, University of Chinese Academy of Sciences, Beijing, China}{wqwang@ucas.ac.cn}{}{}
\authorrunning{H. Wang and W. Wang}
\Copyright{Honglin Wang and Weiqiang Wang}



\supplement{Zero-Mathlib Lean 4.37.1 library (30,633 LOC, 1,184 decls, zero \texttt{sorry}) and Python suite (89,894 checks): \url{https://github.com/hlzonWang/autoquant-lics27}.}

\begin{document}

\maketitle

\begin{abstract}
We determine the exact computational complexity of first-order logic with infinity ($\Einf$), Ramsey ($\Eram$), uncountability ($\Eunc$), and modulo-counting ($\MOD$) quantifiers over word-, tree-, and injective $\omega$-automatic structures (plus pure $\FO$, $\Eram$, and $\MOD$ on $\omega$-trees), establishing a \emph{three-way Ramsey trichotomy}. On finite words (including non-injective presentations), $\Sigma_n[\exists,\Einf,\Eram]$ is $(n{-}1)$-$\EXPSPACE$-complete, improving the previous $n$-$\EXPSPACE$ bound for Ramsey prefixes. On finite trees, $\Sigma_n[\exists,\Einf]$ is $n$-$\EXPTIME$-complete, whereas $\Sigma_n[\exists,\Einf,\Eram]$ jumps by one exact exponential to $(n{+}1)$-$\EXPTIME$-complete without collapsing to $\TOWER$. On injective $\omega$-words, a one-shot Chain-of-Spines collapse shows that $\Sigma_n[\exists,\Einf,\Eunc]$ is $(n{-}1)$-$\EXPSPACE$-complete, whereas $\Eram$ breaks $\omega$-regularity (answering Kuske, STACS~2010) and renders $\Sigma_8[\exists,\Eram]$ and $\Sigma_8[\Eram]$ undecidable on $\omega$-words and $\omega$-trees; $\Sigma_1[\MOD]$ is non-elementary throughout. We mechanize the semantic core (quantifier elimination, Chain-of-Spines collapse, non-injective normalization, and $\MOD$ translation) and core reductions (unbounded-rank comb-NBTA, ATM, and BPT16 $\Sigma_8$) in Lean~4 (zero \texttt{sorry}, standard axioms only); automatic presentations and complexity bounds are established analytically.
\end{abstract}

\section{Introduction}\label{sec:intro}

Automatic structures~\cite{Hodgson82,KhoussainovN95,BlumensathG00,BlumensathG04,Rubin08,Gradel20,Rubin21} represent infinite structures by synchronized automata over finite words, finite ranked trees, infinite $\omega$-words, or infinite $\omega$-trees. Closure of regular languages under Boolean operations and projection renders their $\FO$ theories decidable, extending to the infinity quantifier $\Einf$~\cite{BlumensathG00,BlumensathG04}, modulo-counting quantifiers $\MOD$~\cite{KhoussainovRS04,KuskeL08}, the uncountability quantifier $\Eunc$~\cite{KuskeL08,KaiserRB08}, and the Ramsey quantifier $\Eram$ (existence of an infinite clique) on finite words and trees~\cite{Rubin08,KuskeL10,BergstrasserGLZ22}.

These decidability theorems leave open the \emph{exact complexity} of quantifier-alternation fragments $\Sigma_n[\calQ]$ over automatic presentations. On finite words, $\Sigma_n[\exists]$ is $(n{-}1)$-$\EXPSPACE$-complete ($0$-$\EXPSPACE = \PSPACE$)~\cite{BlumensathG00,BlumensathG04,KlimmerKP26}, whereas for $k$ consecutive $\Einf$ quantifiers the length-comparison translation analyzed in~\cite[Section~3]{KlimmerKP26} yields a $(2k{-}1)$-fold exponential-space upper bound. Recently, Klimmer, Kuske, and Pfau~\cite{KlimmerKP26} showed that on word-automatic structures, $\Sigma_n[\exists,\Einf]$ stays $(n{-}1)$-$\EXPSPACE$-complete whereas $\Sigma_1[\MOD]$ is non-elementary, leaving two questions open~\cite[Remark~4.12 and Section~6]{KlimmerKP26}:
(1)~what is the exact complexity of $\Sigma_n[\exists,\Einf,\Eram]$ on words (where Remark~4.12 analyzed a Ramsey-prefix example in $n$-$\EXPSPACE$, while Section~6 expected $(n{-}1)$-$\EXPSPACE$)?
and (2)~what is the exact complexity of $\Sigma_n[\calQ]$ for $\calQ \subseteq \{\exists,\Einf,\Eram,\Eunc,\MOD\}$ over \emph{tree-}, \emph{$\omega$-word-}, and \emph{$\omega$-tree-automatic} structures?

\paragraph*{Main Results.}
We resolve these open questions~\cite{KlimmerKP26,Kuske10,BergstrasserGLZ22} across three parts (\cref{tab:landscape}):
(i)~\emph{Three-way Ramsey trichotomy}: $\Eram$ is free on words (Thm.~\ref{thm:word-ramsey}), costs one exact exponential on trees (Thms.~\ref{thm:tree-ramsey}--\ref{thm:tree-threshold}), and breaks $\omega$-regularity and decidability on $\omega$-words/$\omega$-trees (Thm.~\ref{thm:omega-ramsey});
(ii)~\emph{Structural collapse}: one-shot Chain-of-Spines keeps $\Sigma_n[\exists,\Einf,\Eunc]$ in $(n{-}1)$-$\EXPSPACE$-c on $\omega$-words (Thms.~\ref{thm:omega-main}, \ref{thm:omega-collapse});
(iii)~\emph{Extensions \& mechanized verification}: $\Sigma_n[\exists,\Einf]$, $\MOD$, non-injective words, $\omega$-trees (Thms.~\ref{thm:tree-fo}, \ref{thm:tree-mod}, \ref{thm:omega-mod}, Cor.~\ref{cor:noninj}, Prop.~\ref{prop:omega-tree}), and Lean~4 formalization (\cref{sec:lean}).

\begin{table}[t]
\centering
\caption{Exact complexity of $\Sigma_n[\calQ]$ ($n \ge 1$). Entries marked~$^\dagger$ hold for a fixed sentence per $n$, and~$^\ddagger$ for a fixed-sentence family $(\chi_n)_{n \ge 1}$ matching each elementary level ($0$-$\EXPSPACE = \PSPACE$). Bold entries are our main theorems; $\Sigma_n[\exists]$ on all classes and $\Sigma_n[\exists,\Einf,\Eram]$ on words hold for non-injective presentations (\cref{cor:noninj}).}\label{tab:landscape}
\scriptsize
\setlength{\tabcolsep}{3.5pt}
\renewcommand{\arraystretch}{1.06}
\resizebox{\textwidth}{!}{%
\begin{tabular}{@{}lcccc@{}}
\toprule
\textbf{Fragment} & \textbf{Word} & \textbf{Inj.\ finite tree} & \textbf{Inj.\ $\omega$-word} & \textbf{Inj.\ $\omega$-tree} \\
\midrule
$\Sigma_n[\exists]$ &
  \shortstack{$(n{-}1)$-$\EXPSPACE$-c$^\dagger$\\\cite{BlumensathG00,BlumensathG04,KlimmerKP26}} &
  \shortstack{$\mathbf{n}\text{-}\mathbf{EXPTIME}\text{-}\mathbf{c}^\dagger$\\(Thm.~\ref{thm:tree-fo})} &
  \shortstack{$\mathbf{(n{-}1)}\text{-}\mathbf{EXPSPACE}\text{-}\mathbf{c}^\dagger$\\(Thm.~\ref{thm:omega-main})} &
  \shortstack{$\mathbf{n}\text{-}\mathbf{EXPTIME}\text{-}\mathbf{c}^\dagger$\\(Prop.~\ref{prop:omega-tree})} \\[1.5pt]
$\Sigma_n[\exists,\Einf]$ &
  \shortstack{$(n{-}1)$-$\EXPSPACE$-c$^\dagger$\\\cite{KlimmerKP26}} &
  \shortstack{$\mathbf{n}\text{-}\mathbf{EXPTIME}\text{-}\mathbf{c}^\dagger$\\(Thm.~\ref{thm:tree-fo})} &
  \shortstack{$\mathbf{(n{-}1)}\text{-}\mathbf{EXPSPACE}\text{-}\mathbf{c}^\dagger$\\(Thm.~\ref{thm:omega-main})} &
  Open \\[1.5pt]
$\Sigma_n[\exists,\Einf,\Eram]$ &
  \shortstack{$\mathbf{(n{-}1)}\text{-}\mathbf{EXPSPACE}\text{-}\mathbf{c}^\dagger$\\(Thm.~\ref{thm:word-ramsey}, non-inj.)} &
  \shortstack{$\mathbf{(n{+}1)}\text{-}\mathbf{EXPTIME}\text{-}\mathbf{c}^\dagger$\\(Thm.~\ref{thm:tree-ramsey})} &
  \shortstack{\textbf{Undecidable$^\dagger$}\\($n \ge 8$, Thm.~\ref{thm:omega-ramsey})} &
  \shortstack{\textbf{Undecidable$^\dagger$}\\($n \ge 8$, Thm.~\ref{thm:omega-ramsey})} \\[1.5pt]
$\;\;$single $\Eram(\Sigma_0)$ &
  \shortstack{$\mathbf{PSPACE}\text{-}\mathbf{c}^\dagger$\\(Thm.~\ref{thm:word-ramsey})} &
  \shortstack{$\mathbf{1}\text{-}\mathbf{EXPTIME}\text{-}\mathbf{c}^\dagger$\\(Thm.~\ref{thm:tree-threshold})} &
  Open (non-reg.\ w/ param.) & Open \\[1.5pt]
$\Sigma_n[\exists,\Einf,\Eunc]$ &
  \shortstack{$(n{-}1)$-$\EXPSPACE$-c$^\dagger$\\($\Eunc \equiv \bot$)} &
  \shortstack{$\mathbf{n}\text{-}\mathbf{EXPTIME}\text{-}\mathbf{c}^\dagger$\\($\Eunc \equiv \bot$)} &
  \shortstack{$\mathbf{(n{-}1)}\text{-}\mathbf{EXPSPACE}\text{-}\mathbf{c}^\dagger$\\(Thm.~\ref{thm:omega-main})} &
  Open \\[1.5pt]
$\Sigma_1[\MOD]$ &
  non-elem.$^\ddagger$~\cite{KlimmerKP26} &
  \shortstack{\textbf{non-elem.$^\ddagger$}\\(Thm.~\ref{thm:tree-mod})} &
  \shortstack{\textbf{non-elem.$^\ddagger$}\\(Thm.~\ref{thm:omega-mod})} &
  \shortstack{\textbf{non-elem.$^\ddagger$}\\(Prop.~\ref{prop:omega-tree})} \\
\bottomrule
\end{tabular}%
}
\end{table}

\begin{theorem}[Word-Automatic + Ramsey, Including Non-Injective Presentations]\label{thm:word-ramsey}
For every $n \ge 1$, model checking $\Sigma_n[\exists,\Einf,\Eram]$ over arbitrary (not necessarily injective) word-automatic presentations is $(n{-}1)$-$\EXPSPACE$-complete, with hardness already for a fixed sentence in $\Sigma_n[\Eram]$ on injective presentations.
\end{theorem}

Theorem~\ref{thm:word-ramsey} improves the $n$-$\EXPSPACE$ Ramsey-prefix example of~\cite[Remark~4.12]{KlimmerKP26} to all $\Sigma_n[\exists,\Einf,\Eram]$ in $(n{-}1)$-$\EXPSPACE$ and confirms~\cite[Section~6]{KlimmerKP26}: on words, $\Eram$ is \emph{asymptotically free}. On trees, $\Einf$ and $\Eram$ separate by one exact exponential:

\begin{theorem}[Tree-Automatic $\exists$ and $\Einf$]\label{thm:tree-fo}
For every $n \ge 1$, model checking $\Sigma_n[\exists]$, $\Sigma_n[\exists,\Einf]$, and $\Sigma_n[\Einf]$ over injective tree-automatic structures is $n$-$\EXPTIME$-complete, with fixed-sentence hardness in $\Sigma_n[\exists]$ and $\Sigma_n[\Einf]$.
\end{theorem}

\begin{theorem}[Tree-Automatic Ramsey]\label{thm:tree-ramsey}
For every $n \ge 1$, model checking $\Sigma_n[\exists,\Einf,\Eram]$ and $\Sigma_n[\Eram]$ over injective tree-automatic structures is $(n{+}1)$-$\EXPTIME$-complete, with fixed-sentence hardness in $\Sigma_n[\exists,\Eram]$ (outer block $\Eram s,t\,\exists z$) and $\Sigma_n[\Eram]$.
\end{theorem}

\begin{theorem}[Fine-Grained Tree Threshold]\label{thm:tree-threshold}
Over injective tree-automatic structures, a single outermost $\Eram x,y : \psi(x,y)$ ($\psi \in \Sigma_0$) is $1$-$\EXPTIME$-complete; adding one inner quantifier ($\Eram s,t\,\exists z : \psi$ or $\Eram s,t\,\Eram z_1,z_2 : \psi$) jumps to $2$-$\EXPTIME$-complete, while arbitrarily many nested $\Eram$ quantifiers inside $\Sigma_1$ stay in $2$-$\EXPTIME$ (no $\TOWER$ collapse).
\end{theorem}

\begin{theorem}[Tree-Automatic $\MOD$]\label{thm:tree-mod}
For every $n \ge 1$, there is a fixed sentence $\chi_n \in \Sigma_1[\MOD]$ whose model checking problem over injective tree-automatic structures is $n$-$\EXPTIME$-hard (hence $\Sigma_1[\MOD]$ is non-elementary).
\end{theorem}

On $\omega$-words, parameter tuples never terminate and one-by-one Büchi elimination incurs $|Q|^{3^\ell}$ states (yielding $n$-$\EXPSPACE$). A one-shot structural collapse restores the tight bound for $\Einf$ and $\Eunc$, whereas $\Eram$ crosses into non-regularity and undecidability:

\begin{theorem}[Injective $\omega$-Automatic Collapse]\label{thm:omega-main}
For every $n \ge 1$, model checking $\Sigma_n[\exists]$, $\Sigma_n[\exists,\Einf,\Eunc]$, $\Sigma_n[\Einf]$, and $\Sigma_n[\Eunc]$ over injective $\omega$-automatic structures is $(n{-}1)$-$\EXPSPACE$-complete, with fixed-sentence hardness in $\Sigma_n[\exists]$, $\Sigma_n[\Einf]$, and $\Sigma_n[\Eunc]$.
\end{theorem}

\begin{theorem}[Injective $\omega$-Automatic $\MOD$]\label{thm:omega-mod}
For every $n \ge 1$, there is a fixed sentence $\chi_n \in \Sigma_1[\MOD]$ whose model checking problem over injective $\omega$-automatic structures is $(n{-}1)$-$\EXPSPACE$-hard (hence $\Sigma_1[\MOD]$ is non-elementary).
\end{theorem}

\begin{theorem}[$\omega$-Word and $\omega$-Tree Ramsey]\label{thm:omega-ramsey}
\begin{enumerate}
  \item \emph{Failure of $\omega$-regularity}: There exist a $9$-state $3$-tape $\NBA$ for a strict partial order $R_{\lim}(u,x,y)$ on $\{0,1\}^\omega$, an undirected injective $\omega$-automatic graph $G=(V,E)$, and a transitive injective $\omega$-automatic relation $E_{\mathrm{tr}}$ on $V$ such that $\{u \mid \Eram x,y : R_{\lim}(u,x,y)\} = \{10^{n_1}10^{n_2}\cdots \mid n_k \ge 1,\; \lim_k n_k = \infty\}$, $\{v \in V \mid N_G(v)\text{ has an infinite anticlique}\}$, and the recurrent-reachability set $\mathrm{Rec}(V)[E_{\mathrm{tr}}]$ (vertices with an infinite $E_{\mathrm{tr}}$-path in~$V$) are all \emph{non-$\omega$-regular}, resolving~\cite[p.~548]{Kuske10} negatively and addressing~\cite[Section~8]{BergstrasserGLZ22}.
  \item \emph{Undecidability}: For every $n \ge 8$, model checking $\Sigma_n[\exists,\Eram]$ and pure $\Sigma_n[\Eram]$ over injective $\omega$-automatic and $\omega$-tree-automatic structures is \emph{undecidable}, already for a fixed sentence over varying presentations. Moreover, the $\FO[\exists,\Eram]$ theory of the single fixed injective $\omega$-automatic structure $\mathcal{N}_\omega = (\{0,1\}^\omega,\subseteq,\mathrm{Sing},<)$ is undecidable, where $\mathrm{Sing} := \{0^m 1 0^\omega : m \in \N\}$ and $0^m 1 0^\omega < 0^n 1 0^\omega \iff m < n$.
\end{enumerate}
\end{theorem}

Finally, \cref{prop:omega-tree} completes the pure-$\FO$ and $\MOD$ entries of \cref{tab:landscape} for $\omega$-tree-automatic structures ($\Sigma_n[\exists]$ is $n$-$\EXPTIME$-complete; $\Sigma_1[\MOD]$ is non-elementary).

\paragraph*{Overview of Techniques.}
Four constructions drive our results:
(1)~\emph{Prefix-Synchronized Ramsey Elimination (Secs.~\ref{sec:word}--\ref{sec:tree})}: Cutting a word clique at $L = |\conv\mathbf{z}|$ via Ramsey's theorem~\cite{Ramsey30} preserves the exact state set $Q$ ($|M'| \le |M|$, $\NL$-computable via~\cite{BergstrasserGLZ22,Immerman88,Szelepcsenyi88}); non-injective words restrict to $<_{\mathrm{llex}}$-minimal representatives $L_{\mathrm{rep}} = L(M_U)\setminus L(B)$ in $O(|P|^2)$ powerset bits. On trees, cutting at fringe $\partial D(w)$ adds one OR-bit ($2|Q|$ states); paired with our inert-$\perp$ unbounded-rank $\DTA$ comb-NBTA, nested $\Eram$ costs only $+1$ exponential (never $\TOWER$) while single $\Eram(\Sigma_0)$ stays in $1$-$\EXPTIME$.
(2)~\emph{Dual-Carry Stockmeyer Trees \& Succinct BGLZ Gadget (Sec.~\ref{sec:tree})}: Level-$k$ spines with canonical carries $(\star_{\mathrm{in}},\star_{\mathrm{out}})$ yield $\Sigma_{k-1}[\exists]$ comparison/successor and lift~\cite{BergstrasserGLZ22} to witness-checked Level-$n$ counters, giving fixed-sentence $(n{+}1)$-$\EXPTIME$-hardness (and pure $\Sigma_n[\Eram]$ via $S^\infty$ padding, since $|a(s)| < |a(t)|$).
(3)~\emph{One-Shot Chain-of-Spines Collapse (Secs.~\ref{sec:omega-blocks}--\ref{sec:omega-bounds})}: A mixed block $Q_1 y_1 \cdots Q_\ell y_\ell$ ($Q_i \in \{\exists,\Einf,\Eunc\}$) compiles in one shot to $|Q| + 9\max(1,\ell)|Q|^{3|J_\infty|+3}$ states via $\sim_e$-avoidance, coarsening stability (\cref{lem:coarsening}), joint Cantor compactness on $(\Gamma^\ell \times Q)^\omega$, Ramsey run-merging, and a 3-segment splice; rank complementation~\cite{KupfermanV01,Schewe09} and $S^{\mathfrak{c}}$ padding yield $(n{-}1)$-$\EXPSPACE$-completeness.
(4)~\emph{$\omega$-Ramsey Limit Gadget \& MSO+U Bridge (Sec.~\ref{sec:omega-ramsey})}: A $9$-state strict partial order $R_{\lim}$ yields a non-$\omega$-regular Ramsey projection; adding a subsequence mask $S \subseteq M$ captures $\sup_k |A \cap [m_k,m_{k+1})| = \infty$ in $\Sigma_1[\exists,\Eram]$ and interprets~\cite{BojanczykPT16} in fixed-sentence $\Sigma_8[\exists,\Eram]$ and $\Sigma_8[\Eram]$.
The semantic core and core reductions are mechanized in Lean~4.37.1 (\cref{sec:lean}), complemented by Python differential testing (819 instances, 89,894 checks).

\paragraph*{Related Work.}
Automatic structures originate with Hodgson~\cite{Hodgson82}, Khoussainov and Nerode~\cite{KhoussainovN95}, and Blumensath and Grädel~\cite{BlumensathG00,BlumensathG04} (surveys:~\cite{Rubin08,Gradel20,Rubin21}). Classical results established decidability of $\MOD$ on words~\cite{KhoussainovRS04}, $\FO[\exists,\Einf,\Eunc,\MOD]$ on $\omega$-words~\cite{KuskeL08,KaiserRB08}, and $\mathrm{MSO}[\Einf,\Eunc]$ on $\omega$-trees~\cite{BaranyKR10} (bounded-degree structures:~\cite{KuskeL11}), as well as non-elementarity of full $\FO$, but did not pinpoint exact alternation-level complexity: one-by-one elimination on $\omega$-words~\cite{KuskeL08,KaiserRB08} incurs $|Q|^{3^\ell}$ blowup per mixed block (whereas our Chain-of-Spines compiles each block in one shot), and composition methods on $\omega$-trees~\cite{BaranyKR10} do not yield elementary $\Sigma_n$ bounds. Kuske~\cite{Kuske10} asked whether $\Eram$ preserves $\omega$-regularity on $\omega$-automatic graphs (settled negatively by Thm.~\ref{thm:omega-ramsey}). Bergsträßer et al.~\cite{BergstrasserGLZ22} pinpointed single-query Ramsey complexity on words ($\NL$) and trees ($\EXPTIME$/$\mathrm{P}$) and left $\omega$-Ramsey and transitive recurrent reachability open; Bojańczyk et al.~\cite{BojanczykPT16} proved $\mathrm{MSO+U}$ undecidable on $(\N,<)$. Klimmer et al.~\cite{KlimmerKP26} initiated exact alternation-level complexity for $\Sigma_n[\exists,\Einf]$ and $\Sigma_1[\MOD]$ on words; we resolve their open questions for $\Eram$ on words and extend the classification to trees, $\omega$-words, and $\omega$-trees.

\section{Preliminaries}\label{sec:prelim}

Write $\N = \{0,1,2,\dots\}$ and $\N_+ = \{1,2,\dots\}$. Define the tower function $\expk{0}(x) := x$ and $\expk{k+1}(x) := 2^{\expk{k}(x)}$. Thus $0$-$\EXPSPACE = \PSPACE$, and for $n \ge 1$, $n$-$\EXPSPACE$ (resp.\ $n$-$\EXPTIME$) is the class of problems decidable deterministically in space (resp.\ time) $\expk{n}(N^{O(1)})$ on inputs of length~$N$. Write $\one[P] \in \{0,1\}$ for the indicator of $P$.

\paragraph*{Logics and Alternation Hierarchy.}
Fix a finite relational signature $\tau$ and a countably infinite set of variables $V$. Formulas of $\FO[\exists,\Einf,\Eram,\Eunc,\MOD]$ are generated by
\begin{multline*}
  \varphi ::= \bot \mid (x = y) \mid R(y_1,\dots,y_{m_R}) \mid \varphi \vee \varphi \mid \varphi \wedge \varphi \mid \neg \varphi \\
  \mid \exists x : \varphi \mid \Einf x : \varphi \mid \Eram x,y : \varphi \mid \Eunc x : \varphi \mid \exists^{(r,q)} x : \varphi,
\end{multline*}
where $x \ne y$ in $\Eram x,y : \varphi$, and $0 \le r < q$ ($q \ge 2$) in $\exists^{(r,q)} x : \varphi$. Over a $\tau$-structure $\calS$ with non-empty universe $U$ and assignment $f : V \to U$:
\begin{itemize}
  \item $\calS \models_f \Einf x : \alpha$ iff $\{u \in U \mid \calS \models_{f[x \mapsto u]} \alpha\}$ is infinite;
  \item $\calS \models_f \Eunc x : \alpha$ iff $\{u \in U \mid \calS \models_{f[x \mapsto u]} \alpha\}$ is uncountable;
  \item $\calS \models_f \Eram x,y : \alpha$ iff there exists an infinite sequence $(u_i)_{i \ge 1}$ of \emph{pairwise distinct} elements of $U$ such that $\calS \models_{f[x \mapsto u_i, y \mapsto u_j]} \alpha$ for all $1 \le i < j$;
  \item $\calS \models_f \exists^{(r,q)} x : \alpha$ iff $\{u \in U \mid \calS \models_{f[x \mapsto u]} \alpha\}$ is \emph{finite} of cardinality $\equiv r \pmod{q}$.
\end{itemize}
The undirected Ramsey quantifier $\Eram_u x,y : \alpha$ ($\alpha(u_i,u_j)$ for all $i \ne j$) equals $\Eram x,y : (\alpha(x,y) \wedge \alpha(y,x))$ (linear growth), and $\Eram x,y : \alpha \equiv \Einf x : \alpha$ whenever $y \notin \fv(\alpha)$.

For any subset $\calQ \subseteq \{\exists,\Einf,\Eram,\Eunc,\MOD\}$, define $\Sigma_0[\calQ]$ as the set of quantifier-free formulas, $B\Sigma_n[\calQ]$ as finite Boolean combinations of formulas in $\Sigma_n[\calQ]$, and $\Sigma_{n+1}[\calQ]$ as the closure of $B\Sigma_n[\calQ]$ under $\wedge$, $\vee$, and quantifiers in $\calQ$. Write $\Pi_n[\calQ] := \{\neg\varphi \mid \varphi \in \Sigma_n[\calQ]\}$.

\paragraph*{Automata and Automatic Presentations.}
We consider four classes of injective automatic presentations $P = (\Gamma, M_U, (M_R)_{R \in \tau})$ of a structure $\calS(P)$ with universe $U = L(M_U)$ and relations $R^{\calS(P)} = R(M_R) \subseteq U^{m_R}$ (arbitrary non-injective presentations are treated in \cref{cor:noninj}):
\begin{enumerate}
  \item \emph{Word-automatic}: $\Gamma$ is a finite alphabet, $\pad \notin \Gamma$ is a padding symbol, and $\Gamma_\pad^m := (\Gamma \cup \{\pad\})^m \setminus \{\pad\}^m$ for $m \ge 1$. The convolution $\conv(w_1,\dots,w_m) \in (\Gamma_\pad^m)^*$ pads shorter words on the right with $\pad$ to length $\max_i |w_i|$. $M_U$ is an $\NFA$ over $\Gamma$ (no $\varepsilon$-transitions) and each $M_R$ is a \emph{synchronous $m_R$-tape $\NFA$} over $\Gamma_\pad^{m_R}$ (every accepted word is a valid convolution $\conv(w_1,\dots,w_{m_R})$, i.e., no letter in $\Gamma$ follows $\pad$ on any track). For $m = 0$, $\Gamma_\pad^0 = \emptyset$ and a $0$-tape $\NFA$ $M = (Q,\emptyset,I,\emptyset,F)$ accepts $\varepsilon$ iff $I \cap F \ne \emptyset$. We fix the standard binary encoding of $M = (Q,\Gamma_\pad^m,I,\delta,F)$ listing $|Q|,|\Gamma|,m$ in binary, $I$ and $F$ as fixed-length $|Q|$-bit characteristic vectors, and $\delta$ as duplicate-free triples $(p,\mathbf{a},q)$ with $\mathbf{a}$ an $m$-tuple.
  \item \emph{Tree-automatic}: $\Gamma$ is a finite ranked alphabet with rank function $\rk : \Gamma \to \N$ and $r_{\max} := \max_{a \in \Gamma} \rk(a) \le |P|$. A finite ranked tree $t \in T_\Gamma$ is a map $t : \dom(t) \to \Gamma$ on a non-empty finite prefix-closed $\dom(t) \subset \N_+^*$ where every $u \in \dom(t)$ has children $u\cdot 1, \dots, u\cdot \rk(t(u))$. Setting $\rk(\pad) := 0$ and $\rk(a_1,\dots,a_m) := \max_i \rk(a_i)$ on $\Gamma_\pad^m$, the tree convolution $\conv(t_1,\dots,t_m) \in T_{\Gamma_\pad^m}$ has domain $\bigcup_{i=1}^m \dom(t_i)$ and pads missing positions with $\pad$. A (bottom-up) $\NFTA$ is $M = (Q,\Sigma,\Delta,F)$ with $\Delta \subseteq \bigcup_{a \in \Sigma} Q^{\rk(a)} \times \{a\} \times Q$; it is a $\DTA$ if each $(\vec{q},a)$ has at most one successor. Write $\Delta^*_M(t) \subseteq Q$ for the states reachable at the root $\varepsilon$ of $t$. Synchronous $m$-tape $\NFTA$s accept only valid tree convolutions (we assume $m_R \ge 1$ for tree signatures; $0$-ary predicates evaluate as Boolean constants). (Unranked tree-automatic presentations of bounded arity reduce in polynomial time to binary ranked trees via the first-child next-sibling encoding~\cite{BergstrasserGLZ22}.)
  \item \emph{Injective $\omega$-automatic}: $M_U$ is a nondeterministic Büchi automaton ($\NBA$) over $\Gamma^\omega$ (of the form $M = (Q,\Gamma,I,\delta,F)$), and each $M_R$ is an $\NBA$ over $(\Gamma^{m_R})^\omega$ recognizing $R(M_R) \subseteq L(M_U)^{m_R}$ via letterwise convolution $\conv(w_1,\dots,w_m)[t] := (w_1[t],\dots,w_m[t])$ (no padding needed). For $w \in \Gamma^\omega$, write $w[a,b) := w[a]\cdots w[b{-}1]$ and $w[a,\omega) := w[a]w[a{+}1]\cdots$. Call $u,v \in \Gamma^\omega$ \emph{ultimately equal} ($u \sim_e v$) if $u[a,\omega) = v[a,\omega)$ for some $a$ (each $\sim_e$-class is countable).
  \item \emph{$\omega$-tree-automatic}: $M_U$ and $M_R$ are nondeterministic parity tree automata ($\NPTA$s) with min-parity acceptance (least priority occurring infinitely often on each branch is even) over infinite binary trees $T_\Gamma^\omega = \Gamma^{\{0,1\}^*}$.
\end{enumerate}
The \emph{model checking problem} for $\mathcal{L}$ takes $(P,\varphi)$ (size $N := |\varphi|\cdot|P|$) and asks whether $\calS(P) \models \varphi$; \emph{fixed-sentence} bounds fix $\varphi$ and vary~$P$.

\paragraph*{Space-Bounded Nondeterministic Composition and Prenex Normal Form.}
Following~\cite[Section~4.1]{KlimmerKP26}, a function $f : \Sigma^* \to \Sigma^*$ is \emph{nondeterministically computable in space $s(n)$} if some 3-tape NTM (two-way read-only input, work tape bounded by $s(|w|)$ in all reachable configurations, one-way write-only output) has at least one accepting run on every input $w$ and outputs $f(w)$ on every accepting run (so $|f(w)| \le (|w|{+}2)\cdot 2^{O(s(|w|))}$, hence $2^{O(s(|w|))}$ whenever $s(|w|) \ge \log(|w|{+}2)$).

\begin{lemma}[Space-Bounded Composition, cf.~\cite{KlimmerKP26}]\label{lem:comp}
\begin{enumerate}
  \item Let $f : \Sigma^* \to \Sigma^*$ be nondeterministically computable in space $S(|w|) \ge \log(|w|{+}2)$, and let $g : \{0,1,2\}^* \times \Sigma^* \to \Sigma^*$ be nondeterministically computable in space $O((|x|{+}1)\cdot \log(|v|{+}2))$. Then $(x,w) \mapsto g(x,f(w))$ is nondeterministically computable in space $O((|x|{+}1)\cdot S(|w|))$.
  \item Let $g_0,g_1,g_2 : \Sigma^* \to \Sigma^*$ be nondeterministically computable in space $O(\log(|w|{+}2))$ with $|g_b(w)| \le |w|$ for all $w$ and $b \in \{0,1,2\}$. Setting $g(\varepsilon,w) = w$ and $g(bx,w) = g_b(g(x,w))$, $(x,w) \mapsto g(x,w)$ is nondet.\ computable in space $O((|x|{+}1)\log(|w|{+}2))$.
\end{enumerate}
\end{lemma}
\begin{proof}
An $S(|w|)$-space NTM ($S(|w|) \ge \log(|w|{+}2)$) has $C(w) = 2^{O(S(|w|))}$ internal configurations (excluding write-only output). On an accepting run, no repeated-configuration cycle can emit output (repeating it would contradict uniqueness of $f(w)$); excising cycles yields $|f(w)| \le C(w) = 2^{O(S(|w|))}$. Under accepting-run semantics, non-accepting branches never accept and every accepting run outputs $f(w)$ (or a step counter resets whenever peak work space grows).
(1)~Simulate $g(x,f(w))$ with input pointer $j \le |x|+|f(w)|$ ($O(\log(|x|{+}1)+S(|w|))$ bits), recomputing $f(w)[j]$ on demand (unique across accepting runs of $f$) and accepting iff both accept.
(2)~Maintain $|x|$ frames for $g_{b_1},\dots,g_{b_{|x|}}$ (streaming $w$ if $|x|=0$); since $|g_b(v)| \le |v|$, each takes $O(\log(|w|{+}2))$ space and pointers $\le |w|$, total $O((|x|{+}1)\log(|w|{+}2))$.
\end{proof}

\begin{lemma}[Prenex Normal Form and Universe Cardinality]\label{lem:prenex}
Let $\calS$ be a $\tau$-structure ($U \ne \emptyset$), and let $\alpha,\beta$ have $x,y \notin \fv(\beta)$ ($x \ne y$).
\begin{enumerate}
  \item If $U$ is finite, $\Einf x:\alpha \equiv \Eram x,y:\alpha \equiv \Eunc x:\alpha \equiv \bot$; if $U$ is countable, $\Eunc x:\alpha \equiv \bot$.
  \item For $\circ \in \{\wedge,\vee\}$: $(\exists x:\alpha) \circ \beta \equiv \exists x:(\alpha \circ \beta)$ for all $U \ne \emptyset$; likewise for $\Einf,\Eram$ (infinite $U$) and $\Eunc$ (uncountable $U$).
  \item Deciding whether $|L(M_U)|$ is finite, countably infinite, or uncountable is in $\NL$ for $\NFA$s and $\NBA$s; finiteness is in $\mathrm{P}$ for $\NFTA$s.
\end{enumerate}
\end{lemma}
\begin{proof}
(1) Immediate from cardinality. (2) For $\Eram$: if $\calS \not\models_f \beta$ then $(\Eram x,y:\alpha)\wedge\beta$ and $\Eram x,y:(\alpha\wedge\beta)$ are both false, while $(\Eram x,y:\alpha)\vee\beta$ and $\Eram x,y:(\alpha\vee\beta)$ reduce to $\Eram x,y:\alpha$; if $\calS \models_f \beta$, $\wedge$ reduces to $\Eram x,y:\alpha$ and $\vee$ holds on both sides (any infinite pairwise distinct sequence in $U$ witnesses $\Eram x,y:(\alpha\vee\beta)$). The cases $\exists,\Einf,\Eunc$ are identical.
(3) Finiteness is productive-cycle reachability for $\NFA$s ($\NL$) and cycle detection in the productive-state graph for $\NFTA$s (\cref{lem:tree-elim}, time $O(|M_U|)$). For an $\NBA$ $M_U = (Q,\Gamma,I,\delta,F)$, $|L(M_U)|$ is infinite iff there exist reachable $p_1^*$, $p_2^* \in Q$, and equal-length $w,d,v \in \Gamma^L$ ($L \ge 1, d \ne w$) with $p_1^* \xrightarrow{w} p_1^*$, $p_1^* \xrightarrow{d} p_2^*$, and $p_2^* \xrightarrow{v} p_2^*$ visiting $F$ (emptiness of our 1-variable $\Einf$ Chain $\NBA$ of \cref{cor:chain-nba}, $O(|Q|^5)$ states, in $\NL$); $|L(M_U)|$ is uncountable iff some reachable $q^*$ has equal-length $a \ne b$ taking $q^*$ to $q^*$ via $F$ (1-var.\ $\Eunc$ Chain $\NBA$, $O(|Q|^3)$ states, $\NL$).
\end{proof}

By \cref{lem:prenex}, given $P$ and $\varphi(\mathbf{z}) \in \Sigma_n[\calQ]$ ($\calQ \subseteq \{\exists,\Einf,\Eram,\Eunc\}$), we test the cardinality tier of $L(M_U)$, replace vacuous quantifiers by $\bot$, and apply $\alpha$-renaming and \cref{lem:prenex}(2) in polynomial time to place $\varphi$ in \emph{block-prenex form} $Q_1 \mathbf{y}_1 \cdots Q_\ell \mathbf{y}_\ell : \psi(\mathbf{z},\mathbf{y}_1,\dots,\mathbf{y}_\ell)$ with $\psi \in B\Sigma_{n-1}[\calQ]$ (or $\Sigma_0$ if $n=1$), where each $\mathbf{y}_j$ is a single variable for $Q_j \in \{\exists,\Einf,\Eunc\}$ and a pair $(x_j,x'_j)$ for $Q_j = \Eram$.

\section{Word-Automatic Structures with Ramsey Quantifiers}\label{sec:word}

We now prove Theorem~\ref{thm:word-ramsey}. We first establish an elimination lemma for $\Eram$ that preserves the exact state set $Q$ and does not increase the automaton encoding size.

\begin{lemma}[Word Prefix-Synchronized Ramsey Lemma]\label{lem:word-ramsey}
From a synchronous $(k{+}2)$-tape $\NFA$ $M = (Q,\Gamma_\pad^{k+2},I,\delta,F)$ recognizing $R \subseteq (\Gamma^*)^{k+2}$, one can nondeterministically compute in space $O(\log |M|)$ a synchronous $k$-tape $\NFA$ $M' = (Q,\Gamma_\pad^k,I,\delta',F')$ with the \emph{same state set $Q$} and encoding length $|M'| \le |M|$ recognizing
\[
  R(M') \;=\; \bigl\{\mathbf{z} \in (\Gamma^*)^k \;\big|\; \exists\text{ pairwise distinct }(u_i)_{i \ge 1}\text{ in }\Gamma^*,\; \forall 1 \le i < j:\; (\mathbf{z},u_i,u_j) \in R(M)\bigr\}.
\]
\end{lemma}

\begin{figure}[t]
\centering
\resizebox{0.71\textwidth}{!}{%
\begin{tikzpicture}[>=Stealth, font=\footnotesize]
  \begin{scope}[xshift=0cm]
    \node[font=\small\bfseries] at (2.8, 2.55) {(a) Word Case (same state set $Q$)};
    \draw[thick, fill=blue!7] (0, 1.35) rectangle (2.6, 1.85);
    \node at (1.3, 1.60) {$\conv \mathbf{z}$ (tracks $1\dots k$)};
    \draw[thick, fill=blue!7] (0, 0.75) rectangle (2.6, 1.25);
    \node at (1.3, 1.00) {$w \in \Gamma^L$ (track $x$)};
    \draw[thick, fill=blue!7] (0, 0.15) rectangle (2.6, 0.65);
    \node at (1.3, 0.40) {$w \in \Gamma^L$ (track $y$)};

    \draw[thick, dashed, fill=gray!10] (2.6, 1.35) rectangle (5.6, 1.85);
    \node[text=black!65] at (4.1, 1.60) {$\pad^k \cdots \pad^k$};
    \draw[thick, fill=orange!15] (2.6, 0.75) rectangle (5.6, 1.25);
    \node[font=\scriptsize] at (4.1, 1.00) {$s_{i_a} \in \Gamma^+$ ($\pad$-padded)};
    \draw[thick, fill=orange!15] (2.6, 0.15) rectangle (5.6, 0.65);
    \node[font=\scriptsize] at (4.1, 0.40) {$s_{i_b} \in \Gamma^+$ ($a{<}b$, $\pad$-pad)};

    \draw[very thick, red!75!black] (2.6, -0.15) -- (2.6, 2.02);
    \node[font=\scriptsize, anchor=south] at (2.6, 2.02) {cut $L = |\conv\mathbf{z}|$};
    \node[circle, draw=red!75!black, fill=white, inner sep=1.3pt, thick] (qstar) at (2.6, -0.45) {$q^*$};
    \node[anchor=west, text=red!75!black, font=\scriptsize] at (2.92, -0.45) {$q^* \in F' \iff R_{q^*}$ has $\infty$-clique};
    \draw[->, thick] (0.05, -0.45) -- node[below, font=\scriptsize] {$\delta'$ on $\conv\mathbf{z}$ ($c \in \Gamma$)} (qstar);
  \end{scope}

  \begin{scope}[xshift=7.15cm]
    \node[font=\small\bfseries] at (3.4, 2.55) {(b) Tree Case ($Q \times \{0,1\}$ OR-bit)};
    \draw[thick, fill=blue!7] (3.4, 2.05) -- (0.85, 0.55) -- (5.95, 0.55) -- cycle;
    \node at (3.4, 1.36) {$D = \dom(\conv\mathbf{t})$};
    \node[font=\scriptsize] at (3.4, 0.94) {common $w = s_i|_D$, $\rho^*|_D$};

    \node[circle, draw=black, fill=green!18, inner sep=1.1pt] (v1) at (1.15, 0.55) {$v_1$};
    \node[circle, draw=black, fill=green!18, inner sep=1.1pt] (v2) at (3.4, 0.55) {$v_2$};
    \node[circle, draw=red!75!black, fill=orange!25, inner sep=1.1pt, thick] (v3) at (5.65, 0.55) {$v_3$};

    \draw[thick, fill=green!10] (1.15, 0.32) -- (0.28, -0.42) -- (2.02, -0.42) -- cycle;
    \node[font=\scriptsize] at (1.15, -0.22) {const $h_1$};
    \node[font=\scriptsize, text=green!45!black] at (1.15, -0.66) {$q_{v_1} \in E_{\mathrm{diag}}$};

    \draw[thick, fill=green!10] (3.4, 0.32) -- (2.53, -0.42) -- (4.27, -0.42) -- cycle;
    \node[font=\scriptsize] at (3.4, -0.22) {const $h_2$};
    \node[font=\scriptsize, text=green!45!black] at (3.4, -0.66) {$q_{v_2} \in E_{\mathrm{diag}}$};

    \draw[thick, fill=orange!18] (5.65, 0.32) -- (4.65, -0.42) -- (6.65, -0.42) -- cycle;
    \node[font=\scriptsize] at (5.65, -0.22) {clique $h_{i,3}$};
    \node[font=\scriptsize, text=red!75!black] at (5.65, -0.66) {$q_{v_3} \in E_{\mathrm{ram}}$ (bit~$1$)};

    \node[circle, draw=red!75!black, fill=white, inner sep=1.2pt, thick] (root) at (3.4, 2.05) {};
    \node[font=\scriptsize, anchor=west] at (3.65, 2.05) {root: $(q, 1) \in F \times \{1\}$};
    \draw[->, red!75!black, thick] (v3.north east) to[out=75, in=-20] node[right, font=\scriptsize, xshift=2pt, pos=0.48] {OR-bit~$1$} (root.east);
  \end{scope}
\end{tikzpicture}%
}
\caption{Prefix-Synchronized Ramsey Decomposition on (a)~words (\cref{lem:word-ramsey}, state set $Q$) and (b)~ranked trees (\cref{lem:tree-ramsey}, bottom-up OR-bit tracking $v \in \partial D(w)$ in $E_{\mathrm{ram}}$).}\label{fig:prefix-ramsey}
\end{figure}
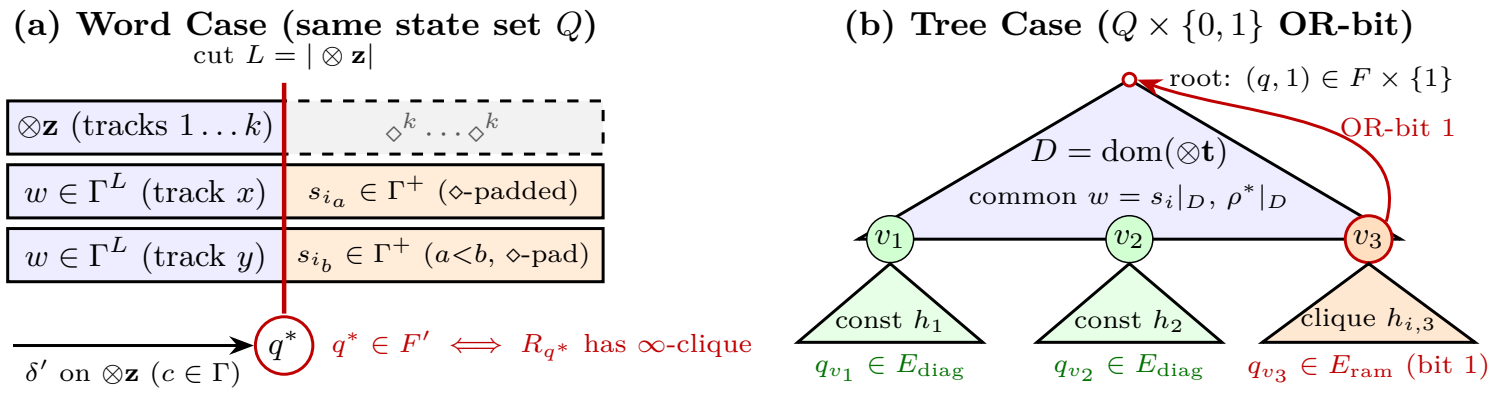

\begin{proof}
Define $M' = (Q,\Gamma_\pad^k,I,\delta',F')$ as follows (illustrated in \cref{fig:prefix-ramsey}(a)):
\begin{enumerate}
  \item \emph{Transitions}: For $p,q \in Q$ and $\mathbf{a} = (a_1,\dots,a_k) \in \Gamma_\pad^k$, put $q \in \delta'(p,\mathbf{a})$ iff there exists $c \in \Gamma$ (with $c \ne \pad$) with $q \in \delta(p,(a_1,\dots,a_k,c,c))$.
  \item \emph{Accepting states}: For each $q \in Q$, let $M_q$ be the synchronous 2-tape $\NFA$ over $\Gamma_\pad^2$ obtained by taking $(Q,\Gamma_\pad^2,\{q\},\delta_q,F)$ with $\delta_q(r,(b_1,b_2)) := \delta(r,(\pad^k,b_1,b_2))$ and intersecting it with the 4-state valid-convolution DFA $D_{\mathrm{conv}}$ over $\Gamma_\pad^2$ (forbidding any letter of $\Gamma$ after $\pad$ on either track). Thus $M_q$ recognizes $R_q := \{(s,t) \in (\Gamma^*)^2 \mid \delta(q,\conv(\varepsilon^k,s,t)) \cap F \ne \emptyset\}$. Put $q \in F'$ iff $R_q$ contains an infinite directed clique of pairwise distinct words in $\Gamma^*$.
\end{enumerate}

\emph{Soundness and synchronicity ($\subseteq$).} Let $w_{\mathrm{in}} \in L(M')$ of length $L \ge 0$, witnessed by a run from $q_0 \in I$ to $q^* \in F'$. By definition of $\delta'$, there is $w \in \Gamma^L$ (with $w = \varepsilon$ if $L=0$) such that $q^* \in \delta(q_0,(w_{\mathrm{in}},w,w))$. Since $q^* \in F'$, $R_{q^*}$ contains an infinite clique $(s_i)_{i \ge 1}$ of pairwise distinct words; discarding at most one term equal to $\varepsilon$, assume $s_i \in \Gamma^+$ for all $i \ge 1$. For all $1 \le i < j$, $v_{i,j} := (w_{\mathrm{in}},w,w) \cdot \conv(\varepsilon^k,s_i,s_j) \in L(M)$. Because $M$ is synchronous, $v_{i,j}$ is a valid convolution of some $(\mathbf{z},u,u')$; since tracks $1\dots k$ carry only $\pad$ in the suffix, $w_{\mathrm{in}} = \conv\mathbf{z}$ is a valid convolution of length $L$, proving $M'$ is synchronous. Because $w \in \Gamma^L$ contains no $\pad$, $v_{i,j} = \conv(\mathbf{z}, w s_i, w s_j)$, so $u_i := w s_i$ form an infinite clique of pairwise distinct words with $(\mathbf{z},u_i,u_j) \in R(M)$ for all $i < j$.

\emph{Completeness ($\supseteq$).} Suppose $(u_i)_{i \ge 1}$ are pairwise distinct in $\Gamma^*$ with $(\mathbf{z},u_i,u_j) \in R(M)$ for all $i < j$. Set $L := |\conv\mathbf{z}|$. Since $\Gamma^{\le L}$ is finite, discard finitely many terms so $|u_i| > L$, and by pigeonhole pass to an infinite subsequence sharing a common prefix $w \in \Gamma^L$: write $u_i = w s_i$ with $(s_i)_{i \ge 1}$ pairwise distinct in $\Gamma^+$. For each $i < j$, fix an accepting run $\rho_{i,j}$ of $M$ on $\conv(\mathbf{z},u_i,u_j) = \conv(\mathbf{z},w,w)\cdot \conv(\varepsilon^k,s_i,s_j)$ and color $\{i,j\}$ by the state $q_{i,j} \in Q$ reached at position $L$. By Ramsey's theorem~\cite{Ramsey30}, there is an infinite subsequence $i_1 < i_2 < \cdots$ and a state $q^* \in Q$ with $q_{i_a,i_b} = q^*$ for all $a < b$. From $\rho_{i_1,i_2}$ on $\conv(\mathbf{z},w,w)$ we obtain $q^* \in \delta'(I,\conv\mathbf{z})$, and the suffixes of $\rho_{i_a,i_b}$ witness $(s_{i_a},s_{i_b}) \in R_{q^*}$ for all $a < b$, giving $q^* \in F'$ and $\mathbf{z} \in R(M')$.

\emph{Size and $\NL$-computability.} Since $Q' = Q$, $I$ and $F'$ occupy fixed-length $|Q|$-bit vectors, the arity drops from $k{+}2$ to $k$, and mapping each $(p,\mathbf{a},q) \in \delta'$ to its first witness $(p,(\mathbf{a},c,c),q) \in \delta$ is injective, we have $|\delta'| \le |\delta|$ and $|M'| \le |M|$. To output $\delta'$ duplicate-free in deterministic $O(\log|M|)$ space even when $k$ is unbounded: for $k = 0$, output $\delta' = \emptyset$; for $k \ge 1$, iterate over input transition index $t = 1,\dots,|\delta|$, check that the $t$-th transition $(p,(\mathbf{a},c_1,c_2),q)$ satisfies $c_1 = c_2 \in \Gamma$ and $\mathbf{a} \ne \pad^k$ (scanning $j \in \{1,\dots,k\}$ in space $O(\log k) \le O(\log|M|)$), scan all earlier eligible diagonal indices $t' < t$ ($c'_1 = c'_2 \in \Gamma$), comparing $(p,\mathbf{a},q)$ coordinate-wise in $O(\log|M|)$ space (with symbol/position indexing) without storing $\mathbf{a}$, and stream $(p,\mathbf{a},q)$ if unduplicated. Finally, each $4|Q|$-state 2-tape $\NFA$ $M_q$ is logspace-enumerable from $M$, deciding whether $R(M_q)$ has an infinite directed clique is in $\NL$~\cite[Theorem~2.2 / Proposition~4.4]{BergstrasserGLZ22}, and by Immerman--Szelepcsényi~\cite{Immerman88,Szelepcsenyi88} ($\NL = \coNL$), outputting the exact $|Q|$-bit vector $F'$ is nondeterministically computable in space $O(\log|M|)$.
\end{proof}

\begin{proposition}\label{prop:word-upper}
For every $n \ge 1$, every word-automatic presentation $P$, and every formula $\varphi(\mathbf{z}) \in \Sigma_n[\exists,\Einf,\Eram]$ with $k$ free variables, one can nondeterministically compute in space $\expk{n-1}((|\varphi|\cdot|P|)^{O(1)})$ a synchronous $k$-tape $\NFA$ $M_\varphi$ recognizing $R_\varphi$.
\end{proposition}
\begin{proof}
By induction on $n \ge 1$. Using \cref{lem:prenex}, put $\varphi$ into block-prenex form $Q_1\mathbf{y}_1 \cdots Q_\ell\mathbf{y}_\ell : \psi$ with $\psi \in B\Sigma_{n-1}[\exists,\Einf,\Eram]$ (or $\Sigma_0$ for $n=1$) and $k' \le k + 2\ell = O(|\varphi|)$ free variables (accounting for all quantified and dummy Ramsey tracks). If $k = \ell = 0$, evaluate $\psi$ directly into a $1$-state $0$-tape $\NFA$; otherwise build a synchronous $k'$-tape $\NFA$ $M_\psi$ in space $\expk{n-1}((|\varphi|\cdot|P|)^{O(1)})$:
\begin{itemize}
  \item \emph{Base $n = 1$ ($\psi \in \Sigma_0$)}: Refining~\cite[Lemma~4.4]{KlimmerKP26} for synchronicity under negation, each state tracks $(s_i,d_i)_{i \in [k']} \in (Q_{M_U} \times \{0,1\})^{k'}$ ($d_i = 1$ marks $\pad$ on track~$i$, forbidding later symbols in $\Gamma$), a powerset state $X_\alpha \subseteq Q_{M_{R_\alpha}}$ per atomic relation $R_\alpha$ (stuttering unchanged on $\pad$-only positions of its projected tracks), and a bit $e_\beta$ per $(y_p{=}y_q)$, in $O(|\varphi|\cdot|P|)$ space.
  \item \emph{Step $n \ge 2$}: $\psi$ is a Boolean combination of $m \le |\psi|$ subformulas $\chi_1,\dots,\chi_m \in \Sigma_{n-1}$. By IH, each $M_{\chi_j}$ is computable in space $S_j = \expk{n-2}((|\chi_j|\cdot|P|)^{O(1)})$, hence has size $|M_{\chi_j}| \le 2^{c S_j} = \expk{n-1}((|\psi|\cdot|P|)^{O(1)})$ for a fixed constant~$c$. Simulate each $M_{\chi_j}$-machine with an $O(S_j)$-bit output-length cap $2^{c S_j}$ (rejecting immediately if a non-accepting branch overflows, preserving the worst-case space bound across all reachable configurations), store all $M_{\chi_j}$ on the work tape, then output the synchronous powerset-product $\NFA$ $M_\psi$ with states $((s_i,d_i)_{i \in [k']}, (X_j)_{j \in [m]})$ (each $X_j$ stuttering on $\pad$-only positions of $\chi_j$'s free variables, and closed $0$-tape $\chi_j$ evaluated directly via $I_{M_{\chi_j}} \cap F_{M_{\chi_j}} \ne \emptyset$).
\end{itemize}
Applying \cref{lem:comp}(2) to the $\NL$-computable length-non-increasing eliminators $g_0$ ($\exists$,~\cite[Lemma~4.5]{KlimmerKP26}), $g_1$ ($\Einf$,~\cite[Lemma~4.6]{KlimmerKP26}, both with the streaming deduplication of \cref{lem:word-ramsey}), and $g_2$ ($\Eram$, \cref{lem:word-ramsey}) along $x \in \{0,1,2\}^\ell$ via \cref{lem:comp}(1) gives space $O((\ell{+}1)\cdot\expk{n-1}((|\varphi|\cdot|P|)^{O(1)})) = \expk{n-1}((|\varphi|\cdot|P|)^{O(1)})$.
\end{proof}

\begin{proof}[Proof of Theorem~\ref{thm:word-ramsey}]
\emph{Upper bound}: For a sentence $\varphi$, \cref{prop:word-upper} computes the $0$-tape $\NFA$ $M_\varphi$ in space $\expk{n-1}((|\varphi|\cdot|P|)^{O(1)})$; testing $I_{M_\varphi} \cap F_{M_\varphi} \ne \emptyset$ in $O(\log|M_\varphi|)$ space via \cref{lem:comp}(1) and Savitch's theorem~\cite{Savitch70} gives $(n{-}1)$-$\EXPSPACE$. (Non-injective presentations follow from \cref{cor:noninj}.)
\emph{Lower bound}: By~\cite[Theorem~4.13]{KlimmerKP26}, there is a fixed $(n{-}1)$-$\EXPSPACE$-hard sentence $\exists^\infty y_1 \neg \exists^\infty y_2 \cdots \neg \exists^\infty y_n : \psi \in \Sigma_n[\Einf]$. Replacing each $\Einf y_i$ by $\Eram y_i, z_i$ (dummy $z_i \notin \fv(\psi)$) gives an equivalent fixed sentence in $\Sigma_n[\Eram]$ (and at $n = 1$, a single $\Eram y_1, z_1 : \psi$ with $\psi \in \Sigma_0$, giving $\PSPACE$-hardness in \cref{tab:landscape} via Boolean matrices, whereas positive single-atom binary $\Eram x,y:R(x,y)$ is in $\NL$~\cite{BergstrasserGLZ22}).
\end{proof}

\begin{corollary}[Non-Injective Presentations]\label{cor:noninj}
\begin{enumerate}
  \item Model checking $\Sigma_n[\exists,\Einf,\Eram]$ over \emph{arbitrary (non-injective)} word-automatic presentations $P = (\Gamma,M_U,M_\approx,(M_R)_{R\in\tau})$ remains $(n{-}1)$-$\EXPSPACE$-complete for every $n \ge 1$.
  \item For pure $\FO$ ($\Sigma_n[\exists]$), all four upper bounds in \cref{tab:landscape} (word, finite tree, $\omega$-word, and $\omega$-tree) hold verbatim for arbitrary non-injective presentations.
\end{enumerate}
\end{corollary}
\begin{proof}
(1)~Fix a linear order on $\Gamma$ and let $<_{\mathrm{llex}}$ be the length-lexicographic well-order on $\Gamma^*$. The relation $\{(v,u) \mid v <_{\mathrm{llex}} u\}$ is recognized by a $5$-state synchronous $\mathrm{DFA}$ over $\Gamma_\pad^2$ (tracking $v = u$ so far, $v <_{\mathrm{lex}} u$ at first mismatch, $v >_{\mathrm{lex}} u$ at first mismatch, $|v| < |u|$ once $v$ hits $\pad$ before $u$, or dead). Since $v <_{\mathrm{llex}} u \Rightarrow |v| \le |u|$, track $u$ never pads; adding one $\pad$-finished accepting state to $M_U$ (entered on $\pad$ from $F_{M_U}$, including $I_{M_U} \cap F_{M_U}$ for $v = \varepsilon$, with a $\pad$-self-loop) and projecting $\{(v,u) \mid v \in L(M_U),\; v <_{\mathrm{llex}} u,\; (v,u) \in R(M_\approx)\}$ onto $u$ yields a $1$-tape $\NFA$ $B$ with $|Q_B| \le 5(|Q_{M_U}|{+}1)|Q_{M_\approx}| = O(|P|^2)$ recognizing all non-minimal representatives. Because $M_\approx$ is a congruence, restricting to $L_{\mathrm{rep}} := L(M_U) \setminus L(B)$ gives an isomorphic injective structure. At \emph{every} level $n \ge 1$ of \cref{prop:word-upper}, augmenting each track $i \in [k']$ of $M_\psi$ with a powerset component $Y_i \subseteq Q_B$ (stuttering unchanged whenever track~$i$ reads $\pad$) enforcing $y_i \notin L(B)$ (and evaluating $y_p = y_q$ syntactically on $L_{\mathrm{rep}}$) adds $O(|\varphi|\cdot|P|^2)$ bits to each state, which remains polynomial space at $n = 1$ and is absorbed into $\expk{n-1}(N^{O(1)})$ for $n \ge 2$. Deciding whether $|L_{\mathrm{rep}}|$ is finite or infinite (for \cref{lem:prenex}) is reachability/cycle search on $Q_{M_U} \times 2^{Q_B}$ ($2^{O(|P|^2)}$ states, $O(|P|^2)$-space transition checks), hence in $\PSPACE$.
(2)~For pure $\Sigma_n[\exists]$, no cardinality check is needed and evaluating every equality atom $x = y$ directly via $M_\approx$ (of size $\le |P|$) leaves all four asymptotic complexity bounds in \cref{tab:landscape} unchanged since $\exists$ ignores duplicate representatives.
\end{proof}

\section{Tree-Automatic Structures: Exact Dichotomy for \texorpdfstring{$\Einf$}{inf} vs.\ \texorpdfstring{$\Eram$}{ram}}\label{sec:tree}

We now prove Theorems~\ref{thm:tree-fo}--\ref{thm:tree-mod}. Unlike words, trees admit two-way branching along an unbounded fringe $\partial D(w)$, so $\Eram$ on $\NFTA$s costs $+1$ exponential over $\Einf$ without $\TOWER$ collapse.

\subsection{Upper Bounds via \texorpdfstring{$2|Q|$}{2|Q|}-State Fringe Elimination}\label{sec:tree-upper}

\begin{lemma}[Boolean Combination into a $\DTA$]\label{lem:tree-bool}
Let $M_U$ be an $\NFTA$ over $\Gamma$, and let $M_1,\dots,M_m$ be synchronous $\NFTA$s over $\Gamma$ recognizing $R_{\chi_1},\dots,R_{\chi_m}$ on non-empty subsets of $k \ge 1$ variables (including a 2-state synchronous $\DTA$ for each equality atom $y_i = y_j$). For any Boolean combination $\psi(y_1,\dots,y_k)$ of $\chi_1,\dots,\chi_m$ (with closed subformulas already evaluated to $\{0,1\}$), setting $S := |Q_{M_U}| + \sum_{j=1}^m |Q_{M_j}|$, one can deterministically construct a synchronous $k$-tape $\DTA$ $M_\psi$ recognizing $R_\psi$ with $|Q_{M_\psi}| \le 2^{k|Q_{M_U}| + k + m + \sum_j |Q_{M_j}|} = 2^{O(k|Q_{M_U}| + S)}$ states and $|\Delta_{M_\psi}| \le |\Gamma_\pad^k|\cdot |Q_{M_\psi}|^{r_{\max}}$ transitions, in time polynomial in $|\psi| \cdot |Q_{M_\psi}|^{r_{\max}} \cdot |\Gamma_\pad^k| \cdot (|M_U| + \sum_{j=1}^m |M_j|)$.
\end{lemma}
\begin{proof}
Standard bottom-up powerset construction running $k$ determinized copies of $M_U$ (each with 1 bit $d_i \in \{0,1\}$ distinguishing $\pad$-leaves from valid subtrees in $T_\Gamma$, enforcing valid-convolution structure) in parallel with determinized copies of $M_1,\dots,M_m$ (each carrying a $\bot$-sentinel bit marking pure-$\pad$ subtrees on its projected variable subset, contributing at most $2^{|Q_{M_j}|}+1 \le 2^{|Q_{M_j}|+1}$ states). A state $((Y_i,d_i)_{i \in [k]},(X_j)_{j \in [m]})$ is accepting iff every $d_i = 1$, every $Y_i \cap F_{M_U} \ne \emptyset$, and $\psi$ evaluates to $1$ under $\chi_j \mapsto \one[X_j \cap F_{M_j} \ne \emptyset]$.
\end{proof}

\begin{lemma}[Tree $\exists$ and $2|Q|$-State $\Einf$ Elimination]\label{lem:tree-elim}
Let $M = (Q,\Gamma_\pad^{k+1},\Delta,F)$ be a synchronous $(k{+}1)$-tape $\NFTA$ recognizing $R \subseteq T_\Gamma^{k+1}$.
\begin{enumerate}
  \item One can construct in $\mathrm{poly}(|M|)$ time a synchronous $k$-tape $\NFTA$ $M'_\exists$ with state set $Q$ recognizing $\llbracket \exists x : R(\mathbf{z},x) \rrbracket$ (or directly the truth value when $k = 0$).
  \item One can construct in time $O(2^{r_{\max}}|M| + \mathrm{poly}(|M|))$ a synchronous $k$-tape $\NFTA$ $M'_\infty$ with state set $Q \times \{0,1\}$ ($2|Q|$ states, $\le 2^{r_{\max}}|\Delta|$ transitions) recognizing $\llbracket \Einf x : R(\mathbf{z},x) \rrbracket$ (or truth value if $k{=}0$).
\end{enumerate}
\end{lemma}
\begin{proof}
Define the fringe sets $E_\exists := \{q \in Q \mid \exists h \in T_\Gamma : q \in \Delta^*_M(\conv(\varepsilon^k,h))\}$ and $E_\infty := \{q \in E_\exists \mid |\{h \in T_\Gamma \mid q \in \Delta^*_M(\conv(\varepsilon^k,h))\}| = \infty\}$, where $\conv(\varepsilon^k,h)$ prepends $\pad^k$ to every node of $h$. Compute $E_\exists$ by bottom-up reachability in time $O(|M|)$. Form the directed graph $G_{\mathrm{step}} = (E_\exists,E)$ with $(p,q) \in E$ iff some $((p_1,\dots,p_d),(\pad^k,a),q) \in \Delta$ has $a \in \Gamma$, $d = \rk(a) \ge 1$, all $p_i \in E_\exists$, and $p = p_j$ for some $j$. Then $q \in E_\infty$ iff some $r \in E_\exists$ has a non-empty cycle $r \to^+ r$ and a path $r \to^* q$ in $G_{\mathrm{step}}$: ($\Leftarrow$) yields a height-increasing context $C'[C^m[h_0]]$; ($\Rightarrow$) any infinite set of ranked trees has a tree of height $> |Q|$, whose accepting run repeats a state along a root-to-leaf path. Thus $E_\infty$ is computed via SCC detection in time $O(|M|)$.

For $k = 0$, $\exists x:R(x) \iff F \cap E_\exists \ne \emptyset$ and $\Einf x:R(x) \iff F \cap E_\infty \ne \emptyset$. For $k \ge 1$, define $M'_\infty = (Q \times \{0,1\},\Gamma_\pad^k,\Delta'_\infty,F \times \{1\})$ as follows (and $M'_\exists$ by omitting the bit): for every $\mathbf{a} \in \Gamma_\pad^k$ (rank $r := \rk(\mathbf{a})$), $c \in \Gamma \cup \{\pad\}$ (rank $r_c := \rk(c)$), and $(b_1,\dots,b_r) \in \{0,1\}^r$:
\begin{itemize}
  \item if $r_c \le r$: for every $((q_1,\dots,q_r),(\mathbf{a},c),q) \in \Delta$, add $(((q_1,b_1),\dots,(q_r,b_r)),\mathbf{a},(q,\bigvee_{j=1}^r b_j))$;
  \item if $r_c > r$: for every $((q_1,\dots,q_{r_c}),(\mathbf{a},c),q) \in \Delta$ with $q_{r+1},\dots,q_{r_c} \in E_\exists$, let $b_{\mathrm{fr}} := \bigvee_{j=r+1}^{r_c} \one[q_j \in E_\infty]$, and add $(((q_1,b_1),\dots,(q_r,b_r)),\mathbf{a},(q,(\bigvee_{j=1}^r b_j) \vee b_{\mathrm{fr}}))$.
\end{itemize}
For any $\mathbf{t} \in T_\Gamma^k$ with $D := \dom(\conv\mathbf{t})$ and partial labeling $w : D \to \Gamma \cup \{\pad\}$, let $\partial D(w) := \{u\cdot j \mid u \in D,\; w(u) \in \Gamma,\; \rk((\conv\mathbf{t})(u)) < j \le \rk(w(u))\}$ be its fringe.
(\emph{Soundness}) Any accepting run of $M'_\infty$ on $w_{\mathrm{in}}$ yields $w : \dom(w_{\mathrm{in}}) \to \Gamma \cup \{\pad\}$ and fringe states $q_v \in E_\exists$ with at least one $q_{v_0} \in E_\infty$; plugging fixed witness trees for $v \ne v_0$ and infinitely many witness trees for $v_0$ yields infinitely many $s \in T_\Gamma$ accepted by $M$ on $(w_{\mathrm{in}},s)$, certifying synchronicity ($w_{\mathrm{in}} = \conv\mathbf{t}$) and $\Einf x : R(\mathbf{t},x)$.
(\emph{Completeness}) Given infinitely many $s$ with $(\mathbf{t},s) \in R(M)$, by pigeonhole infinitely many share the same restriction $w := s|_D$ and the same run restriction $\rho^* := \rho_s|_{D \cup \partial D(w)}$; since $s$ is determined by $(w,(s \downarrow v)_{v \in \partial D(w)})$ and $\partial D(w)$ is finite, some $v_0 \in \partial D(w)$ takes infinitely many distinct subtrees, so $\rho^*(v_0) \in E_\infty$ while all $\rho^*(v) \in E_\exists$, lifting $\rho^*|_D$ to an accepting run of $M'_\infty$.
\end{proof}

\begin{lemma}[Tree Prefix-Synchronized Ramsey Lemma ($2|Q|$ States)]\label{lem:tree-ramsey}
From a synchronous $(k{+}2)$-tape $\NFTA$ $M = (Q,\Gamma_\pad^{k+2},\Delta,F)$ recognizing $R \subseteq T_\Gamma^{k+2}$, one can construct a synchronous $k$-tape $\NFTA$ $M'_{\mathrm{ram}}$ with state set $Q \times \{0,1\}$ ($2|Q|$ states and $\le 2^{r_{\max}}|\Delta|$ transitions) recognizing $\llbracket \Eram x,y : R(\mathbf{z},x,y) \rrbracket$ (or directly the truth value when $k = 0$), in time $2^{\mathrm{poly}(|M|)}$ for general $\NFTA$s and in time $\mathrm{poly}(|M|) + O(2^{r_{\max}}|M|)$ if $M$ is a $\DTA$.
\end{lemma}
\begin{proof}
Define the diagonal and clique fringe sets (see \cref{fig:prefix-ramsey}(b)):
\begin{align*}
  E_{\mathrm{diag}} &:= \{q \in Q \mid \exists h \in T_\Gamma : q \in \Delta^*_M(\conv(\varepsilon^k,h,h))\}, \\
  E_{\mathrm{ram}} &:= \{q \in Q \mid R_q := \{(h_1,h_2) \in T_\Gamma^2 \mid q \in \Delta^*_M(\conv(\varepsilon^k,h_1,h_2))\}\text{ has an }\infty\text{-clique}\}.
\end{align*}
Compute $E_{\mathrm{diag}}$ by bottom-up reachability on diagonal transitions $((\vec{p}),(\pad^k,a,a),q) \in \Delta$ ($a \in \Gamma$) in time $O(|M|)$. For each $q \in Q$, obtain $M_q$ by restricting $M$ to $\{\pad\}^k \times \Gamma_\pad^2$, setting accepting set $\{q\}$, and intersecting with the 3-state valid-convolution $\DTA$ $D_{\mathrm{conv}}$ (each letter $(b_1,b_2)$ uniquely determines all child $D_{\mathrm{conv}}$-states, so $|\Delta_{M_q}| \le |\Delta|$ with no $3^{r_{\max}}$ blowup, and $M_q$ remains a $\DTA$ if $M$ is a $\DTA$). By Bergsträßer et al.~\cite[Theorems~2.3--2.4 / Propositions~5.3--5.4]{BergstrasserGLZ22} and our inert-$\perp$ unbounded-rank refinement (\cref{app:tree-dta}.5), deciding whether $R(M_q)$ has an infinite directed clique takes time $2^{\mathrm{poly}(|M|)}$ for general $\NFTA$s and time $\mathrm{poly}(|M|)$ if $M$ is a $\DTA$. Concretely, whereas expanding $\perp$ into arbitrary child-state vectors in~\cite[Proposition~5.4]{BergstrasserGLZ22} would incur a $|Q_{M_q}|^{r_{\max}}$ blowup for unbounded $r_{\max}$, our refinement keeps $\perp$ strictly inert ($\perp \to (\perp,\dots,\perp)$) and requires an active second component $s \in Q_{M_q}$ at every ordinary node, capping non-$\#$ transitions at $|\Delta_{M_q}|(|\Delta_{M_q}|+1)^3$ independent of $r_{\max}$. Intersecting with $\mathrm{Enc}_\Gamma$ via a $3$-state track-presence mode and a $1$-bit progress flag selecting one child $i^* \in \{0,\dots,r{-}1\}$ ($r$ choices, not $2^r$) yields a ranked-tree $\mathrm{NBTA}$ of $O(|Q_{M_q}|^4)$ states and $O((1{+}r_{\max})|\Delta_{M_q}|^4 + |Q_{M_q}|^2)$ transitions, whose $2$-player Büchi-game emptiness takes $\mathrm{poly}(|M_q|)$ time.

For $k = 0$, $\Eram x,y:R(x,y) \iff F \cap E_{\mathrm{ram}} \ne \emptyset$. For $k \ge 1$, construct $M'_{\mathrm{ram}} = (Q \times \{0,1\},\Gamma_\pad^k,\Delta'_{\mathrm{ram}},F \times \{1\})$ as in \cref{lem:tree-elim}(2) on diagonal labels $(\mathbf{a},c,c)$ ($c \in \Gamma \cup \{\pad\}$), with fringe $q_{r+1},\dots,q_{r_c} \in E_{\mathrm{diag}} \cup E_{\mathrm{ram}}$ and $b_{\mathrm{fr}} := \bigvee_{j=r+1}^{r_c} \one[q_j \in E_{\mathrm{ram}}]$.

\emph{Soundness ($\subseteq$).} An accepting run of $M'_{\mathrm{ram}}$ yields $w$ and fringe states $q_v \in E_{\mathrm{diag}} \cup E_{\mathrm{ram}}$ with some $q_{v_0} \in E_{\mathrm{ram}}$. For each $v$ with $q_v \in E_{\mathrm{ram}}$ choose an infinite clique $(h_{i,v})_{i \ge 1}$ in $R_{q_v}$; for $q_v \in E_{\mathrm{diag}} \setminus E_{\mathrm{ram}}$ fix a single witness $h_v$ and set $h_{i,v} := h_v$ for all $i$. Gluing $(h_{i,v})_v$ onto $w$ gives pairwise distinct trees $(s_i)_{i \ge 1}$ (distinguished at $v_0$) such that $(w_{\mathrm{in}},s_i,s_j) \in L(M)$ for all $i < j$, certifying synchronicity and $\Eram x,y : R(\mathbf{t},x,y)$.

\emph{Completeness ($\supseteq$).} Let $(s_i)_{i \ge 1}$ be pairwise distinct with $(\mathbf{t},s_i,s_j) \in R(M)$ for all $i < j$, and $D := \dom(\conv\mathbf{t})$. By pigeonhole, pass to an infinite subsequence sharing a common restriction $w := s_i|_D$, with fringe $\partial D(w) = \{v_1,\dots,v_p\}$ ($p \ge 1$). Iterating over $r = 1,\dots,p$, refine to a further infinite subsequence in which $(s_i \downarrow v_r)_{i \ge 1}$ is either \emph{constant} ($= h_r$) or \emph{pairwise distinct}; at least one $v_{r_0}$ must be pairwise distinct. For each $i < j$, choose an accepting run $\rho_{i,j}$ of $M$ on $\conv(\mathbf{t},s_i,s_j)$ and color $\{i,j\}$ by $\rho_{i,j}|_{D \cup \partial D(w)} \in Q^{D \cup \partial D(w)}$. By Ramsey's theorem~\cite{Ramsey30}, pass to a monochromatic infinite subsequence with common restriction $\rho^*$. Then $\rho^*(v_r) \in E_{\mathrm{diag}}$ on constant slots, $\rho^*(v_r) \in E_{\mathrm{ram}}$ on distinct slots (incl.\ $v_{r_0}$), and $\rho^*(\varepsilon) \in F$, giving an accepting run of $M'_{\mathrm{ram}}$ on $\conv\mathbf{t}$.
\end{proof}

\begin{proposition}[Tree-Automatic Upper Bounds]\label{prop:tree-upper}
Let $P$ be a tree-automatic presentation, $\varphi(\mathbf{z}) \in \Sigma_n[\exists,\Einf,\Eram]$ ($n \ge 1$) with $k \ge 0$ free variables, and $N := |\varphi|\cdot|P|$.
\begin{enumerate}
  \item One can deterministically compute a synchronous $k$-tape $\NFTA$ $M_\varphi$ recognizing $R_\varphi$ with $|Q_{M_\varphi}| \le \expk{n}(O(N))$ and $|\Delta_{M_\varphi}| \le \expk{n}(O(N^2))$ (or the truth value when $k = 0$) in time $\expk{n}(N^{O(1)})$ if $\varphi \in \Sigma_n[\exists,\Einf]$, and in time $\expk{n+1}(N^{O(1)})$ if $\varphi \in \Sigma_n[\exists,\Einf,\Eram]$.
  \item If $\varphi = \Eram x,y : \psi(x,y)$ with $\psi \in \Sigma_0$, then $\calS(P) \models \varphi$ is decidable in $1$-$\EXPTIME$.
\end{enumerate}
\end{proposition}
\begin{proof}
By induction on $n \ge 1$. Put $\varphi$ into block-prenex form $Q_1\mathbf{y}_1 \cdots Q_\ell\mathbf{y}_\ell : \psi$ (\cref{lem:prenex}) and recursively evaluate all closed subformulas of $\psi$ to $\{0,1\}$; if $k = \ell = 0$ (so $k' = 0$), return the evaluated Boolean value of $\psi$ directly. Otherwise ($k' \ge 1$), by \cref{lem:tree-bool} (for $n=1$) and the IH plus \cref{lem:tree-bool} (for $n \ge 2$, where each $\Sigma_{n-1}$ subformula $\chi_j$ (even with $\Eram$) is built in time $\expk{n}(N^{O(1)})$ with $|Q_{M_{\chi_j}}| \le \expk{n-1}(O(N))$, and $r_{\max} \le N$ only multiplies the exponent by $N$), we obtain a $\DTA$ $M_\psi$ with $|Q_{M_\psi}| \le \expk{n}(O(N))$ and $|\Delta_{M_\psi}| \le \expk{n}(O(N^2))$ in time $\expk{n}(N^{O(1)})$. Eliminating $Q_\ell,\dots,Q_1$ via Lemmas~\ref{lem:tree-elim} and~\ref{lem:tree-ramsey} grows states by at most $2^\ell$ and transitions by at most $2^{\ell r_{\max}} \le 2^{N^2}$, keeping $|Q_i| \le \expk{n}(O(N))$ and $|\Delta_i| \le \expk{n}(O(N^2))$ at \emph{every} step $i \le \ell$, even for $\Eram$. Each $\exists/\Einf$ step takes time $\expk{n}(N^{O(1)})$, and each $\Eram$ step takes time $2^{\mathrm{poly}(|M_{i-1}|)} = \expk{n+1}(N^{O(1)})$ in general, but only $\mathrm{poly}(|M_\psi|) = \expk{1}(N^{O(1)})$ when $n = 1, \ell = 1$ because $M_\psi$ is a $\DTA$.
\end{proof}

\subsection{Level-\texorpdfstring{$k$}{k} Stockmeyer Address Trees with Dual Carry Bits}\label{sec:tree-addr}

\begin{figure}[t]
\centering
\resizebox{0.71\textwidth}{!}{%
\begin{tikzpicture}[>=Stealth, font=\footnotesize]
  \begin{scope}[xshift=0cm, yshift=0cm]
    \node[font=\small\bfseries] at (2.6, 3.35) {(a) Level-$k$ Address Tree ($k \ge 2$; $\star_{\mathrm{in}}, \star_{\mathrm{out}}$)};
    \node[draw, rounded corners=2pt, fill=blue!8, inner sep=2.2pt, font=\scriptsize] (c0) at (1.0, 2.60) {$\mathrm{cell}_{k,a_0,\star_{\mathrm{in}},\star_{\mathrm{out}}}$};
    \node[draw, rounded corners=2pt, fill=blue!8, inner sep=2.2pt, font=\scriptsize] (c1) at (2.45, 1.65) {$\mathrm{cell}_{k,a_1,\star_{\mathrm{in}},\star_{\mathrm{out}}}$};
    \node at (3.45, 0.90) {$\ddots$};
    \node[draw, rounded corners=2pt, fill=blue!8, inner sep=2.2pt, font=\scriptsize] (cn) at (4.35, 0.20) {$\mathrm{cell}_{k,a_{N-1},\dots}$};
    \node[draw, circle, fill=gray!15, inner sep=1.2pt, font=\scriptsize] (endk) at (5.55, -0.55) {$\mathrm{end}_k$};

    \node[draw, isosceles triangle, shape border rotate=90, fill=green!12, inner sep=1pt, minimum width=0.85cm, font=\scriptsize] (r0) at (-0.15, 1.50) {$R_0$};
    \node[draw, isosceles triangle, shape border rotate=90, fill=green!12, inner sep=1pt, minimum width=0.85cm, font=\scriptsize] (r1) at (1.25, 0.55) {$R_1$};
    \node[draw, isosceles triangle, shape border rotate=90, fill=green!12, inner sep=1pt, minimum width=0.85cm, font=\scriptsize] (rn) at (3.05, -0.75) {$R_{N-1}$};

    \draw[->] (c0) -- (r0); \draw[->] (c0) -- (c1);
    \draw[->] (c1) -- (r1); \draw[->] (c1) -- (3.18, 1.08);
    \draw[->] (3.72, 0.68) -- (cn); \draw[->] (cn) -- (rn); \draw[->] (cn) -- (endk);
    \node[font=\scriptsize, text=green!45!black, align=left] at (0.65, -0.68) {$R_r \in \calT_{k-1}$ ($N{=}N_{k-1}$)\\$R_{r+1}{=}R_r{+}1$};
    \node[font=\scriptsize, text=blue!65!black, align=left] at (4.35, 2.55) {$\star_{\mathrm{out}}$: pred.\ in $(A_r,A_{r+1})$\\$\star_{\mathrm{in}}$: succ.\ in $(A_{r-1},A_r)$};
  \end{scope}

  \begin{scope}[xshift=6.8cm, yshift=0cm]
    \node[font=\small\bfseries] at (3.5, 3.35) {(b) Succinct Level-$n$ Counter BGLZ Gadget};
    \draw[thick, fill=gray!12, rounded corners=4pt] (1.6, 2.85) -- (0.3, 1.55) -- (2.9, 1.55) -- cycle;
    \node at (1.6, 2.05) {$a(s)$};
    \node[circle, draw=red!75!black, fill=orange!25, inner sep=1.5pt, thick] (u) at (2.3, 1.55) {$u$};
    \node[font=\scriptsize, text=red!75!black, anchor=west] (flbl) at (3.15, 2.25) {frontier $(c,a)$: $I_u = 0$};
    \draw[->, red!75!black, densely dashed] (flbl.west) to[out=180, in=45] (u);

    \draw[thick, dashed, fill=orange!8] (2.3, 1.32) -- (0.55, -0.65) -- (5.55, -0.65) -- cycle;
    \node[circle, draw=black, fill=white, inner sep=1.2pt] (v) at (3.15, 0.50) {$v$};
    \node[circle, draw=black, fill=white, inner sep=1.2pt] (v1) at (1.85, -0.35) {$v{\cdot}1$};
    \node[circle, draw=black, fill=white, inner sep=1.2pt] (v2) at (4.45, -0.35) {$v{\cdot}2$};
    \draw[->, thick] (u) -- (v);
    \draw[->, thick] (v) -- node[above left, font=\scriptsize, pos=0.52, fill=orange!8, inner sep=1pt] {$I_{v\cdot 1}{=}I_v$} (v1);
    \draw[->, thick] (v) -- node[above right, font=\scriptsize, pos=0.45, fill=white, inner sep=1pt] {$I_{v\cdot 2}{=}(I_v{+}1)\bmod N_n$} (v2);

    \node[draw, rounded corners=2pt, fill=blue!10, font=\scriptsize, align=center, inner sep=2.5pt] (dec) at (5.85, 1.15) {$\delta_t(v) = \tau$ (in $t$)\\$\bullet$-cell $A_p = I_{\mathrm{cell}} = I_v$};
    \draw[->, blue!70!black, thick] (v) to[out=25, in=195] (dec.west);
    \node[font=\scriptsize, text=orange!60!black] at (3.35, -0.92) {Witness $z$ expands $\circ$-slots with $I_v, I_{\mathrm{cell}} \in \calT_n$ inside $t \downarrow u$};
  \end{scope}
\end{tikzpicture}%
}
\caption{(a)~Level-$k$ Stockmeyer spine with dual carries $(\star_{\mathrm{in}},\star_{\mathrm{out}})$ (\cref{lem:stockmeyer}). (b)~Succinct Level-$n$ BGLZ gadget (Thm.~\ref{thm:tree-ramsey}): varying $(t_{k-1},t_{N_n})$ sweeps $I_{v_{N_n}} = N_n - k$ over all $N_n$ cells of $\tau = \delta_{t_{N_n}}(v_{N_n})$.}\label{fig:tree-gadgets}
\end{figure}
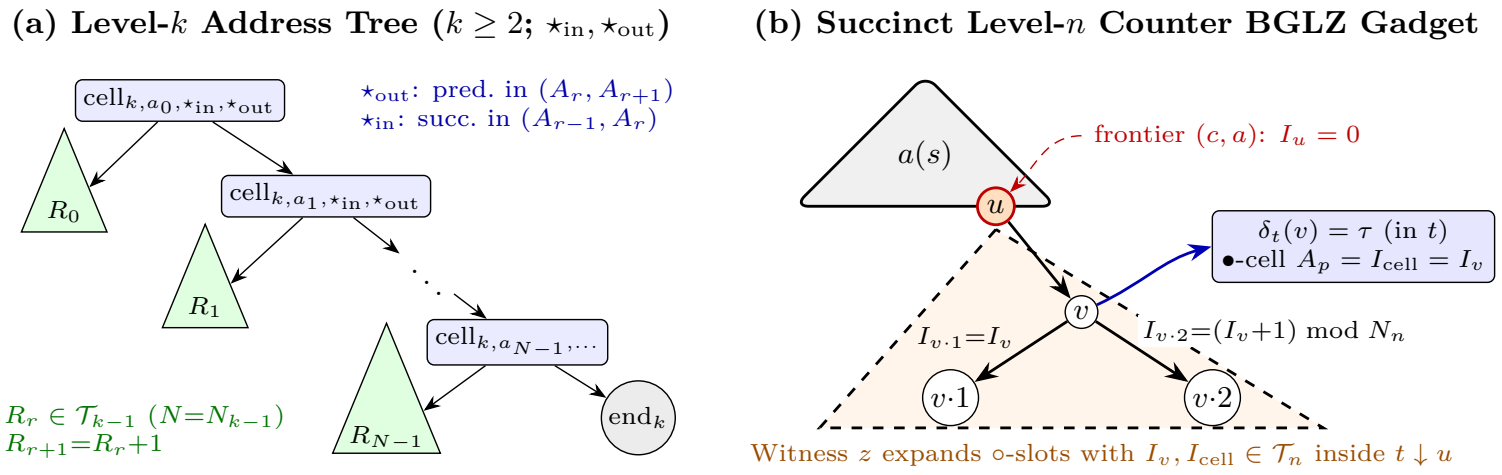

To prove matching fixed-sentence lower bounds on trees, we adapt Stockmeyer's yardstick construction~\cite{Stockmeyer74} to finite ranked trees. Fix an input length $m \ge 1$ and set $N_0 := m$, $N_k := 2^{N_{k-1}} = \expk{k}(m)$ for $k \ge 1$. Inductively define the class $\calT_k$ of \emph{valid Level-$k$ address trees} encoding $a \in \{0,\dots,N_k - 1\}$ (LSB-first):
\begin{itemize}
  \item \emph{Level $1$}: a chain of length $m$ over rank-1 $\{0_1,1_1\}$ ending in rank-0 leaf $\mathrm{end}_1$, encoding $a = \sum_{j=0}^{m-1} a_j 2^j$.
  \item \emph{Level $k \ge 2$}: a right-leaning spine of $N_{k-1}$ binary nodes $\mathrm{cell}_{k,b,\star_{\mathrm{in}},\star_{\mathrm{out}}}$ ($b,\star_{\mathrm{in}},\star_{\mathrm{out}} \in \{0,1\}$) ending in $\mathrm{end}_k$, where the $r$-th cell's left child $R_r \in \calT_{k-1}$ encodes the exact index $r \in \{0,\dots,N_{k-1}-1\}$ ($R_0 = 0$, $R_{N_{k-1}-1} = N_{k-1}-1$, $R_{r+1} = R_r + 1$), and the carry bits satisfy the \emph{canonical carry invariant}: $\star_{\mathrm{out}} = 1$ uniquely at the first $0$-bit along the spine (preceded only by $1$'s; nowhere if all-$1$), and $\star_{\mathrm{in}} = 1$ uniquely at the first $1$-bit along the spine (preceded only by $0$'s; nowhere if all-$0$). Because this invariant depends solely on the tree's own bits (independent of neighbors) and is verifiable locally in $O(1)$ automaton states, the \emph{two independent carry bits} $(\star_{\mathrm{in}},\star_{\mathrm{out}})$ allow a tree $A_r$ on a spine $A_0,A_1,A_2,\dots$ to simultaneously mark its carry-flip position as successor $U_2$ in $(A_{r-1},A_r)$ ($\star_{\mathrm{in}}=1$) and as predecessor $U_1$ in $(A_r,A_{r+1})$ ($\star_{\mathrm{out}}=1$) without conflict (\cref{fig:tree-gadgets}(a)).
\end{itemize}
Relative to a host tree $T$ containing pairwise disjoint Level-$k$ subtrees ($1 \le k \le K$, $K$ fixed), a \emph{Level-$k$ pair selector} $X$ has $\dom(X) = \dom(T)$ and marks the roots of exactly two disjoint Level-$k$ subtrees $U_1$ (tagged $\mathsf{L}$) and $U_2$ (tagged $\mathsf{R}$).

\begin{lemma}[Inductive Comparison and Successor Formulas]\label{lem:stockmeyer}
Fix $K \ge 1$. Given $m$ in unary, one can construct in $\mathrm{poly}(m)$ time a tree-automatic presentation (over a fixed signature depending only on $K$) with fixed formulas $\mathrm{Neq}_k,\mathrm{BadSucc}_k,\mathrm{BadSucc}^{\bmod}_k \in \Sigma_{k-1}[\exists]$ and $\mathrm{Eq}_k := \neg\mathrm{Neq}_k \in \Pi_{k-1}[\exists]$ ($1 \le k \le K$) such that whenever $X$ is a Level-$k$ pair selector marking $(U_1,U_2)$ in host tree $T$ with $U_1,U_2 \in \calT_k$ (i.e.\ all Level-$j$ subtrees inside $U_1,U_2$ are valid):
$T,X \models \mathrm{Eq}_k \iff \val(U_1) = \val(U_2)$,
$T,X \models \mathrm{BadSucc}_k \iff \val(U_2) \ne \val(U_1) + 1$, and
$T,X \models \mathrm{BadSucc}^{\bmod}_k \iff \val(U_2) \ne (\val(U_1)+1) \bmod N_k$.
\end{lemma}
\begin{proof}
By induction on $k = 1,\dots,K$.
\emph{Base $k = 1$ ($\Sigma_0$)}: $\mathrm{Neq}_1(T,X)$ is a single atomic relation recognized by an $O(m)$-state $\NFTA$ that guesses $i \in \{0,\dots,m{-}1\}$ and $b \in \{0,1\}$ at the lowest common ancestor (LCA) of $U_1,U_2$ and checks bit $i$ of $U_1$ is $b$ and bit $i$ of $U_2$ is $1{-}b$. Similarly, $\mathrm{BadSucc}_1$ (resp.\ $\mathrm{BadSucc}^{\bmod}_1$) is a single $O(m)$-state $\NFTA$ guessing $i \in \{0,\dots,m{-}1\}$, a prefix carry flag $f \in \{\text{all1},\text{has0}\}$ ($f = \text{all1}$ if $i=0$), and bit $b$ of $U_1[i]$, verifying that $U_1[0..i{-}1]$ matches $f$ while $U_2[i]$ violates the incremented bit (plus accepting if $U_1$ is all-$1$ for non-modular $\mathrm{BadSucc}_1$).

\emph{Step $k \ge 2$}: Since $U_1,U_2$ are valid Level-$k$ trees listing all $0\dots N_{k-1}-1$,
\[
  \mathrm{Neq}_k(T,X) \;:=\; \exists Y : \bigl(R_{\mathrm{pickdiff}_k}(T,X,Y) \wedge \mathrm{Eq}_{k-1}(T,Y)\bigr) \;\in\; \Sigma_{k-1}[\exists],
\]
where the $O(1)$-state $\NFTA$ $R_{\mathrm{pickdiff}_k}$ checks that $Y$ marks a cell address in $U_1$ and one in $U_2$ whose cell bits disagree. For successor, let $R_{\mathrm{locsucc}_k}(T,X)$ (resp.\ $R^{\bmod}_{\mathrm{locsucc}_k}$) be an $O(1)$-state $\NFTA$ checking that either: (\emph{non-overflow}) $U_1$ has a unique $\star_{\mathrm{out}}$-cell $c_1$ (bit $0$, preceded only by $1$'s) and $U_2$ has a unique $\star_{\mathrm{in}}$-cell $c_2$ (bit $1$, preceded only by $0$'s); or (\emph{wrap-around}, allowed \emph{only} in $R^{\bmod}_{\mathrm{locsucc}_k}$) $U_1$ is all-$1$ with no $\star_{\mathrm{out}}$ and $U_2$ is all-$0$ with no $\star_{\mathrm{in}}$. Under non-overflow, $\val(U_2) = \val(U_1)+1$ iff $\val(\addr(c_1)) = \val(\addr(c_2))$ and all matching-address cells strictly past $c_1,c_2$ have equal bits. Negating this yields
\begin{multline*}
  \mathrm{BadSucc}_k(T,X) \;:=\; \neg R_{\mathrm{locsucc}_k}(T,X) \;\vee\; \exists Y : \Bigl(\bigl(R_{\mathrm{pickcarry}_k}(T,X,Y) \wedge \mathrm{Neq}_{k-1}(T,Y)\bigr) \\
  \vee \bigl(R_{\mathrm{pickabove}_k}(T,X,Y) \wedge \mathrm{Eq}_{k-1}(T,Y)\bigr)\Bigr),
\end{multline*}
where $R_{\mathrm{pickcarry}_k}$ selects $(\addr(c_1),\addr(c_2))$ and $R_{\mathrm{pickabove}_k}$ selects $(\addr(r_1),\addr(r_2))$ with $r_1 > c_1$, $r_2 > c_2$, and $\bit(r_1) \ne \bit(r_2)$. Since both $\mathrm{Neq}_{k-1} \in \Sigma_{k-2}[\exists]$ and $\mathrm{Eq}_{k-1} \in \Pi_{k-2}[\exists]$ lie in $B\Sigma_{k-2}[\exists]$, $\mathrm{BadSucc}_k$ (and analogously $\mathrm{BadSucc}^{\bmod}_k$) lies in $\Sigma_{k-1}[\exists]$.
\end{proof}

\subsection{Matching Fixed-Sentence Lower Bounds (Proofs of Theorems~\ref{thm:tree-fo}--\ref{thm:tree-mod})}\label{sec:tree-lower}

\begin{proof}[Proof of Theorems~\ref{thm:tree-fo} and~\ref{thm:tree-mod}]
Upper bounds follow from \cref{prop:tree-upper}. For $n$-$\EXPTIME$-hardness of $\Sigma_n[\exists]$:
\begin{itemize}
  \item \emph{$n = 1$}: For the fixed sentence $\exists x : \neg R(x)$, setting $P = (\Gamma,M_{T_\Gamma},A)$ reduces $\NFTA$ non-universality ($1$-$\EXPTIME$-complete~\cite{Seidl90}).
  \item \emph{$n \ge 2$}: Fix an alternating Turing machine (ATM) $\calM$ deciding an $n$-$\EXPTIME$-complete language in space $N_{n-1} = \expk{n-1}(m)$~\cite{ChandraKS81} on $w \in \Sigma_\calM^m$ (input symbols disjoint from blank $\sqcup$, binary existential moves $\exists_1/\exists_2$ and universal branches $\forall_1/\forall_2$). Encode an accepting computation tree as a host tree $T \in U := T_\Gamma$ (fixed alphabet $\Gamma$ of rank $\le 2$) whose macro-nodes are configurations $C_u$: each $C_u$ is a spine of $N_{n-1}$ tape cells carrying Level-$(n{-}1)$ addresses $A_p \in \calT_{n-1}$ (with canonical $(\star_{\mathrm{in}},\star_{\mathrm{out}})$ at levels $2\dots n{-}1$) and tape/head/move symbols, branching into $0$ (\texttt{acc}), $1$ ($\exists_1/\exists_2$), or $2$ ($\forall$) children. Let $R_{\mathrm{syn}}(T)$ (poly($m$)-size $\NFTA$) verify tree syntax, Level-1 chain length $m$ ($O(m)$ states), canonical carries at levels $2\dots n{-}1$, root configuration $q_0 w_0 \cdots w_{m-1}\sqcup^*$, accepting leaves, matching branching arity, one head per configuration, and that every Level-$k$ address spine ($1 \le k \le n{-}1$, i.e., index spines in Level-$(k{+}1)$ trees for $k < n{-}1$ and tape spines for $k = n{-}1$) starts with all-$0$ and ends with all-$1$. Define
  \begin{multline*}
    \varphi_n \;:=\; \exists T : \Bigl(R_{\mathrm{syn}}(T) \wedge \neg R_{\mathrm{hasbadsucc}_1}(T) \\
    \wedge \bigwedge_{k=2}^{n-1} \neg \exists X : (R_{\mathrm{adj}_k}(T,X) \wedge \mathrm{BadSucc}_k(T,X)) \wedge \neg \mathrm{HasTransBug}_{n-1}(T)\Bigr),
  \end{multline*}
  where $R_{\mathrm{hasbadsucc}_1}(T)$ ($O(m)$-state $\NFTA$) detects adjacent Level-1 increment bugs (on tape spines if $n=2$, or Level-2 index spines if $n \ge 3$), $R_{\mathrm{adj}_k}$ selects an adjacent Level-$k$ pair via rank-matched selector symbols $\{\bullet_r,\mathsf{L}_r,\mathsf{R}_r\}$ ($r \le 2$) in the single-sorted universe $T_\Gamma$, and $\mathrm{HasTransBug}_{n-1}(T) := \exists X : (R_{\mathrm{transbad}}(T,X) \wedge \mathrm{Eq}_{n-1}(T,X))$ (in $\Sigma_{n-1}[\exists]$) selects a parent-child pair $(C_u,C_v)$ and cell $p$ (with spine neighbors $p{-}1,p{+}1$ via wall sentinels $\vdash,\dashv$) violating $\calM$'s transition rule. As in \cref{lem:tree-global-sound} Step~1, non-circular induction on $r = 1,\dots,n{-}1$ certifies every Level-$r$ subtree in $\calT_r$ from Level-$(r{-}1)$ validity alone; merging $\exists X$ into $\mathrm{BadSucc}_k \in \Sigma_{k-1}[\exists]$ places each negated clause in $\Pi_{k-1}[\exists] \subseteq \Pi_{n-1}[\exists]$, so $\varphi_n \in \Sigma_n[\exists]$ is fixed and $\calS(P_w) \models \varphi_n \iff \calM$ accepts $w$.
\end{itemize}

\emph{Transfer to pure $\Sigma_n[\Einf]$ and $\Sigma_1[\MOD]$.} Because $P_w$ has fixed alphabet $\Gamma$, constant rank $r_{\max} \le 2$, $U = T_\Gamma$ ($|Q_{M_U}| = 1$), and block arities $d_i$ depending only on fixed~$n$ (independent of $m$), setting $D := \max_i d_i = O_n(1)$ and bundling tuples into $U' := \{\conv(\mathbf{t}) \mid \mathbf{t} \in U^D\}$ over $\Gamma_\pad^D$ ($r'_{\max} = r_{\max} \le 2$, padding each $d_i$-tuple $(t_1,\dots,t_{d_i})$ to $D$ tracks by repeating $t_1$ and lifting each $M_R$ by coordinate projection with a bottom-up $\bot$-sentinel state absorbing pure-$\pad$ subtrees spanned by irrelevant tracks, in polynomial time since $|\Gamma_\pad^D| = O_n(1)$) converts $\varphi_n$ into an equality-free single-variable-per-block sentence $\varphi'_n = \exists y_1 \neg\exists y_2 \cdots \neg\exists y_n : \psi'$ over a polytime-constructible presentation $P'$ (at $n = 1$, $\exists x : \neg R(x)$ is already single-variable and equality-free). Form $P'^\infty$ presenting $\calS(P')^\infty = U' \times \N$ via fresh symbols $\oplus$ (rank~2), $\#$ (rank~1), and $\bot$ (rank~0), encoding $(t,c)$ as $\oplus(t,\#^c(\bot))$. For any $a$-ary $R$, the convolution of $(\oplus(t_i,\#^{c_i}(\bot)))_{i=1}^a$ has root $(\oplus,\dots,\oplus)$, left subtree identically $\conv(t_1,\dots,t_a)$, and right subtree $\#/\bot/\pad$-chains, so $M_R^\infty$ is built in linear time. Replacing each $\exists$ by $\Einf$ gives a fixed $n$-$\EXPTIME$-hard $\varphi^{\infty}_n \in \Sigma_n[\Einf]$. By closure of $n$-$\EXPTIME$ under complement, $\neg\varphi^{\infty}_n$ is $n$-$\EXPTIME$-hard; replacing $\neg\Einf y:\alpha$ inductively from $y_n$ out to $y_1$ by $\exists^{(0,2)} y:\alpha \vee \exists^{(1,2)} y:\alpha$ (as in~\cite[Theorem~5.1]{KlimmerKP26}) gives a fixed $n$-$\EXPTIME$-hard $\chi_n \equiv \neg\varphi^{\infty}_n \in \Sigma_1[\MOD]$, proving Theorem~\ref{thm:tree-mod}.
\end{proof}

\begin{proof}[Proof of Theorems~\ref{thm:tree-ramsey} and~\ref{thm:tree-threshold}]
Upper bounds are given by \cref{prop:tree-upper}. To show $(n{+}1)$-$\EXPTIME$-hardness of $\Sigma_n[\exists,\Eram]$ ($n \ge 1$), fix an ATM $\calM$ deciding an $(n{+}1)$-$\EXPTIME$-complete language in space $N_n = \expk{n}(m)$ on $w \in \Sigma_\calM^m$ (input symbols disjoint from blank $\sqcup$). We lift the decorated-tree clique gadget of~\cite[Section~5.1]{BergstrasserGLZ22} from explicit states to succinct Level-$n$ counters verified by an auxiliary witness $z$ (\cref{fig:tree-gadgets}(b)):
\begin{enumerate}
  \item \emph{Decorated trees ($s,t$)}: A decorated tree $t$ has a binary skeleton of rank-4 \texttt{a}-nodes (left/right children \texttt{a}/\texttt{c}, 3rd child $\delta_t(u)$, 4th child rank-0 placeholder $\circ$) and rank-0 \texttt{c}-leaves. Write $a(t)$ (resp.\ $ac(t)$) for its \texttt{a}-nodes (resp.\ \texttt{a}- and \texttt{c}-nodes). Each $\delta_t(u)$ is a candidate ATM computation tree $\tau$ whose configurations are spines of $N_n$ rank-3 tape cells (Level-$n$ address $A_p \in \calT_n$ with $(\star_{\mathrm{in}},\star_{\mathrm{out}})$ at levels $2\dots n$, next cell, and $\circ$), with each existential configuration's move tag ($\exists_1/\exists_2$) fixed \emph{inside $t$}.
  \item \emph{Witness tree ($z$)}: Whenever $ac(s) \subseteq a(t)$, frontier roots $u \in \min(a(t) \setminus a(s))$ are locally identified by $(s(u),t(u)) = (c,a)$ with $s(v) = \pad$ below. Tree $z \in U := T_\Gamma$ copies every non-$\circ$ node of $t$, leaves $\circ$ unexpanded on $a(s)$, and expands every $\circ$ inside each frontier subtree $t \downarrow u$: at $v\cdot 4$ of each \texttt{a}-node $v$ in $t \downarrow u$, $z$ attaches a Level-$n$ counter $I_v \in \calT_n$ (with canonical carries for $I_{v\cdot 2} = (I_v{+}1) \bmod N_n$); inside $\tau = \delta_t(v)$, at each tape cell's 3rd child $\circ$, $z$ attaches a copy $I_{\mathrm{cell}} \in \calT_n$ of $I_v$ whose root marks one $\bullet$-cell per configuration; bottom-up, $R_{\mathrm{syn}}^{\mathrm{ram}}$ carries each child's $\bullet$-symbol upward and checks $(\sigma_{p-1},\sigma_p,\sigma_{p+1}) \to \sigma'_p$ deterministically at cell~$p{-}1$ (or~$\vdash$ at~$0$; full $\DTA$ invariants in \cref{app:tree-dta}).
  \item \emph{Formula $\mathrm{NoBug}_n(s,t,z) \in \Pi_{n-1}[\exists]$ ($\Sigma_0$ when $n = 1$)}: Assert:
  \begin{itemize}
    \item Local syntax $R_{\mathrm{syn}}^{\mathrm{ram}}(s,t,z)$ (poly($m$)-size $\DTA$): $ac(s) \subseteq a(t)$; $z$ expands $\circ$ precisely inside frontier subtrees $t \downarrow u$; every Level-1 chain inside $z$ has length $m$ ($O(m)$ states) and levels $2\dots n$ satisfy the canonical carry invariant; $I_u$ is all-$0$ at every frontier root $u$; every Level-$k$ address spine ($1 \le k \le n$, i.e., index spines inside Level-$(k{+}1)$ trees for $k < n$ and tape-cell spines for $k = n$) inside $z$ starts with all-$0$ and ends with all-$1$; every $\tau = \delta_t(v)$ ($v \in t \downarrow u$) has root configuration $q_0 w_0\cdots w_{m-1}\sqcup^*$, accepting leaves, valid branching matching $t$'s $\exists_1/\exists_2$ or $\forall$ tag, \emph{exactly one head per configuration}, and exactly one $\bullet$-marked cell per configuration whose triple obeys $\calM$'s transition rule across parent-child configurations.
    \item Valid address and counter increments ($1 \le k \le n$): $\neg R_{\mathrm{hasbadsucc}_1}(s,t,z)$ ($O(m)$-state $\NFTA$, covering spines and $I_{v\cdot 2} = (I_v{+}1)\bmod 2^m$ at $n{=}1$); for $2 \le k \le n$, $\neg \exists X : (R_{\mathrm{adj}_k}(s,t,z,X) \wedge \mathrm{BadSucc}_k(z,X))$ (Level-$k$ spines) plus, at $k{=}n$, $\neg \exists X : (R^{\bmod}_{\mathrm{adj}_n}(s,t,z,X) \wedge \mathrm{BadSucc}^{\bmod}_n(z,X))$ ($I_v \to I_{v\cdot 2}$); each lies in $\Pi_{k-1}[\exists] \subseteq \Pi_{n-1}[\exists]$.
    \item Valid counter copying and cell matching at Level~$n$: forbid $U_1 \ne U_2$ on four pair types inside $t \downarrow u$: (i)~$(I_v,I_{v\cdot 1})$ at left \texttt{a}-children, (ii)~$(I_v,I_{\text{root cell of }\delta_t(v)})$ linking $v\cdot 4$ to $v\cdot 3\cdot 3$, (iii)~$(I_{\mathrm{cell}},I_{\mathrm{next}})$ between adjacent tape cells and from a parent configuration's last cell to each child configuration's first cell, and (iv)~$(I_{\mathrm{cell}},A_p)$ at every $\bullet$-marked cell. For $n = 1$, this is $\neg R_{\mathrm{hasbadcopy}_1}(s,t,z) \in \Sigma_0$ ($O(m)$-state $\NFTA$); for $n \ge 2$, it is $\neg\exists X : (R_{\mathrm{copy}_n}(s,t,z,X) \wedge \mathrm{Neq}_n(z,X)) \in \Pi_{n-1}[\exists]$.
  \end{itemize}
  Thus $\varphi_n^{\mathrm{ram}} := \Eram s,t\,\exists z : \mathrm{NoBug}_n(s,t,z)$ is fixed in $\Sigma_n[\exists,\Eram]$ ($\mathrm{NoBug}_1 \in \Sigma_0$ when $n{=}1$).
\end{enumerate}

\emph{Correctness.} ($\Leftarrow$) If $\calM$ accepts $w$ via $\tau$, let $t_j$ ($j \ge 0$) be the complete binary decorated tree of depth $j$ with $\delta_{t_j}(v) = \tau$ everywhere; populating $z$ on each $t_{j'} \downarrow u$ with $I_v = (\text{\# right turns from }u) \bmod N_n$ witnesses $(t_j)_{j \ge 0}$.
($\Rightarrow$) Given an infinite clique $(t_j)_{j \ge 0}$, pick $v_1 \in \min(a(t_1)\setminus a(t_0))$ and inductively $v_{k+1} = v_k \cdot 2 \cdot 1^{c_k} \in \min(a(t_{k+1})\setminus a(t_k))$ for $1 \le k < N_n$ (using $ac(t_k) \subseteq a(t_{k+1})$). Set $\tau := \delta_{t_{N_n}}(v_{N_n})$. For every $k \in \{1,\dots,N_n\}$, the witness $z_{k-1,N_n}$ for $(t_{k-1},t_{N_n})$ starts counter $0$ at $v_k \in \min(a(t_{N_n})\setminus a(t_{k-1}))$ and makes exactly $N_n - k$ right turns to $v_{N_n}$, so $I_{v_{N_n}} = N_n - k$. By (i)--(iv), every configuration of $\tau$ marks its cell at address $A_p = N_n - k$ and satisfies $\calM$'s transition rule there (for $\tau$'s fixed $\exists_1/\exists_2$ moves). Varying $k = 1,\dots,N_n$ certifies all $N_n$ tape cells on the \emph{exact same} locked tree $\tau$ (non-circular Level-$1\dots n$ address validity, counter induction, and witness non-interference are proved in full in \cref{lem:tree-global-sound}, \cref{app:tree-dta}), so $\tau$ is an accepting computation tree of $\calM$ on $w$.

\emph{Pure $\Sigma_n[\Eram]$ and Theorem~\ref{thm:tree-threshold}.} Apply the binary-root padding $S^\infty$ ($t \mapsto \oplus(t,\#^c(\bot))$, using a fresh rank-2 symbol $\oplus$) and replace every $\exists y$ inside $\varphi_n^{\mathrm{ram}}$ by $\Einf y \equiv \Eram y,y'$ (dummy $y'$), obtaining a fixed $\widetilde{\varphi}_n^{\mathrm{ram}} \in \Sigma_n[\Eram]$. Because $\mathrm{NoBug}_n$ enforces $ac(s) \subseteq a(t)$ and every finite decorated tree has a \texttt{c}-leaf, we have $|a(s)| < |a(t)|$; hence any infinite clique $((t_j,c_j))_{j \ge 1}$ in $S^\infty$ has strictly increasing $|a(t_j)|$ and projects to pairwise distinct trees in $S$ (avoiding the failure of $S^\infty$ on reflexive relations). For $n = 1$, this gives $2$-$\EXPTIME$-hardness already for $\Eram s,t\,\exists z:\psi$ and $\Eram s,t\,\Eram z_1,z_2:\psi$ ($\psi \in \Sigma_0$). By contrast, a single outermost $\Eram x,y:\psi$ lies in $1$-$\EXPTIME$ by \cref{prop:tree-upper}(2) and is $1$-$\EXPTIME$-hard already for positive single-atom $\Eram x,y:R(x,y)$ over general $\NFTA$s~\cite[Theorem~2.3, Section~5.1]{BergstrasserGLZ22}. Over $\DTA$s, positive single-atom $\Eram x,y:R(x,y)$ at arbitrary rank, as well as fixed $\Eram(\Sigma_0)$ over complete or bounded-rank $\DTA$s, stay in $\mathrm{P}$~\cite[Thm.~2.3, Prop.~5.4]{BergstrasserGLZ22} (\cref{app:tree-dta}.5).
\end{proof}

\section{Injective \texorpdfstring{$\omega$}{omega}-Automatic Structures: Chain-of-Spines Collapse}\label{sec:omega}

Over $\omega$-words, parameter tuples $\mathbf{u} \in (\Gamma^m)^\omega$ never end, so there is no finite prefix length $L$ beyond which witnesses run freely. Eliminating one $\Einf$ or $\Eunc$ quantifier at a time replaces an $\NBA$ of size $|Q|$ by one of size $O(|Q|^3)$, giving $|Q|^{3^\ell}$ for a block of $\ell$ quantifiers (and $n$-$\EXPSPACE$). We avoid this blowup by compiling an \emph{entire} mixed quantifier block $Q_1 y_1 \cdots Q_\ell y_\ell$ ($Q_i \in \{\exists,\Einf,\Eunc\}$) in \emph{one shot}.

\subsection{Block-Chain Witnesses and Coarsening Stability}\label{sec:omega-blocks}

Fix an $(m{+}\ell)$-tape $\NBA$ $M = (Q,\Gamma^{m+\ell},I,\delta,F)$ and a quantifier prefix $Q_1 y_1 \cdots Q_\ell y_\ell$ with $Q_i \in \{\exists,\Einf,\Eunc\}$. Set:
\begin{itemize}
  \item $J_\infty := \{i \in \{1,\dots,\ell\} \mid Q_i = \Einf\} = \{j_1 < \dots < j_r\}$, $r := |J_\infty| \ge 0$, $J_{\mathfrak{c}} := \{i \mid Q_i = \Eunc\}$, and $K := J_\infty \cup J_{\mathfrak{c}}$;
  \item for each $i \in \{1,\dots,\ell\}$, its \emph{level} $s(i) := 1 + |\{j \in J_\infty \mid j < i\}| \in \{1,\dots,r{+}1\}$ and \emph{settlement level} $\tau(i) := s(i){+}1$ if $Q_i = \Einf$, else $\tau(i) := s(i)$.
\end{itemize}
Two elementary index facts hold immediately from the definitions:
\begin{itemize}
  \item \textbf{(F1)} If $k = j_s \in J_\infty$, then every $i < k$ satisfies $\tau(i) \le s$.
  \item \textbf{(F2)} If $k \in J_{\mathfrak{c}}$ with $s_0 := \tau(k) = s(k)$, then every $i < k$ satisfies $\tau(i) \le s_0$.
\end{itemize}

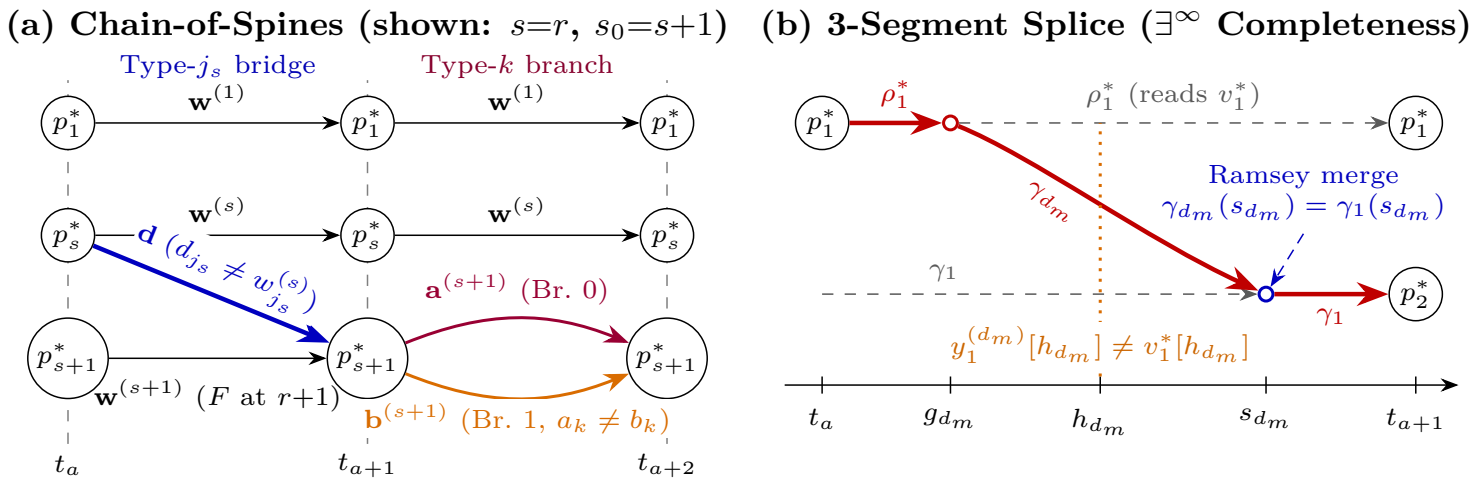
\begin{figure}[t]
\centering
\resizebox{0.71\textwidth}{!}{%
\begin{tikzpicture}[>=Stealth, font=\footnotesize]
  \path (-0.20, -0.82) rectangle (13.85, 3.55);
  \begin{scope}[xshift=0cm]
    \node[font=\small\bfseries] at (3.4, 3.35) {(a) Chain-of-Spines (shown: $s{=}r$, $s_0{=}s{+}1$)};
    \draw[dashed, gray] (0.6, -0.55) -- (0.6, 2.85);
    \draw[dashed, gray] (3.4, -0.55) -- (3.4, 2.85);
    \draw[dashed, gray] (6.2, -0.55) -- (6.2, 2.85);
    \node[font=\scriptsize] at (0.6, -0.75) {$t_a$};
    \node[font=\scriptsize] at (3.4, -0.75) {$t_{a+1}$};
    \node[font=\scriptsize] at (6.2, -0.75) {$t_{a+2}$};
    \node[font=\scriptsize, text=blue!70!black] at (2.0, 2.98) {Type-$j_s$ bridge};
    \node[font=\scriptsize, text=purple!70!black] at (4.8, 2.98) {Type-$k$ branch};

    \foreach \idx/\y/\lbl in {1/2.45/p_1^*, 2/1.40/p_s^*, 3/0.25/p_{s+1}^*} {
      \node[circle, draw, fill=white, inner sep=1.1pt, font=\scriptsize] (a\idx) at (0.6, \y) {$\lbl$};
      \node[circle, draw, fill=white, inner sep=1.1pt, font=\scriptsize] (b\idx) at (3.4, \y) {$\lbl$};
      \node[circle, draw, fill=white, inner sep=1.1pt, font=\scriptsize] (c\idx) at (6.2, \y) {$\lbl$};
    }
    \draw[->] (a1) -- node[above, font=\scriptsize] {$\mathbf{w}^{(1)}$} (b1);
    \draw[->] (a2) -- node[above, font=\scriptsize] {$\mathbf{w}^{(s)}$} (b2);
    \draw[->] (a3) -- node[below, font=\scriptsize, yshift=-2pt] {$\mathbf{w}^{(s+1)}$ ($F$ at $r{+}1$)} (b3);
    \draw[->, very thick, blue!75!black] (a2) -- node[sloped, above, font=\scriptsize, pos=0.52, yshift=1.5pt, fill=white, inner sep=0.6pt] {$\mathbf{d}$ ($d_{j_s} \ne w^{(s)}_{j_s}$)} (b3);

    \draw[->] (b1) -- node[above, font=\scriptsize] {$\mathbf{w}^{(1)}$} (c1);
    \draw[->] (b2) -- node[above, font=\scriptsize] {$\mathbf{w}^{(s)}$} (c2);
    \draw[->, thick, purple!80!black] (b3) to[bend left=22] node[above, font=\scriptsize] {$\mathbf{a}^{(s+1)}$ (Br.\ 0)} (c3);
    \draw[->, thick, orange!85!black] (b3) to[bend right=22] node[below, font=\scriptsize, fill=white, inner sep=0.8pt] {$\mathbf{b}^{(s+1)}$ (Br.\ 1, $a_k \ne b_k$)} (c3);
  \end{scope}

  \begin{scope}[xshift=7.1cm]
    \node[font=\small\bfseries] at (3.3, 3.35) {(b) 3-Segment Splice ($\Einf$ Completeness)};
    \draw[->] (0.2, 0.0) -- (6.5, 0.0);
    \foreach \x/\lbl in {0.55/t_a, 1.75/g_{d_m}, 3.15/h_{d_m}, 4.70/s_{d_m}, 6.10/t_{a+1}} {
      \draw (\x, -0.08) -- (\x, 0.08);
      \node[font=\scriptsize, below] at (\x, -0.10) {$\lbl$};
    }
    \node[circle, draw, fill=white, inner sep=1.1pt, font=\scriptsize] (p1L) at (0.55, 2.45) {$p_1^*$};
    \node[circle, draw, fill=white, inner sep=1.1pt, font=\scriptsize] (p1R) at (6.10, 2.45) {$p_1^*$};
    \node[circle, draw, fill=white, inner sep=1.1pt, font=\scriptsize] (p2R) at (6.10, 0.85) {$p_2^*$};
    \node[circle, draw=red!75!black, fill=white, inner sep=1.3pt, thick] (gnode) at (1.75, 2.45) {};
    \node[circle, draw=blue!75!black, fill=white, inner sep=1.3pt, thick] (snode) at (4.70, 0.85) {};

    \draw[->, dashed, gray!70!black] (gnode) -- node[above, font=\scriptsize] {$\rho_1^*$ (reads $v_1^*$)} (p1R);
    \draw[->, dashed, gray!70!black] (0.55, 0.85) -- node[above, font=\scriptsize, pos=0.28] {$\gamma_1$} (snode);
    \draw[->, very thick, red!75!black] (snode) -- node[below, font=\scriptsize] {$\gamma_1$} (p2R);
    \draw[->, very thick, red!75!black] (p1L) -- node[above, font=\scriptsize] {$\rho_1^*$} (gnode);
    \draw[->, very thick, red!75!black] (gnode) .. controls (2.5, 2.15) and (3.6, 1.35) .. node[sloped, below, font=\scriptsize, pos=0.40] {$\gamma_{d_m}$} (snode);

    \draw[dotted, thick, orange!85!black] (3.15, 0.08) -- (3.15, 2.45);
    \node[font=\scriptsize, text=orange!80!black, fill=white, inner sep=1pt] at (3.15, 0.38) {$y_1^{(d_m)}[h_{d_m}] \ne v_1^*[h_{d_m}]$};
    \node[font=\scriptsize, text=blue!75!black, align=center] (rmrg) at (5.05, 1.80) {Ramsey merge\\$\gamma_{d_m}(s_{d_m})=\gamma_1(s_{d_m})$};
    \draw[->, blue!75!black, densely dashed] (rmrg.south) -- (snode);
  \end{scope}
\end{tikzpicture}%
}
\caption{(a)~Chain-of-Spines block types (\cref{thm:omega-collapse}). (b)~3-segment bridge splice (Subcase~3): joint compactness splits $\gamma_{d_m}$ from $\rho_1^*$ at $g_{d_m} < h_{d_m}$, and Ramsey merging rejoins $\gamma_1$ at $s_{d_m} > h_{d_m}$.}\label{fig:omega-chain}
\end{figure}

Fix $\mathbf{u} \in (\Gamma^m)^\omega$, an anchor tuple $\vec{p}^* = (p_1^*,\dots,p_{r+1}^*) \in Q^{r+1}$, and a non-empty interval $[t,t')$ ($0 \le t < t'$, $L := t' - t$, $u_{\mathrm{blk}} := \mathbf{u}[t,t')$). A tuple $\mathbf{W} = (\mathbf{w}^{(1)},\dots,\mathbf{w}^{(r+1)})$ with $\mathbf{w}^{(s)} = (w^{(s)}_1,\dots,w^{(s)}_\ell) \in (\Gamma^L)^\ell$ satisfies the \emph{Agreement Invariant} if
\[
  \forall i \in \{1,\dots,\ell\},\; \forall s,s' \in \{\tau(i),\dots,r{+}1\} : \quad w^{(s)}_i = w^{(s')}_i.
\]
Call $\mathbf{W}$ a \emph{baseline block} on $[t,t')$ at $\vec{p}^*$ if $\mathbf{W}$ satisfies the Agreement Invariant, for every $s \in \{1,\dots,r{+}1\}$ there is a run of $M$ on $\conv(u_{\mathrm{blk}},\mathbf{w}^{(s)})$ from $p_s^*$ to $p_s^*$, and the level-$(r{+}1)$ run visits $F$ at some position in $(t,t']$. Define two active block types on $[t,t')$ at $\vec{p}^*$ (\cref{fig:omega-chain}(a)):
\begin{itemize}
  \item \emph{Type-$k$ bridge block} ($k = j_s \in J_\infty$): baseline block $\mathbf{W}$ plus $\mathbf{d} = (d_1,\dots,d_\ell) \in (\Gamma^L)^\ell$ and a run on $\conv(u_{\mathrm{blk}},\mathbf{d})$ from $p_s^*$ to $p_{s+1}^*$ with (1)~$d_i = w^{(s)}_i$ ($1 \le i < k$) and (2)~$d_k \ne w^{(s)}_k$.
  \item \emph{Type-$k$ branching block} ($k \in J_{\mathfrak{c}}$, $s_0 := \tau(k) = s(k)$): lower-level tuples $\mathbf{w}^{(1)},\dots,\mathbf{w}^{(s_0-1)}$ and two upper-level branches $\mathbf{A} = (\mathbf{a}^{(s_0)},\dots,\mathbf{a}^{(r+1)})$ and $\mathbf{B} = (\mathbf{b}^{(s_0)},\dots,\mathbf{b}^{(r+1)})$ such that (1)~both $(\mathbf{w}^{(1..s_0-1)},\mathbf{A})$ and $(\mathbf{w}^{(1..s_0-1)},\mathbf{B})$ are baseline blocks at $\vec{p}^*$ (visiting $F$ at level $r{+}1$ in \emph{both} branches), (2)~$a^{(s_0)}_i = b^{(s_0)}_i$ for all $1 \le i < k$, and (3)~$a^{(s_0)}_k \ne b^{(s_0)}_k$.
\end{itemize}

\begin{definition}[Block-Chain Witness relative to $A \subseteq \N$]
For an infinite set $A \subseteq \N$, a \emph{Block-Chain Witness} for $(M,Q_1\cdots Q_\ell,\mathbf{u})$ relative to $A$ is a triple $(\vec{p}^*,T,\pi_0)$ where $\vec{p}^* \in Q^{r+1}$, $T = (t_0 < t_1 < \cdots) \subseteq A$ is infinite, and $\pi_0$ is a prefix run of $M$ on $[0,t_0)$ from $I$ to $p_1^*$, such that \emph{every} block $[t_a,t_{a+1})$ ($a \ge 0$) admits a baseline block and a Type-$k$ block at $\vec{p}^*$ for all $k \in K$.
\end{definition}

\begin{lemma}[Coarsening Stability]\label{lem:coarsening}
Suppose $(\vec{p}^*,T,\pi_0)$ is a Block-Chain Witness for $(M,Q_1\cdots Q_\ell,\mathbf{u})$ relative to $A$, and $T' = (t'_0 < t'_1 < \cdots) \subseteq T$ is infinite. Then $(\vec{p}^*,T',\pi'_0)$ is also a Block-Chain Witness relative to $A$ with the \emph{same} anchor tuple $\vec{p}^*$, where $\pi'_0$ extends $\pi_0$ from $t_0$ to $t'_0$ along level-1 baseline blocks.
\end{lemma}
\begin{proof}
Each $T'$-block $[t'_c,t'_{c+1})$ is a finite concatenation $I_1 \cdots I_q$ ($q \ge 1$) of consecutive $T$-blocks. Concatenating baseline blocks preserves the Agreement Invariant and the level-$(r{+}1)$ $F$-visit. For a Type-$k$ bridge ($k = j_s \in J_\infty$), take a Type-$k$ bridge on $I_1$ ($p_s^* \to p_{s+1}^*$, disagreeing on coordinate $k$) followed on $I_2,\dots,I_q$ by level-$(s{+}1)$ baseline runs ($p_{s+1}^* \to p_{s+1}^*$); by (F1), every $i < k$ has $\tau(i) \le s < s{+}1$, so level $s{+}1$ agrees with level $s$ on all $i < k$. For a Type-$k$ branching block ($k \in J_{\mathfrak{c}}$), take a Type-$k$ branching block on $I_1$ and append the same baseline blocks on $I_2,\dots,I_q$ to both branches.
\end{proof}

\subsection{The Chain-of-Spines \& Nested-Set Collapse Theorem}\label{sec:omega-collapse}

\begin{theorem}[Chain-of-Spines \& Nested-Set Collapse]\label{thm:omega-collapse}
Let $M = (Q,\Gamma^{m+\ell},I,\delta,F)$ be an $\NBA$, $Q_1,\dots,Q_\ell \in \{\exists,\Einf,\Eunc\}$, $\mathbf{u} \in (\Gamma^m)^\omega$, and $A \subseteq \N$ any infinite set. The following are equivalent:
\begin{enumerate}
  \item $\mathbf{u}$ satisfies $Q_1 y_1 Q_2 y_2 \cdots Q_\ell y_\ell : (\mathbf{u},y_1,\dots,y_\ell) \in L(M)$.
  \item $(M,Q_1\cdots Q_\ell,\mathbf{u})$ has a Block-Chain Witness $(\vec{p}^*,T,\pi_0)$ relative to $A$.
  \item \emph{(Weak cyclic form, $A = \N$)} There exist $\vec{p}^* \in Q^{r+1}$, $0 \le t_0 < t_1 < \cdots$, and a prefix run $\pi_0 : I \to p_1^*$ on $[0,t_0)$ such that each $[t_a,t_{a+1})$ admits a baseline block ($K = \emptyset$) or Type-$k_{(a \bmod d)+1}$ block at $\vec{p}^*$ ($K = \{k_1,\dots,k_d\} \ne \emptyset$).
\end{enumerate}
\end{theorem}

\begin{proof}
$(2) \Rightarrow (3)$ is immediate with $A = \N$.

\emph{$(3) \Rightarrow (1)$ (Causal Choice Tree).}
If $K = \emptyset$, $r = 0$, and concatenating $\pi_0$ with the baseline blocks gives an accepting run witnessing $\exists y_1 \cdots \exists y_\ell$. Otherwise $K = \{k_1,\dots,k_d\}$ ($d \ge 1$); set $\btype(a) := k_{(a \bmod d)+1}$ and fix one Type-$\btype(a)$ block on each $[t_a,t_{a+1})$. A \emph{valid choice} is $\mathbf{c} = ((m_s)_{s=1}^r, (\beta^{(k)})_{k \in J_{\mathfrak{c}}})$ where $m_1 < \dots < m_r$ satisfy $\btype(m_s) = j_s$ and $\beta^{(k)} \in \{0,1\}^{\N}$. Define the run and tuple $\mathbf{y}(\mathbf{c})$ on $[0,t_0)$ via $\pi_0$, and on block $a \ge 0$ with current level $s(a) := 1 + |\{s \mid m_s < a\}| \in \{1,\dots,r{+}1\}$ by:
\begin{itemize}
  \item if $a = m_s$: take the Type-$j_s$ bridge run $\sigma_s : p_s^* \to p_{s+1}^*$ (reading $\mathbf{d}$);
  \item else if $\btype(a) = k \in J_{\mathfrak{c}}$ (the $n$-th Type-$k$ block, $s_0 = \tau(k)$): take $\mathbf{w}^{(s(a))}$ if $s(a) < s_0$, and take level $s(a)$ of Branch $\beta^{(k)}_n$ ($\mathbf{a}^{(s(a))}$ or $\mathbf{b}^{(s(a))}$) if $s(a) \ge s_0$;
  \item else ($\btype(a) \in J_\infty, a \ne m_s$): take baseline level $s(a)$ ($\mathbf{w}^{(s(a))}$).
\end{itemize}
Three sub-lemmas verify~(1) (mechanized in \texttt{OmegaChain.lean} via \texttt{blockLevel\_}\allowbreak\texttt{ge\_settle\_}\allowbreak\texttt{or\_depends\_le} and \texttt{weakCyclic\_}\allowbreak\texttt{to\_eval}):
\begin{enumerate}
  \item \emph{Acceptance}: The run stays at $p_s^*$ across level-$s$ blocks, crosses $p_s^* \to p_{s+1}^*$ at $m_s$, and runs at level $r{+}1$ for all $a > m_r$, visiting $F$ in every block. Thus $(\mathbf{u},\mathbf{y}(\mathbf{c})) \in L(M)$.
  \item \emph{Prefix Dependence}: Fix $i \in \{1,\dots,\ell\}$. On every block $a \ge 0$, $y_i(\mathbf{c})$ depends \emph{only} on choices for indices $\le i$. Once all bridges $j_{s'} \le i$ are crossed, $s(a) \ge \tau(i)$ (earlier, $s(a)$ and $a = m_s$ depend only on bridges $\le i$ since $m_1 < \dots < m_r$); for $s(a) \ge \tau(i)$, Agreement and (F1) force all levels $\ge \tau(i)$ and bridges $j_{s'} > i$ to emit the same word on coordinate~$i$. On any Type-$k$ branching block ($k > i$): if $s(a) < \tau(k)$ it does not branch; if $s(a) \ge \tau(k)$, outer agreement gives $a^{(s)}_i = b^{(s)}_i$; and if an interleaved bridge $i < j_s < k$ toggles $s(a) < \tau(k)$ vs.\ $\ge \tau(k)$, (F1) gives $\tau(i) \le s < \tau(k)$, so Agreement gives $w^{(s_1)}_i = a^{(s_2)}_i = b^{(s_2)}_i$ ($\forall s_1,s_2 \ge \tau(i)$).
  \item \emph{Cardinality Injection \& Quantifier Realization}: By Prefix Dependence, fixing all outer choices $< i$ fixes $y_1,\dots,y_{i-1}$ while leaving all inner choices $> i$ completely free (for arbitrary interleavings of $\exists,\Einf,\Eunc$). If $Q_i = \Einf$ ($i = j_s$), varying $m_s > m_{s-1}$ (with $m_0 := -1$) over the infinitely many Type-$j_s$ blocks yields pairwise distinct $y_i$ ($m_s < m'_s$ differs on block $m_s$: $d_i \ne w^{(s)}_i$). If $Q_i = \Eunc$ ($i \in J_{\mathfrak{c}}, s_0 = \tau(i)$), varying $\beta^{(i)}$ over the infinitely many Type-$i$ blocks $a > m_{s_0-1}$ (where $s(a) \ge s_0$, so Branch~0 vs.\ 1 emits $a^{(s_0)}_i \ne b^{(s_0)}_i$) embeds $\{0,1\}^{\N}$ injectively into the witnessing $y_i$'s. Induction from $i = \ell$ down to $1$ realizes $Q_1 y_1 \cdots Q_\ell y_\ell : (\mathbf{u},\mathbf{y}) \in L(M)$.
\end{enumerate}

\emph{$(1) \Rightarrow (2)$ (Induction on $\ell \ge 0$, uniform over infinite $A \subseteq \N$).}
\emph{Base $\ell = 0$}: Fix an accepting run $\rho$ on $\mathbf{u}$, thin $A$ so $\rho$ hits $F$ in every $(t_a,t_{a+1}]$, and fix $p_1^* = \rho(t_a)$ by pigeonhole.

\emph{Inductive step $\ell \ge 1$}: Set $\widetilde{Q} := Q_2 \cdots Q_\ell$ ($\tilde{r}$ $\Einf$'s, active $\widetilde{K} \subseteq \{2,\dots,\ell\}$).
\begin{itemize}
  \item \emph{Subcase 1 ($Q_1 = \exists$)}: Pick a witness $y_1^*$; apply the IH to $(\mathbf{u},y_1^*)$ (viewing $y_1^*$ as an extra parameter track) relative to $A$. Every level, bridge, and branch reads $y_1^*$ on coordinate~$1$, directly satisfying the invariants since $\tau(1) = 1$.

  \item \emph{Subcase 2 ($Q_1 = \Eunc$)}: Here $r = \tilde{r}$, $\tau(1) = 1$, $K = \{1\} \cup \widetilde{K}$. Let $S_0 := \{y_1 \in \Gamma^\omega \mid (\mathbf{u},y_1) \text{ satisfies }\widetilde{Q}\}$ (uncountable), $N := |Q|^{r+1} + 1$, $A_0 := A$. For $d = 1,\dots,N$: pick $y_1^{(d)} \in S_0$ with $y_1^{(d)} \not\sim_e y_1^{(c)}$ for all $c < d$ (since $\bigcup_{c<d} [y_1^{(c)}]_{\sim_e}$ is countable), and apply the IH to $(\mathbf{u},y_1^{(d)})$ relative to $A_{d-1}$, giving $(\vec{p}^{(d)},A_d,\pi_0^{(d)})$ with $A_d \subseteq A_{d-1}$ infinite. By pigeonhole on $Q^{r+1}$, some $c < d$ satisfy $\vec{p}^{(c)} = \vec{p}^{(d)} =: \vec{p}^*$. Since $y_1^{(c)} \not\sim_e y_1^{(d)}$, thin $A_d$ to an infinite $T = (t_0 < t_1 < \cdots) \subseteq A_d \subseteq A_c$ with $y_1^{(c)}[t_a,t_{a+1}) \ne y_1^{(d)}[t_a,t_{a+1})$ for all $a \ge 0$. By \cref{lem:coarsening}, both have Block-Chain Witnesses on $T$ at $\vec{p}^*$: take baseline/Type-$k$ ($k \in \widetilde{K}$) blocks from $y_1^{(d)}$, pairing both baselines as Type-$1$ branching.

  \item \emph{Subcase 3 ($Q_1 = \Einf$)}: Here $r = \tilde{r}+1$, $j_1 = 1$, $\tau(1) = 2$, $K = \{1\} \cup \widetilde{K}$ (\cref{fig:omega-chain}(b)).
  \begin{enumerate}
    \item Pick pairwise distinct $y_1^{(1)},y_1^{(2)},\dots$ satisfying $\widetilde{Q}$. For each $d \ge 1$, apply the IH to $(\mathbf{u},y_1^{(d)})$ relative to $A$ to obtain $(\vec{q}^{(d)},T_d,\pi_0^{(d)})$ with $\vec{q}^{(d)} = (q_2^{(d)},\dots,q_{r+1}^{(d)})$ and $T_d \subseteq A$. Concatenating $\pi_0^{(d)}$ with level-1 baseline runs along $T_d$ produces a complete infinite run $\gamma_d \in Q^\omega$ on $(\mathbf{u},y_1^{(d)},w_2^{(d)},\dots,w_\ell^{(d)})$ with $\gamma_d(0) \in I$ and $\gamma_d(b) = q_2^{(d)}$ for all $b \in T_d$.
    \item \emph{Joint compactness}: Consider $\theta^{(d)} := (y_1^{(d)},w_2^{(d)},\dots,w_\ell^{(d)},\gamma_d) \in (\Gamma^\ell \times Q)^\omega$. Since $\Gamma^\ell \times Q$ is finite, Cantor-space sequential compactness yields a subsequence converging to a limit $\theta^* = (v_1^*,w_2^*,\dots,w_\ell^*,\rho_1^*)$, where $\rho_1^*$ is a valid infinite run of $M$ from $I$ on $(\mathbf{u},v_1^*,w_2^*,\dots,w_\ell^*)$. Discarding at most one term with $y_1^{(d)} = v_1^*$ and passing to a subsequence, we obtain strictly increasing $0 \le g_1 < g_2 < \cdots$ such that for every $d \ge 1$, $\theta^{(d)}[0,g_d{+}1) = \theta^*[0,g_d{+}1)$ (so $\gamma_d(g_d) = \rho_1^*(g_d)$) and there exists $h_d > g_d$ with $y_1^{(d)}[h_d] \ne v_1^*[h_d]$. (Compactness on words and runs jointly handles arbitrary nondeterministic splitting delay $h_d - g_d \ge 1$.)
    \item \emph{Ramsey merging}: Color $\{c < d\}$ by whether $\exists s > h_d : \gamma_c(s) = \gamma_d(s)$. For any $|Q|{+}1$ indices $d_1 < \dots < d_{|Q|+1}$, at $s := \max_i h_{d_i} + 1$, pigeonhole gives $\gamma_{d_i}(s) = \gamma_{d_j}(s)$ ($i < j$, $s > h_{d_j}$). By Ramsey's theorem~\cite{Ramsey30}, pass to an infinite subsequence ($1,2,\dots$) where every $d \ge 2$ has $s_d > h_d$ with $\gamma_d(s_d) = \gamma_1(s_d)$.
    \item \emph{Block extraction and 3-segment splice}: Write $\rho[a,b]$ for the $(b{-}a{+}1)$-state run segment over word block $[a,b)$. Set $(p_2^*,\dots,p_{r+1}^*) := \vec{q}^{(1)}$. Inductively pick $b_0 < b_1 < \cdots$ in $T_1 \subseteq A$ and $2 \le d_0 < d_1 < \cdots$ with $b_m \le g_{d_m} < h_{d_m} < s_{d_m} < b_{m+1}$. By pigeonhole on $\rho_1^*(b_m) \in Q$, thin $(b_m)$ to $T = (t_0 < t_1 < \cdots) \subseteq T_1 \subseteq A$ with $\rho_1^*(t_a) = p_1^*$ constant. Set $\vec{p}^* := (p_1^*,\dots,p_{r+1}^*)$ and $\pi_0 := \rho_1^*[0,t_0]$. By \cref{lem:coarsening} on $T \subseteq T_1$, levels $2\dots r{+}1$ (reading $y_1^{(1)}$ on coord~$1$) paired with level-$1$ baseline $\rho_1^*[t_a,t_{a+1}]$ (reading $v_1^*$) furnish baseline and Type-$k$ ($k \in \widetilde{K}$) blocks. Finally, each $[t_a,t_{a+1})$ encloses some $[b_m,b_{m+1})$ with $t_a \le b_m \le g_{d_m} < h_{d_m} < s_{d_m} < b_{m+1} \le t_{a+1}$: splicing $\rho_1^*[t_a,g_{d_m}] \cdot \gamma_{d_m}[g_{d_m},s_{d_m}] \cdot \gamma_1[s_{d_m},t_{a+1}]$ forms a valid bridge run $p_1^* \to \gamma_1(t_{a+1}) = q_2^{(1)} = p_2^*$ disagreeing with $v_1^*$ at $h_{d_m} \in [g_{d_m},s_{d_m}) \subset [t_a,t_{a+1})$. \qedhere
  \end{enumerate}
\end{itemize}
\end{proof}

\subsection{One-Shot Chain \texorpdfstring{$\NBA$}{NBA}, Upper/Lower Bounds, and \texorpdfstring{$\omega$}{omega}-Trees}\label{sec:omega-bounds}

\begin{corollary}[One-Shot Chain $\NBA$]\label{cor:chain-nba}
Given an $(m{+}\ell)$-tape $\NBA$ $M = (Q,\Gamma^{m+\ell},I,\delta,F)$ and quantifiers $Q_1,\dots,Q_\ell \in \{\exists,\Einf,\Eunc\}$, there is an $m$-tape $\NBA$ $M'$ recognizing the relation $\llbracket Q_1 y_1 \cdots Q_\ell y_\ell : R(\mathbf{u},y_1,\dots,y_\ell) \rrbracket$ with
\[
  |Q_{M'}| \;\le\; |Q| + 9\cdot \max(1,\ell) \cdot |Q|^{3|J_\infty| + 3} \;=\; O\bigl((\ell{+}1)\cdot |Q|^{3\ell+3}\bigr)
\]
states, whose transitions, initiality, and acceptance are deterministically decidable with oracle access to $I_M,\delta_M,F_M$ in space $O((|J_\infty|{+}1)(\log|Q| + \log(\ell{+}1) + \ell\log(|\Gamma|{+}1)))$.
\end{corollary}
\begin{proof}
If $K = \emptyset$, take plain projection on $Q$. If $K = \{k_1,\dots,k_d\}$ ($1 \le d \le \ell$), $M'$ directly implements Criterion~(3) of \cref{thm:omega-collapse}: Phase~1 uses states $(\mathrm{P1},q)$ ($q \in Q$) simulating $\pi_0$, transitioning nondeterministically to $(\mathrm{P2},\vec{p}^*,0,\bot)$ (or starting there with $p_1^* \in I$ for $t_0 = 0$). Phase~2 cycles $\mathrm{idx} \in \{0,\dots,d{-}1\}$ ($k = k_{\mathrm{idx}+1}$): boundary states $(\mathrm{P2},\vec{p}^*,\mathrm{idx},\bot)$ (accepting on every boundary visit, or equivalently at $\mathrm{idx}=d{-}1$) enter in-block states (or transition directly to the next boundary state for length-$1$ blocks) tracking $\vec{p}^*$, $\mathrm{idx}$, working baseline tuple $\vec{x} \in Q^{r+1}$, either bridge state $y_{\mathrm{br}} \in Q$ (for $k \in J_\infty$, total $2r{+}3$ states of $Q$) or second upper branch $\vec{x}^{(1)}_{\ge s_0} \in Q^{r+2-s_0}$ (for $k \in J_{\mathfrak{c}}$, at most $3r{+}3$ states of $Q$), plus at most three 1-bit flags $(f_0,f_1,\mathrm{diff})$. Total states: at most $|Q| + d|Q|^{r+1} + 8d|Q|^{3r+3} \le |Q| + 9\max(1,\ell)|Q|^{3r+3}$. Deciding a single transition enumerates candidate letter assignments over at most $2(r{+}1)\ell$ symbols in $\Gamma$ (reusing scratch space), verifying the Agreement Invariant and making at most $2(r{+}1)$ queries to $\delta_M$ (plus $I_M,F_M$) per candidate assignment.
\end{proof}

\begin{proposition}[$\omega$-Automatic Upper Bound]\label{prop:omega-upper}
For every $n \ge 1$, from an injective $\omega$-automatic presentation $P$ and $\varphi(\mathbf{z}) \in \Sigma_n[\exists,\Einf,\Eunc]$ ($N := |\varphi|\cdot|P|$), one can deterministically decide transitions, initiality, and acceptance of a synchronous $k$-tape $\NBA$ $M_\varphi$ recognizing $R_\varphi$ with $|Q_{M_\varphi}| \le \expk{n}(N^{O(1)})$ in space $\expk{n-1}(N^{O(1)})$.
\end{proposition}
\begin{proof}
By induction on $n \ge 1$. Using \cref{lem:prenex}, put $\varphi$ in block-prenex form $Q_1 y_1 \cdots Q_\ell y_\ell : \psi$ with $\psi$ in negation normal form (NNF) over $m \le |\psi|$ atomic predicates ($n=1$) or $\Sigma_{n-1}$-subformulas $\chi_1,\dots,\chi_m$ ($n \ge 2$). If $k = \ell = 0$, evaluate $\psi$ directly into a $1$-state $0$-tape $\NBA$; otherwise, by rank-based Büchi complementation~\cite{KupfermanV01,Schewe09}, for any $\NBA$ $A$ the complement $\overline{A}$ has states $(S,f,O)$ with active set $S \subseteq Q_A$, level ranking $f : S \to \{0,\dots,2|Q_A|\}$, and breakpoint $O \subseteq S$, so $|Q_{\overline{A}}| \le (2|Q_A|{+}2)^{|Q_A|} 2^{|Q_A|} = 2^{O(|Q_A|\log|Q_A|)}$, and storing/checking a transition takes space $O(|Q_A|\log|Q_A|)$ plus sequential oracle calls to $\delta_A$. To avoid DNF blowup on $\psi$, $M_\psi$ guesses at $t = 0$ one branch per $\vee$-node of $\psi$'s NNF tree (an active leaf subset $L_{\mathrm{act}}$ of size $\le m$, encoded in $\le |\psi|$ bits) and runs those leaves plus $k'$ copies of $M_U$ via a generalized-Büchi counter ($\le m{+}k'{+}1$).
\begin{itemize}
  \item For $n = 1$: each positive or negated atomic literal uses $M_{R_\alpha}$ or $\overline{M_{R_\alpha}}$ (space $O(|P|\log|P|)$), yielding $|Q_{M_\psi}| = \expk{1}(N^{O(1)})$ and transition space $O(|\varphi|\cdot|P|\log|P|) = \expk{0}(N^{O(1)})$.
  \item For $n \ge 2$: closed $0$-tape subformulas $\chi_j$ are evaluated directly via lasso search in $\expk{n-2}(N^{O(1)})$ space; for open $\chi_j$, by IH each $M_{\chi_j}$ has $|Q_{M_{\chi_j}}| \le \expk{n-1}(N^{O(1)})$ and transitions decidable in space $\expk{n-2}(N^{O(1)})$, so each $\overline{M_{\chi_j}}$ has state and transition space $O(|Q_{M_{\chi_j}}|\log|Q_{M_{\chi_j}}|) = \expk{n-1}(N^{O(1)})$ (reusing scratch space across sequential oracle calls). Hence $|Q_{M_\psi}| \le \expk{n}(N^{O(1)})$ with transition space $\expk{n-1}(N^{O(1)})$.
\end{itemize}
Applying \cref{cor:chain-nba} directly to $M_\psi$ yields $M_\varphi$ with $|Q_{M_\varphi}| \le O(\max(1,\ell)\cdot |Q_{M_\psi}|^{3\ell+3}) = \expk{n}(N^{O(1)})$ (even at $n = 1$, $(2^{N^{O(1)}})^{3\ell+3} = 2^{N^{O(1)}}$) and transition space $O((\ell{+}1)(\log|Q_{M_\psi}| + \ell\log|\Gamma|) + \text{transition space of }M_\psi) = \expk{n-1}(N^{O(1)})$.
\end{proof}

\begin{proof}[Proof of Theorems~\ref{thm:omega-main} and~\ref{thm:omega-mod}]
\emph{Upper bound}: For a sentence ($k=0$), nondeterministic lasso search on $M_\varphi$ (\cref{prop:omega-upper}) uses space $O(\log|Q_{M_\varphi}| + \expk{n-1}(N^{O(1)})) = \expk{n-1}(N^{O(1)})$, hence $(n{-}1)$-$\EXPSPACE$~\cite{Savitch70}.
\emph{Lower bounds ($S^{\mathfrak{c}}$ padding)}: Every word-automatic $P$ over $\Gamma$ embeds in polytime into an injective $\omega$-automatic presentation over $\Gamma \cup \{\pad\}$ via $w \mapsto w\pad^\omega$, transferring $(n{-}1)$-$\EXPSPACE$-hardness of a fixed equality-free $\varphi'_n = \exists y_1 \neg\exists y_2 \cdots \neg\exists y_n : \psi' \in \Sigma_n[\exists]$ from~\cite[Lemma~A.1]{KlimmerKP26}. Forming $P^{\mathfrak{c}}$ over $(\Gamma \cup \{\pad\}) \times \{0,1\}$ presenting $\calS(P)^{\mathfrak{c}} = U \times \{0,1\}^\omega$ by ignoring the $\{0,1\}$-bit on all transitions (same states, linear time for fixed $\tau$) replaces each $u \in U$ by $2^{\aleph_0}$ indistinguishable copies $(u,\beta)$. Since $\varphi'_n$ is equality-free, replacing $\exists$ by $\Einf$ (resp.\ $\Eunc$) yields fixed $(n{-}1)$-$\EXPSPACE$-hard $\varphi^{\infty}_n \in \Sigma_n[\Einf]$ (resp.\ $\Sigma_n[\Eunc]$). By complement closure, $\neg\varphi^{\infty}_n$ is $(n{-}1)$-$\EXPSPACE$-hard, and inductively applying $\neg\Einf y:\alpha \equiv \exists^{(0,2)} y:\alpha \vee \exists^{(1,2)} y:\alpha$ from $y_n$ to $y_1$ yields fixed $(n{-}1)$-$\EXPSPACE$-hard $\chi_n \equiv \neg\varphi^{\infty}_n \in \Sigma_1[\MOD]$.
\end{proof}

\begin{proposition}[Pure $\FO$ and $\MOD$ over $\omega$-Tree-Automatic Structures]\label{prop:omega-tree}
Over $\omega$-tree-automatic structures ($\NPTA$s on infinite binary trees $T_\Gamma^\omega$), for every $n \ge 1$: (1)~$\Sigma_n[\exists]$ is $n$-$\EXPTIME$-complete (with fixed-sentence hardness), and (2)~a fixed sentence $\chi_n \in \Sigma_1[\MOD]$ is $n$-$\EXPTIME$-hard (hence $\Sigma_1[\MOD]$ is non-elementary).
\end{proposition}
\begin{proof}
\emph{Lower bounds}: Every finite binary tree-automatic presentation $P$ embeds in polytime into an injective $\omega$-tree-automatic presentation over $\Gamma \cup \{\pad\}$ by padding outside $\dom(t)$ with $\pad$ (reversing bottom-up $\NFTA$s to top-down $\NPTA$s routing missing rank-$0/1$ children to a priority-$0$ $\pad$-sink reading $(\pad,\dots,\pad)$ outside $\bigcup_i \dom(t_i)$, priority~$1$ elsewhere); fixed-sentence $n$-$\EXPTIME$-hardness transfers from Thms.~\ref{thm:tree-fo}, \ref{thm:tree-mod} (via \texttt{fcns}~\cite{BergstrasserGLZ22} at $n{=}1$; at $n \ge 2$, $P_w, P'^\infty$ have $r_{\max} \le 2$).
\emph{Upper bound}: To complement an $\NPTA$ $A$ ($|Q|$ states, $d$ priorities), dualize $A$ to an alternating parity tree automaton $\widetilde{A}$, form its $(|Q|d)$-state bad-path $\NBA$ over the run-DAG slice alphabet $2^{Q \times Q}$, and determinize/complement it via Piterman~\cite{Piterman07} (cf.~\cite{MullerS95}), yielding an $\NPTA$ $\overline{A}$ with $|Q_{\overline{A}}| = 2^{O(|Q| d \log(|Q| d))}$ states (independent of the slice alphabet) and $O(|Q| d)$ priorities in time $(|\Gamma|^k\cdot|Q_{\overline{A}}|)^{O(1)}\cdot 2^{O(|Q|^2)}$ ($|\Gamma|^k = \expk{1}(N^{O(1)})$; at $n{=}1$, $|Q|=O(N)$ gives $2^{O(N^2)}=\expk{1}(N^{O(1)})$; at $n\ge 2$, $2^{O(|Q|^2)}=\expk{n}(N^{O(1)})$). By induction on $n \ge 1$, every $\Sigma_n[\exists]$-formula has an $\NPTA$ with $\le \expk{n}(N^{O(1)})$ states and $\le \expk{n-1}(N^{O(1)})$ priorities: guessing at the root an active NNF leaf subset $L_{\mathrm{act}}$ (factor $2^{|\psi|} \le 2^N$), complementing $\Sigma_{n-1}$- or atomic $\NPTA$s gives $\le \expk{n}(N^{O(1)})$ states and $d_j \le \expk{n-1}(N^{O(1)})$ priorities; intersecting $L_{\mathrm{act}}$ ($k'$ copies of $M_U$, each of $d_{M_U}$ priorities, plus 1-/2-state equality/disequality $\NPTA$s) via a Streett-to-parity Index Appearance Record~\cite{Loding99} over $K \le D := k' d_{M_U} + \sum d_j = \expk{n-1}(N^{O(1)})$ pairs adds $K!\cdot(2K{+}1) \le 2^{O(D\log D)} = \expk{n}(N^{O(1)})$ states and $d' = 2K{+}1 = \expk{n-1}(N^{O(1)})$ priorities; projection ($\exists$) preserves both. For a sentence ($k=0$), $\NPTA$ emptiness reduces to a parity game ($|V| \le |Q'| + |Q'|^3 = \expk{n}(N^{O(1)})$ vertices, $d' = \expk{n-1}(N^{O(1)})$ priorities), solved in time~\cite{CaludeJKLS17} $|V|^{O(\log(d'+2))} = \expk{n}(N^{O(1)})$.
\end{proof}

\subsection{Failure of \texorpdfstring{$\omega$}{omega}-Regularity and Undecidability of \texorpdfstring{$\Eram$}{ram}}\label{sec:omega-ramsey}

\begin{lemma}[Failure of $\omega$-Regularity under $\Eram$]\label{lem:omega-ramsey-nonreg}
Over $\Gamma = \{0,1\}$, let $R_{\lim}(u,x,y)$ hold iff $u = 10^{n_1}10^{n_2}\cdots \in (10^+)^\omega$ (with $0$-blocks $B_k$ of length $n_k \ge 1$), $x$ and $y$ each contain a unique \texttt{1} inside every $B_k$ (at positions $p_k(x),p_k(y) \in B_k$) and \texttt{0} at every \texttt{1} of $u$, and $\exists K \ge 1\;\forall k \ge K : p_k(x) < p_k(y)$. Then:
\begin{enumerate}
  \item $R_{\lim}$ is recognized by a $9$-state synchronous $3$-tape $\NBA$ $M_{\lim}$, and for every $u$, $R_{\lim}(u,\cdot,\cdot)$ is a strict partial order (irreflexive and transitive).
  \item $L_{\lim} := \{u \in \{0,1\}^\omega \mid \Eram x,y : R_{\lim}(u,x,y)\} = \{10^{n_1}10^{n_2}\cdots \mid \lim_{k\to\infty} n_k = \infty\}$ is \emph{not $\omega$-regular}.
  \item Replacing $p_k(x) < p_k(y)$ by $p_k(x) \ne p_k(y)$ yields a symmetric $R_{\ne}$ with projection $L_{\lim}$, and an undirected injective $\omega$-automatic graph $G=(V,E)$ where $\{v \in V \mid N_G(v)\text{ has an infinite anticlique}\}$ is not $\omega$-regular.
\end{enumerate}
\end{lemma}
\begin{proof}
(1)~$M_{\lim}$ has states $\{\mathrm{init},\mathrm{pre}_{00},\mathrm{pre}_{10},\mathrm{pre}_{01},\mathrm{pre}_{11},\mathrm{post}_{u1},\mathrm{post}_{00},\mathrm{post}_{10},\mathrm{post}_{11}\}$, $I=\{\mathrm{init}\}$, $F=\{\mathrm{post}_{u1}\}$: before threshold $K$, $\mathrm{pre}_{ab}$ checks one \texttt{1} per track per $0$-block and jumps on $(1,0,0)$ from $\mathrm{init}/\mathrm{pre}_{11}$ to $\mathrm{post}_{u1}$; thereafter $\mathrm{post}_{u1} \to (\mathrm{post}_{00})^* \to \mathrm{post}_{10} \to \mathrm{post}_{11} \xrightarrow{(1,0,0)} \mathrm{post}_{u1}$ (with $\mathrm{post}_{u1} \xrightarrow{(0,1,0)} \mathrm{post}_{10}$ when $p_k(x)$ is the first $0$ of $B_k$) enforces $p_k(x) < p_k(y)$. Strict partial order follows from $<$ on $\N$ (via $\max(K_1,K_2)$).

(2)~($\Leftarrow$) If $n_k \to \infty$, let $x_i$ ($i \ge 1$) mark offset $\min(i,n_k)$ in $B_k$; for $i < j$, $n_k \ge j$ eventually gives $p_k(x_i) < p_k(x_j)$ (and $x_i \ne x_j$ by irreflexivity). ($\Rightarrow$) Given a clique $(x_i)_{i \ge 1}$, if $S := \{k \mid n_k \le B\}$ were infinite, picking $k \in S$ past $\max_{1 \le i < j \le B+1} K_{i,j}$ yields $p_k(x_1) < \dots < p_k(x_{B+1})$ inside $B_k$, contradicting $|B_k| \le B$. Finally, $10^1 10^2 10^3 \cdots \in L_{\lim}$, whereas every non-empty $\NBA$ accepts some $vw^\omega$ ($|w| \ge 1$) with cofinite block lengths $\le |w|$, so $vw^\omega \notin L_{\lim}$.

(3)~For $R_{\ne}$, the same $B{+}1$ pigeonhole argument forces $B{+}1$ distinct positions in $B_k$. Encode $V := V_0 \cup V_1 \subseteq (\{0,1\}^2)^\omega$ with $V_0 := \{(0,0)\} \cdot \conv((10^+)^\omega, 0^\omega)$ (vertices $0u$) and $V_1 := \{(1,0)\} \cdot \conv(\{(u,x) \mid x\text{ marks one \texttt{1} per block of } u\})$ (vertices $1(u,x)$), with undirected edges $\{0u, 1(u,x)\}$ and $\{1(u,x), 1(u,y)\}$ whenever $x \ne y$ and $\neg R_{\ne}(u,x,y)$ (i.e.\ $(x[t],y[t])=(1,1)$ infinitely often, $\omega$-regular). Then $S_G := \{v \in V \mid N_G(v)\text{ has an infinite anticlique}\}$ satisfies $S_G \cap V_0 = \{(0,0)\} \cdot \conv(L_{\lim}, 0^\omega)$, hence is not $\omega$-regular.
\end{proof}

\begin{lemma}[Unbounding Bridge]\label{lem:unb-bridge}
Let $M,A,S,x,y \in \{0,1\}^\omega$, and let $R_{\lim}^{\mathrm{sel}}(M,A,S,x,y)$ hold iff $M$ has infinitely many \texttt{1}s at $m_0 < m_1 < \cdots$, $S \subseteq M$ selects infinitely many intervals $I_k := [m_k, m_{k+1})$, $x,y$ are \texttt{0} before $m_0$ and on unselected intervals, on each selected $I_k$ each of $x,y$ puts one \texttt{1} in $A \cap I_k$, and $\exists K\;\forall k \ge K : S[m_k]{=}1 \Rightarrow p_k(x) < p_k(y)$. Then $R_{\lim}^{\mathrm{sel}}$ is strictly irreflexive and recognized by a $12$-state synchronous $\NBA$, and for infinite $M$,
\[
  \mathrm{Unb}(M,A) := \exists S\,\Eram x,y : R_{\lim}^{\mathrm{sel}}(M,A,S,x,y) \in \Sigma_1[\exists,\Eram]
  \;\Longleftrightarrow\;
  \sup_{k \ge 0} |A \cap I_k| = \infty.
\]
\end{lemma}
\begin{proof}
The $12$-state $\NBA$ extends $M_{\lim}$ with $\mathrm{preSkip}/\mathrm{postSkip}$ states and accepting entries $\mathrm{post}_{00}^{\mathrm{acc}},\mathrm{post}_{10}^{\mathrm{acc}}$ for inclusive $A[m_k]=1$ hits. ($\Leftarrow$) Pick $k_0 < k_1 < \cdots$ with $|A \cap I_{k_r}| > r$, set $S := \{m_{k_r}\}$, and let $x_i$ mark the $\min(i,|A \cap I_{k_r}|)$-th position of $A \cap I_{k_r}$. ($\Rightarrow$) For any $B \ge 1$, pick a selected $I_k$ past $\max_{1 \le i < j \le B+1} K_{i,j}$ (non-empty index set); then $p_k(x_1) < \dots < p_k(x_{B+1}) \in A \cap I_k$ gives $|A \cap I_k| \ge B{+}1$.
\end{proof}

\begin{proof}[Proof of Theorem~\ref{thm:omega-ramsey}]
Part~(1) follows from \cref{lem:omega-ramsey-nonreg}; defining $E_{\mathrm{tr}}$ on $V = V_0 \cup V_1$ by $(0u, 1(u,x)) \in E_{\mathrm{tr}}$ and $(1(u,x), 1(u,y)) \in E_{\mathrm{tr}} \iff R_{\lim}(u,x,y)$ gives a strict partial order with $\mathrm{Rec}(V)[E_{\mathrm{tr}}] \cap V_0 = \{(0,0)\}\cdot\conv(L_{\lim},0^\omega)$ (infinite $E_{\mathrm{tr}}$-paths from $0u$ are $R_{\lim}(u,\cdot,\cdot)$-cliques), hence non-$\omega$-regular.

For Part~(2), we reduce $2$-counter Minsky halting ($\calM$, $q_{\mathrm{init}} \ne q_{\mathrm{acc}}$) to model checking a fixed $\varphi_{\mathrm{undec}} \in \Sigma_8[\exists,\Eram]$ over a machine-independent signature $\tau_{\mathrm{undec}}$ ($\Delta_\calM$ enters only $\Gamma_\calM$ and the $\NBA$ transition tables of $P_\calM$, with $U_\calM := \Gamma_\calM^\omega$, $\Gamma_\calM := (\{1,2,3,4\} \times (\Delta_\calM \cup \{\mathrm{acc},\bot\})) \cup \{0,1\}$), interpreting the depth-$4$ trees of~\cite[Sections~2--3]{BojanczykPT16} via \cref{lem:unb-bridge}. Valid tree words $w$ ($R_{\mathrm{tree4}}(w)$) start with $(1,\bot)$ and have infinitely many $(1,\bot)$ blocks (even depth-$2$ degree $\ge 4$, depth-$2$/$3$ degrees $\ge 1$); subset variables range over $\{0,1\}^\omega$. Nine $\omega$-regular depth-$3$ views $v \in \{1,2,3\} \cup \{4_b,5\mathrm{a}_b,5\mathrm{b}_b \mid b \in \{1,2\}\}$ extract marker sets $(M_v,D_v,L_v)$ via $1$-/$3$-state trackers (Views~1--3), unambiguous $9$-state lookahead skipping short initial blocks lacking $X\dots X{+}3$ (Views~$4_b$: $X_b \cup Y_b$), and unambiguous $5$-state lookahead omitting the first depth-$3$ child when degree $\ge 2$ and skipping degree-$1$ subtrees on finitely many initial blocks (Views~$5\mathrm{a}_b/5\mathrm{b}_b$: $A \cup B^{-1}$; \cref{app:omega-views}). To avoid any extra $\exists A$ quantifier (locking exact $\Sigma_8$), each view's $7$-/$8$-tape kernel $R_{\lim,v}^{\mathrm{sel}}(w,\mathbf{p},Z,G,C,S,x,y)$ runs $M_{\lim}^{\mathrm{sel}}$ directly on $A_{\mathrm{eff}}(t) \iff \mathsf{inC}(t) \wedge (t \in L_v) \wedge (G[t]{=}1)$ and \emph{truncates every selected $S$-block at the next $M_v$-marker} (never merging unselected blocks between sparse $Z$-markers):
\begin{itemize}
  \item \emph{Level~1 ($\Sigma_1/\Pi_1$)}: $\mathrm{Unb}_v(w,\mathbf{p},Z,G,C) := \exists S\,\Eram x,y : R_{\lim,v}^{\mathrm{sel}} \in \Sigma_1[\exists,\Eram]$, $\mathrm{Bnd}_v := \neg\mathrm{Unb}_v \in \Pi_1[\exists,\Eram]$ (likewise $\mathrm{Bnd}_{\mathrm{d1},v} \in \Pi_1$ on $(M_v,D_v)$), and $\mathrm{LimInf}_{\mathrm{d3}}(w) := \Eram x,y : R_{\lim,\mathrm{d3}}(w,x,y) \in \Sigma_1[\Eram]$ (strictly irreflexive $M_{\lim}$ across depth-$3$ blocks: degrees $\to \infty$).
  \item \emph{Levels~2--6 ($\Pi_2 \to \Sigma_3 \to \Pi_4 \to \Sigma_5 \to \Pi_6$)}: For view $v$ (alternating $U,V \subseteq M_v$, leaf subsets $G_1,G_2 \subseteq L_v$ on $U,V$ via $R_{\mathrm{sub},v}$, depth-$2$ child selectors $C_\alpha,C_\beta$ on $U,V$), set $C_\alpha \sim_{\mathrm{asym}} C_\beta := \forall Z_U,Z_V : R_{\mathrm{pair},v}(U,V,Z_U,Z_V) \to \bigl(\mathrm{Bnd}_v(w,\mathbf{p},Z_U,G_1,C_\alpha) \leftrightarrow \mathrm{Bnd}_v(w,\mathbf{p},Z_V,G_2,C_\beta)\bigr) \in \Pi_2[\exists,\Eram]$, $\mathrm{Mix}_v(G_1,G_2) := \forall C_\alpha\,\exists C_\beta : C_\alpha \sim_{\mathrm{asym}} C_\beta \in \Pi_4[\exists,\Eram]$, and $\mathrm{AlmostConst}_v := \mathrm{Bnd}_{\mathrm{d1},v} \wedge \forall U,V,G_1\,\exists G_2 : \mathrm{Mix}_v(G_1,G_2) \in B\Sigma_6[\exists,\Eram]$ ($\equiv \Pi_6$, guarded by $R_{\mathrm{alt},v},R_{\mathrm{sub},v},R_{\mathrm{choice},v}$), which by~\cite[Lemmas~2.2, 3.1]{BojanczykPT16} holds iff view~$v$'s depth-$1$ degree is eventually constant.
  \item \emph{Levels~7--8 ($\Pi_7 \to \Sigma_8$)}: By~\cite[Lemmas~3.1--3.2]{BojanczykPT16}, $\mathrm{IsSel}(w,X) := R_{\mathrm{oneD2}}(w,X)$ ${}\wedge \mathrm{AlmostConst}_2(w,X) \in B\Sigma_6$ defines depth-$2$ selectors. Set $\varphi_{\mathrm{undec}} := \exists w : \bigl(R_{\mathrm{tree4}}(w)$ ${}\wedge \mathrm{LimInf}_{\mathrm{d3}}(w)$ ${}\wedge \mathrm{AlmostConst}_1(w)$ ${}\wedge \forall X : (\mathrm{IsSel}(w,X) \to \mathrm{CheckStep}(w,X))\bigr) \in \Sigma_8[\exists,\Eram]$, where $\mathrm{CheckStep} \in B\Sigma_6$ asserts $\mathrm{AlmostConst}_3(w,X)$ and, under $R_{\mathrm{odd}}^{\mathrm{cofin}}(w,X)$ ($X_1{=}X,\allowbreak X_2{=}X{+}1,\allowbreak Y_1{=}X{+}2,\allowbreak Y_2{=}X{+}3$): eventual constant $\lambda_j \in \Delta_\calM \cup \{\mathrm{acc}\}$; at $i{=}1$, $\mathrm{src}(\lambda_1)=q_{\mathrm{init}}$ and $X_1,X_2$ eventually have degree~$1$; at $i{=}2d{-}1$, $\lambda_d = \mathrm{acc}$; on non-last odd pairs, $\lambda_j \in \Delta_\calM$ chains state-consistently to $Y_1$ ($O(|\Delta_\calM|)$ states) and $\bigvee_{\mathrm{op}} (R_{\mathrm{op}}^{\mathrm{cofin}} \wedge \Phi_{\mathrm{op}})$ ($\mathrm{op} \in \{\mathrm{inc}_b,\allowbreak\mathrm{dec}_b,\allowbreak\mathrm{zero}_b\}$) enforces $\mathrm{Inc}(X_b,Y_b)$, $\mathrm{Inc}(Y_b,X_b)$, or $R_{\deg=1}^{\mathrm{cofin}}(X_b) \wedge R_{\deg=1}^{\mathrm{cofin}}(Y_b)$ and $\mathrm{Same}$ on the other counter ($\mathrm{Same}(A,B) := \mathrm{AlmostConst}(A \cup B)$, $\mathrm{Inc}(A,B) := R_{\deg\ge 2}^{\mathrm{cofin}}(B) \wedge \mathrm{AlmostConst}(A \cup B^{-1})$; \cref{app:omega-views}). Thus $\mathrm{LimInf}_{\mathrm{d3}}$ ensures well-formedness, $\mathrm{AlmostConst}_1$ fixes eventual even width $2d \ge 4$, $\mathrm{IsSel}$ ranges over constant offsets $i \in \{1,\dots,2d\}$, and $\mathrm{AlmostConst}_3$ fixes each eventual counter degree $n_i = c{+}1$ (finite-prefix invariance absorbs skipped short blocks), giving $P_\calM \models \varphi_{\mathrm{undec}} \iff \calM$ halts (Prop.~\ref{prop:omega-undec-full}).
\end{itemize}
\emph{Pure $\Sigma_8[\Eram]$, $\mathcal{N}_\omega$, and $\omega$-trees.} Since $\varphi_{\mathrm{undec}}$ is equality-free with strictly irreflexive $\Eram$-kernels ($R_{\lim,\mathrm{d3}},R_{\lim,v}^{\mathrm{sel}},R_{\mathrm{d1},v}^{\mathrm{sel}}$), $S^{\mathfrak{c}}$ padding yields pure $\Sigma_8[\Eram]$ undecidability (Prop.~\ref{prop:omega-undec-full}). On $\mathcal{N}_\omega = (\{0,1\}^\omega,\subseteq,\mathrm{Sing},<)$ ($<$: $3$-state $\NBA$), $\FO[\exists]$ equals $\mathrm{MSO}$ on $(\N,<)$, so bit-encoding $w$ and Büchi-defining $P_\calM$'s relations translates $\varphi_{\mathrm{undec}}$ into $\FO[\exists,\Eram]$; embedding $u \in \Gamma_\calM^\omega$ along $0^\omega$ of $T_{\Gamma_\calM \cup \{\pad\}}^\omega$ lifts each $\NBA$ in linear time to an $\NPTA$, transferring $\Sigma_8[\exists,\Eram], \Sigma_8[\Eram]$ undecidability to $\omega$-trees (Prop.~\ref{prop:omega-undec-full}, Step~6).
\end{proof}

\section{Mechanized Lean 4 Formalization and Differential Testing}\label{sec:lean}

The zero-Mathlib Lean~4.37.1 library \texttt{AutoQuant} (30,633 LOC, 11 modules, 1,184 decls, 7,917 kernel constants) builds with zero \texttt{sorry}/warnings and axioms \texttt{propext}, \texttt{Classical.choice}, \texttt{Quot.sound} (\cref{tab:lean}, \cref{app:lean-sigs}). It mechanizes definability ($\FO[\exists,\Einf,\Eram]$ on words/\allowbreak trees; $\Sigma_n[\exists,\Einf,\Eunc]$ on $\omega$-words over \texttt{NBAComplementer}/\allowbreak\texttt{HasTier}; $\MOD$; elimination/\allowbreak Chain-of-Spines; non-inj.\ normalization) and core reductions (unbounded-rank comb-NBTA, Thm.~\ref{thm:tree-ramsey}, Thm.~\ref{thm:omega-ramsey}(2)); presentations/complexity are analytical.

\begin{table}[t]
\centering
\caption{Zero-Mathlib Lean~4 \texttt{AutoQuant} (30,633 LOC = 30,622+11 root; 1,184 decls; zero \texttt{sorry}).}\label{tab:lean}
\scriptsize
\setlength{\tabcolsep}{2.8pt}
\renewcommand{\arraystretch}{1.08}
\begin{tabular}{@{}l l l r@{}}
\toprule
\textbf{Scope} & \textbf{Lean 4 Module} & \textbf{Flagship Theorems (App.~\ref{app:lean-sigs})} & \textbf{LOC} \\
\midrule
Comb., $\sim_e$ & \texttt{Combinatorics.lean} & \texttt{ramsey2}, \texttt{seq\_compact}, \texttt{FinType.nodup} & 808 \\
Lems.~\ref{lem:prenex}--\ref{lem:word-ramsey} & \texttt{WordRamsey.lean} & \texttt{existsRam\_and\_right}, \texttt{prefixRamseyNFA\_iff} & 648 \\
Lems.~\ref{lem:tree-elim}--\ref{lem:tree-ramsey} & \texttt{TreeQuantifiers.lean} & \texttt{treeExists}/\texttt{treeInf}/\texttt{treeRamNFTA\_iff} & 2,395 \\
Thm.~\ref{thm:omega-collapse} & \texttt{OmegaChain.lean} & \texttt{chainNBA\_accepts\_iff}, \texttt{chainState\_card\_le} & 4,015 \\
Lems.~\ref{lem:omega-ramsey-nonreg}--\ref{lem:unb-bridge} & \texttt{OmegaRamseyUndec.lean} & \texttt{not\_omegaRegular\_limInf}, \texttt{selLimNBA} & 2,859 \\
$\FO/\MOD$ & \texttt{FullFormula.lean} & \texttt{word\_}/\texttt{tree\_}/\texttt{omega\_fullFormula\_compile} & 4,379 \\
Cor.~\ref{cor:noninj} & \texttt{ReductionsAndNonInj.lean} & \texttt{noninj\_word\_lrep\_eval\_iff}, pad & 1,837 \\
App.~\ref{app:tree-dta}.5 & \texttt{UnboundedRankNBTA.lean} & \texttt{rawCombNBTA\_exists\_iff\_clique} & 3,555 \\
Thm.~\ref{thm:tree-ramsey} & \texttt{TreeLowerBound.lean} & \texttt{theorem3\_succinct\_bglz\_iff}, \texttt{initDFARun} & 3,008 \\
Thm.~\ref{thm:omega-ramsey}(2) & \texttt{OmegaUndecFull.lean} & \texttt{prop28\_minsky\_iff\_phiUndec} (BPT16) & 7,118 \\
\bottomrule
\end{tabular}
\end{table}

\texttt{verify/run\_all.py} runs 89,894 differential checks (819 instances): \emph{Suites~1--3}: 342 word (65,532, Lem.~\ref{lem:word-ramsey}), 276 tree (5,844, Lems.~\ref{lem:tree-elim}--\ref{lem:tree-ramsey}), 168 $\NBA$s (4,548, $\{\exists,\Einf,\Eunc\}$, incl.\ delayed divergence $I{=}\{0\}, F{=}\{1\}, 0 \xrightarrow{0}\{0,1\}, 1 \xrightarrow{1}0$); \emph{Suites~4--5}: 17 tree-gadget (5,829: $M_S$, L1/L2 Stockmeyer dual-carry, init-DFA, 3-cell ATM DTA) and 16 $\omega$-undec/non-inj (8,141: $M_{\lim}/M_{\lim}^{\mathrm{sel}}$, $<_{\mathrm{llex}}/L_{\mathrm{rep}}$, 3/9/5-state views, $R_{\mathrm{chain}}$, 6 Minsky machines).

\section{Conclusion and Open Problems}\label{sec:conclusion}

We established the \emph{three-way Ramsey trichotomy} and Chain-of-Spines collapse (\cref{tab:landscape}). Three open problems remain:
(1)~$\Sigma_n[\exists,\Einf,\Eunc]$ on $\omega$-trees: placing it in $n$-$\EXPTIME$ (decidable via~\cite{BaranyKR10}) must handle unbounded frontiers $\{0,1\}^d$ obstructing single-point merging (\cref{thm:omega-collapse});
(2)~low-level $\Eram$ on $\omega$-words: $\Eram(\Sigma_0)$, $1 \le n \le 7$, and $\exists^{\mathrm{ram}}_{>\aleph_0}$~\cite{Kuske10};
(3)~non-injective trees/$\omega$-words: extending Thms.~\ref{thm:tree-fo}--\ref{thm:tree-ramsey}, \ref{thm:omega-main} to regular congruences~\cite{KaiserRB08}.

\section*{Disclosure of AI Assistance}

Per LICS 2027 policy, the authors directed the research questions, proof development, and verification workflow, revised all text and figures, and take full responsibility for all claims and proofs. LLMs (Gemini, GPT, and Claude) assisted substantively in literature survey, proof exploration, initial drafts of prose and TikZ figures, Lean~4 and Python implementation, and pre-submission auditing; \Cref{sec:lean} delineates the mechanized and analytical parts.

\clearpage
\bibliographystyle{plainurl}
\bibliography{refs}

\clearpage
\appendix

\section{Bottom-Up \texorpdfstring{$\DTA$}{DTA} Invariants for \texorpdfstring{$R_{\mathrm{syn}}^{\mathrm{ram}}$}{Rsyn} in Theorem~\ref{thm:tree-ramsey}}\label{app:tree-dta}

This appendix supplies the explicit deterministic bottom-up state invariants establishing that $R_{\mathrm{syn}}^{\mathrm{ram}}(s,t,z)$ in the proof of \cref{thm:tree-ramsey} is recognized by a synchronous $\DTA$ with $O(m \cdot |\Sigma_{\mathrm{ext}}|^4) = O(m \cdot |Q_\calM|^4 \cdot |\Sigma_\calM|^4)$ states and polynomial encoded transition size for fixed $n$ and fixed ATM $\calM$.

\paragraph*{1. Canonical Carry Invariants ($\star_{\mathrm{out}}, \star_{\mathrm{in}}$) in $3 \times 3 = 9$ States.}
Along any right-leaning Level-$k$ spine ($2 \le k \le n$), bottom-up evaluation proceeds from the MSB leaf $\mathrm{end}_k$ upward toward the LSB root cell~$0$. To verify that $\star_{\mathrm{out}} = 1$ occurs \emph{uniquely} at the first $0$-bit from the root (preceded only by $1$-bits, and nowhere if the spine is all-$1$), track a $3$-state component $q_{\mathrm{out}} \in \{\mathsf{all1},\,\mathsf{has0},\,\mathsf{seen}\}$ initialized to $\mathsf{all1}$ at $\mathrm{end}_k$, with deterministic transitions on cell label $(b, \star_{\mathrm{out}}) \in \{0,1\}^2$:
\begin{itemize}
  \item from $\mathsf{all1}$: $(1,0) \mapsto \mathsf{all1}$, $(0,1) \mapsto \mathsf{seen}$, $(0,0) \mapsto \mathsf{has0}$; all other pairs reject;
  \item from $\mathsf{has0}$: $(0,1) \mapsto \mathsf{seen}$, $(0,0) \mapsto \mathsf{has0}$, $(1,0) \mapsto \mathsf{has0}$; any $\star_{\mathrm{out}}=1$ at $b=1$ or second $\star_{\mathrm{out}}=1$ rejects;
  \item from $\mathsf{seen}$: $(1,0) \mapsto \mathsf{seen}$; any $(0,\cdot)$ or $(\cdot,1)$ rejects (forbidding any $0$-bit or duplicate carry strictly above the $\star_{\mathrm{out}}=1$ cell).
\end{itemize}
The spine root accepts iff $q_{\mathrm{out}} \in \{\mathsf{all1},\,\mathsf{seen}\}$: $\mathsf{all1}$ matches precisely all-$1$ spines with no $\star_{\mathrm{out}}$, and $\mathsf{seen}$ matches precisely spines with a unique $(0,1)$ cell above which every bit is $1$ and below which no $\star_{\mathrm{out}}=1$ appears. The dual $3$-state automaton $q_{\mathrm{in}}$ (swapping $0 \leftrightarrow 1$) independently verifies $\star_{\mathrm{in}}$. Both checks depend solely on the spine's own bits, requiring $9$ deterministic states.

\paragraph*{2. Frontier Alignment, Level-$1$ Length, and Root Configuration.}
At each node of $\conv(s,t,z)$:
\begin{itemize}
  \item \emph{Skeleton and frontier}: Each node tracks whether it lies strictly below a frontier root $(s(u),t(u)) = (c,a)$ (where $s = \pad$, $\circ$-slots must expand in $z$, and $I_u$ is verified all-$0$ at $u{\cdot}4$), on $a(s)$ (where $s$ and $t$ agree on \texttt{a}-nodes and $\circ$-slots stay unexpanded in $z$), or on a leaf $c \in ac(s) \cap a(t)$. Every non-$\circ$ node of $t$ is checked letter-for-letter equal to $z$.
  \item \emph{Level-$1$ chain length}: A unary counter in $\{0,1,\dots,m\}$ initialized to $0$ at $\mathrm{end}_1$ increments on each $\{0_1,1_1\}$ symbol and accepts at a Level-$1$ root iff the count equals $m$ ($m+1$ deterministic states).
  \item \emph{Address spine endpoints}: Each Level-$k$ address spine tracks two $1$-bit flags confirming that its bottom cell (attached to $\mathrm{end}_k$) has all-$1$ address bits and its root cell (checked at the spine's parent) has all-$0$ address bits.
  \item \emph{Root configuration $q_0 w_0 \cdots w_{m-1} \sqcup^*$}: A deterministic reverse-DFA of $m+1$ active states ($\mathsf{blank}$, $\mathsf{pos}_{m-1},\dots,\mathsf{pos}_0$, plus a rejecting sink) runs bottom-up along the root configuration spine: starting at $\mathsf{blank}$ above the branching node, blank cells $\sqcup$ preserve $\mathsf{blank}$, and reading $w_{m-1},\dots,w_1,(q_0,w_0)$ (directly $(q_0,w_0)$ when $m=1$) advances deterministically to $\mathsf{pos}_0$ at cell~$0$.
\end{itemize}

\paragraph*{3. Bottom-Up 3-Cell Neighborhood Verification Across Configurations.}
Fix a candidate ATM computation tree $\tau = \delta_t(v)$ inside a frontier subtree $t \downarrow u$. Every configuration $C$ is a right-leaning spine of tape cells $0,1,\dots,N_n{-}1$ ending in a branching node $\mathrm{end}_{\mathrm{cfg}}$ labeled by $t$'s fixed move tag: rank~$0$ ($\mathrm{acc}$), rank~$1$ ($\exists_1$ or $\exists_2$, leading to child configuration $C_1$), or rank~$2$ ($\forall$, leading to child configurations $C_1, C_2$). Let $\Sigma_{\mathrm{ext}} := \Sigma_\calM \cup (Q_\calM \times \Sigma_\calM) \cup \{\vdash,\dashv\}$ denote cell symbols (encoding whether the ATM head is present at the cell, plus wall sentinels).

Bottom-up along a configuration spine $C$, the $\DTA$ maintains the deterministic tuple
\[
  \bigl(\mathrm{hd} \in \{0,1\},\;\mathrm{tag} \in \{\mathrm{acc},\exists_1,\exists_2,\forall\},\;\mathrm{child}_1,\mathrm{child}_2 \in \Sigma_{\mathrm{ext}} \cup \{\bot\},\;\mathrm{st}_{\bullet}\bigr),
\]
where $\mathrm{hd}$ ensures \emph{exactly one} head symbol per configuration (and, when flipping $0 \to 1$ at the unique head cell, verifies deterministically that the head state's control type (accepting, existential, or universal) agrees with $\mathrm{tag}$), $\mathrm{tag}$ remembers the move tag from $\mathrm{end}_{\mathrm{cfg}}$, $(\mathrm{child}_1,\mathrm{child}_2)$ carry the $\bullet$-cell symbol(s) $\sigma'_p$ reported from $C$'s child configuration(s) (with $\mathrm{child}_2 = \bot$ for rank~$1$ and both $\bot$ for $\mathrm{acc}$), and $\mathrm{st}_{\bullet}$ tracks the $\bullet$-cell transition check through four deterministic phases:
\begin{enumerate}
  \item $\mathsf{wait}$ (below the $\bullet$-cell): initialized at $\mathrm{end}_{\mathrm{cfg}}$; records only the symbol $\sigma_{\mathrm{below}} \in \Sigma_{\mathrm{ext}}$ of the immediately lower cell (initialized to $\dashv$ at $\mathrm{end}_{\mathrm{cfg}}$).
  \item $\mathsf{at}(\sigma_p, \sigma_{p+1})$ (immediately upon reading the unique $\bullet$-marked cell~$p$ with symbol $\sigma_p$): transitions from $\mathsf{wait}(\sigma_{p+1})$ to $\mathsf{at}(\sigma_p, \sigma_{p+1})$ (rejecting if a second $\bullet$ is later encountered).
  \item $\mathsf{done}(\sigma_p)$ (immediately above cell~$p$, upon reading cell~$p{-}1$ with symbol $\sigma_{p-1}$): if $\mathrm{tag} \ne \mathrm{acc}$, verifies deterministically that $(\sigma_{p-1}, \sigma_p, \sigma_{p+1})$ transitions under $\calM$'s move $\mathrm{tag}$ to $\mathrm{child}_1$ (and to $\mathrm{child}_2$ if $\mathrm{tag}=\forall$); if $\mathrm{tag} = \mathrm{acc}$, no child transition check is needed (leaf acceptance is enforced by the $\mathrm{hd}$ control-type check). In both cases it transitions to $\mathsf{done}(\sigma_p)$ and preserves $\sigma_p$ unchanged up to cell~$0$.
  \item \emph{Root boundary (cell~$0$)}: At the parent node reading cell~$0$'s exported tuple (the \texttt{a}-node $v$ for the root configuration, or the parent configuration's $\mathrm{end}_{\mathrm{cfg}}$), if cell~$0$'s state is $\mathsf{at}(\sigma_0, \sigma_1)$ (so the $\bullet$-cell is cell~$0$ itself), the parent transition verifies $(\vdash, \sigma_0, \sigma_1) \xrightarrow{\mathrm{tag}} (\mathrm{child}_1, \mathrm{child}_2)$ when $\mathrm{tag} \ne \mathrm{acc}$ and records $\sigma_0$ as the child symbol; otherwise cell~$0$ must export $\mathsf{done}(\sigma_p)$ and the parent records $\sigma_p$.
\end{enumerate}
Because $\mathrm{tag}$ is fixed inside $t$ and every configuration has exactly one $\bullet$-cell whose address $A_p = I_{\mathrm{cell}} = I_v$ is enforced equal across the entire tree $\tau$ by the Level-$n$ copy clauses (ii)--(iv), all parent and child configurations compare their symbols at the \emph{exact same} tape cell $p = I_v$, and no witness $z$ can alter existential branch choices across different clique pairs $(t_{k-1}, t_{N_n})$. Total states of $R_{\mathrm{syn}}^{\mathrm{ram}}$ remain $O(m \cdot |\Sigma_{\mathrm{ext}}|^4) = O(m \cdot |Q_\calM|^4 \cdot |\Sigma_\calM|^4)$, with polynomial encoded transition size for fixed $\calM$. In \texttt{TreeLowerBound.lean}, \texttt{NoBug} enforces Clause~(ii) at the root configuration and propagates $I_{\mathrm{cell}}$ locally via Clause~(iii) across frontier subtrees $t \downarrow u$ (omitting decorations on $a(s)$ outside $t \downarrow u$, which canonical completeness witnesses copy unchanged).

\paragraph*{4. Global Soundness of the Succinct Counter Reduction.}
We now assemble the local automata invariants above and \cref{lem:stockmeyer} into an end-to-end soundness theorem establishing non-circular address validity and witness consistency across all clique pairs.

\begin{lemma}[Global Soundness of Succinct Counter Reduction]\label{lem:tree-global-sound}
Let $(t_j)_{j \ge 0}$ be an infinite directed clique witnessing $\calS(P_w) \models \Eram s,t\,\exists z : \mathrm{NoBug}_n(s,t,z)$ ($n \ge 1$). Define $v_1 \in \min(a(t_1) \setminus a(t_0))$ and inductively $v_{k+1} = v_k \cdot 2 \cdot 1^{c_k} \in \min(a(t_{k+1}) \setminus a(t_k))$ for $1 \le k < N_n$, and set $\tau := \delta_{t_{N_n}}(v_{N_n})$. Then $\tau$ is a valid accepting computation tree of the ATM $\calM$ on input $w$.
\end{lemma}
\begin{proof}
For every $k \in \{1,\dots,N_n\}$, let $z_k$ witness $\mathrm{NoBug}_n(t_{k-1}, t_{N_n}, z_k)$. We verify five properties in strict non-circular order:
\begin{enumerate}
  \item \emph{Non-circular inductive validity of all Level-$r$ trees ($r = 1,\dots,n$) inside $t_{N_n} \downarrow u$ (for every frontier root $u \in \min(a(t_{N_n}) \setminus a(t_{k-1}))$)}:
    \emph{Base $r = 1$}: $R_{\mathrm{syn}}^{\mathrm{ram}}$ forces every Level-$1$ subtree inside $t_{N_n} \downarrow u$ (in $z_k$) to be a unary chain of exact length $m$, hence valid in $\calT_1$.
    \emph{Step $2 \le r \le n$}: Assume by induction that every Level-$(r{-}1)$ subtree inside $t_{N_n} \downarrow u$ is valid in $\calT_{r-1}$. By the local precondition of \cref{lem:stockmeyer}, $\mathrm{BadSucc}_{r-1}$ applies soundly to every Level-$(r{-}1)$ pair $(R_i,R_{i+1})$ inside $t_{N_n} \downarrow u$. Consider any Level-$r$ tree $U$ inside $t_{N_n} \downarrow u$: its index spine consists of Level-$(r{-}1)$ left children $R_0,\dots,R_L$ (all in $t_{N_n} \downarrow u$, hence valid in $\calT_{r-1}$ by IH), with $R_0 = 0$ and $R_L = N_{r-1}-1$ enforced by $R_{\mathrm{syn}}^{\mathrm{ram}}$; every adjacent pair $(R_i, R_{i+1})$ satisfies $\val(R_{i+1}) = \val(R_i)+1$ by the negated Level-$(r{-}1)$ successor clause ($\neg R_{\mathrm{hasbadsucc}_1}$ when $r=2$, and $\neg\exists X : (R_{\mathrm{adj}_{r-1}} \wedge \mathrm{BadSucc}_{r-1})$ when $r \ge 3$); and $U$'s carry bits satisfy the canonical carry invariant by Part~1 above. Thus $L = N_{r-1}-1$, $R_i$ encodes $i$ for all $i$, and $U \in \calT_r$. Level-$r$ validity inside $t_{N_n} \downarrow u$ thus relies solely on Level-$(r{-}1)$ comparisons inside $t_{N_n} \downarrow u$, closing the induction without circularity.
  \item \emph{Exact tape spine length and addresses at Level~$n$}: Since all Level-$n$ trees in $t_{N_n} \downarrow u$ are valid in $\calT_n$, \cref{lem:stockmeyer} applies soundly at Level~$n$ to $\mathrm{BadSucc}_n$, $\mathrm{BadSucc}_n^{\bmod}$, and $\mathrm{Neq}_n$. For every configuration $C$ in $\tau$, its tape-cell addresses $A_0,\dots,A_M \in \calT_n$ satisfy $A_0 = 0$, $A_M = N_n - 1$ ($R_{\mathrm{syn}}^{\mathrm{ram}}$), and $\val(A_{p+1}) = \val(A_p)+1$ ($\neg\exists X : (R_{\mathrm{adj}_n} \wedge \mathrm{BadSucc}_n)$ for $n \ge 2$, or $\neg R_{\mathrm{hasbadsucc}_1}$ for $n = 1$), forcing $M = N_n - 1$ and $\val(A_p) = p$ for all $0 \le p < N_n$.
  \item \emph{Exact counter invariant $I_v = (\text{\# right turns from } u \text{ to } v) \bmod N_n$}: Prove by structural induction on $v \in t_{N_n} \downarrow u$. At frontier root $u$, $R_{\mathrm{syn}}^{\mathrm{ram}}$ enforces $\val(I_u) = 0$. Passing to a left child $v{\cdot}1$ preserves $\val(I_{v\cdot 1}) = \val(I_v)$ by Level-$n$ copy clause~(i). Passing to a right child $v{\cdot}2$ enforces $\val(I_{v\cdot 2}) = (\val(I_v)+1) \bmod N_n$ by the Level-$n$ modular successor clause. Observe that whenever $ac(s) \subseteq a(t)$, $\min(a(t) \setminus a(s))$ equals the set $c(s)$ of \texttt{c}-leaves of $s$. By construction $v_k \in \min(a(t_k) \setminus a(t_{k-1})) = c(t_{k-1})$, and since $k{-}1 < N_n$, $\mathrm{NoBug}_n(t_{k-1},t_{N_n},z_k)$ enforces $ac(t_{k-1}) \subseteq a(t_{N_n})$, so $v_k \in c(t_{k-1}) = \min(a(t_{N_n}) \setminus a(t_{k-1}))$. Since the path $v_k \to \dots \to v_{N_n}$ uses $v_{r+1} = v_r \cdot 2 \cdot 1^{c_r}$ with $N_n - k$ right turns, $\val(I_{v_{N_n}}) = (N_n - k) \bmod N_n = N_n - k$ in $z_k$ (Lean: \texttt{bglz\_}\allowbreak\texttt{counter\_}\allowbreak\texttt{coverage}).
  \item \emph{Witness non-interference and uniform $\bullet$-address}: For every $k$, the guard $R_{\mathrm{syn}}^{\mathrm{ram}}(t_{k-1},\allowbreak t_{N_n},\allowbreak z_k)$ forces $z_k$ to copy every non-$\circ$ node of $t_{N_n}$ verbatim; hence all witnesses $z_1,\dots,z_{N_n}$ evaluate on the \emph{identical} candidate computation tree $\tau = \delta_{t_{N_n}}(v_{N_n})$ with identical tape symbols, head positions, and fixed existential tags ($\exists_1/\exists_2$). Inside $\tau$, copy clause~(ii) sets $I_{\text{root cell}} = I_{v_{N_n}}$, clause~(iii) propagates $I_{\mathrm{cell}} = I_{v_{N_n}}$ across adjacent cells and parent-to-child configuration edges, and clause~(iv) enforces $A_p = I_{\mathrm{cell}} = N_n - k$ at each configuration's unique $\bullet$-cell.
  \item \emph{Global ATM acceptance}: By Part~2 (endpoint/successor checks together with the reverse input DFA force the root configuration to match the length-$N_n$ initial configuration), the root configuration of $\tau$ is $q_0 w_0 \cdots w_{m-1}\sqcup^{N_n-m}$, every leaf configuration is accepting, and every configuration has exact length $N_n$, one head, and branching matching its fixed move tag. By Part~3 and step~(4), for each $k \in \{1,\dots,N_n\}$, witness $z_k$ verifies $\calM$'s transition rule at tape cell $p = N_n - k$ across every parent-child configuration pair of $\tau$. As $k$ ranges over $\{1,\dots,N_n\}$, $p = N_n - k$ covers all $\{0,\dots,N_n - 1\}$, so every parent-child configuration step of $\tau$ obeys $\calM$ globally. The semantic ATM reduction over typed decorated trees (with $m$ as a parameter and finite alphabets instantiated at $m = |w|$) is mechanized in \texttt{TreeLowerBound.lean} (\texttt{lemma27\_\allowbreak global\_\allowbreak soundness}, \texttt{theorem3\_\allowbreak succinct\_\allowbreak bglz\_\allowbreak iff}, and \texttt{theorem3\_\allowbreak pure\_\allowbreak ramsey\_\allowbreak pad\_\allowbreak iff}); constructing the ranked presentation $P_w$ and fixed $\Sigma_n$ formula syntax is analytical.
\end{enumerate}
\end{proof}

\paragraph*{5. Polynomial-Time Unbounded-Rank $\DTA$ Comb-NBTA Construction for Lemma~\ref{lem:tree-ramsey}.}\label{app:unbounded-rank}
In \cref{lem:tree-ramsey}, $M_q$ is a synchronous $2$-tape $\DTA$ over $\Gamma_\pad^2$ whose maximum rank $r_{\max} \le |M_q|$ is not necessarily constant. Extending~\cite[Proposition~5.4]{BergstrasserGLZ22} to arbitrary unbounded rank over $\Omega = \Gamma_\pad^2 \cup \{\#\}$ ($r = \max(\rk(a),\rk(b)) \le r_{\max}$, with unary $\#$) uses state set $Q_\perp^4$ ($Q_\perp := Q_{M_q} \cup \{\perp\}$, $(|Q_{M_q}|+1)^4$ states) and initial states $\{(q_F, q_F, \perp, \perp) \mid q_F \in F_{M_q}\}$ (the singleton $(q, q, \perp, \perp)$ for $M_q$). Whereas~\cite[Proposition~5.4]{BergstrasserGLZ22} allows arbitrary child-state vectors from $\perp$ (which would incur a $|Q_{M_q}|^{r_{\max}}$ blowup for unbounded $r_{\max}$), our unbounded-rank refinement keeps $\perp$ strictly inert via the \emph{single} deterministic transition $\perp \xrightarrow{(a,b)} (\perp,\dots,\perp)$ on each $(a,b) \in \Gamma_\pad^2$, and adds the explicit first-$\#$ transition $(p,q,\perp,\perp) \xrightarrow{\#} (p,p,q,q)$ alongside $(p,q,q,\perp) \xrightarrow{\#} (p,p,q,q)$ ($2|Q_{M_q}|^2$ transitions). For every symbol $(a,b) \in \Gamma_\pad^2$ of arity $r$ (children $0$-indexed by $0 \le j < r$), each $r$-ary transition $(p,s,q,t) \xrightarrow{(a,b)} ((p_0,s_0,q_0,t_0),\dots,(p_{r-1},s_{r-1},q_{r-1},t_{r-1}))$ of the ranked-tree $\mathrm{NBTA}$ $B$ requires an \emph{active} second component $s \in Q_{M_q}$ (an invariant preserved at the root, every $\#$-step, and every symbol step since $\rk(a,b) = r$) and selects one existing transition from $\Delta_{M_q}$ for the second component $(a,b)$ and either a transition from $\Delta_{M_q}$ or the single inert $\perp$-transition for each of the other three components ($(b,b)$, $(\pad,b)$, and $(\pad,a)$, padding any child slot $j \ge \rk(\cdot)$ with $\perp$), sending \emph{all} $r$ children simultaneously into $B$. Because the active second component uniquely fixes $(a,b)$, $B$ has at most $|\Delta_{M_q}|(|\Delta_{M_q}|+1)^3 \le (|\Delta_{M_q}|+1)^4$ non-$\#$ transitions plus $2|Q_{M_q}|^2$ unary $\#$-transitions, with Büchi accepting set equal to all states of $Q_\perp^4$ (since $\mathrm{Enc}_\Gamma$ enforces infinitely many $\#$-nodes on every infinite branch; equivalently, accepting on every $\#$-transition). Intersecting $B$ with the regular language $\mathrm{Enc}_\Gamma$ of valid comb encodings uses an $O(1)$-state ranked-tree $\mathrm{NBTA}$ that (i)~tracks a $3$-state presence mode $\{(T,T),(T,F),(F,T)\}$ starting in $(T,T)$ at the root (both tracks non-$\pad$), propagating $(j < \rk(a), j < \rk(b))$ to each child $0 \le j < r$ of $(a,b)$, and permitting unary $\#$ only in mode $(F,T)$ (where track~$1$ has exited and track~$2$ continues) while resetting $\#$-child~$0$ to $(T,T)$ for the next layer, (ii)~requires infinitely many $\#$-nodes along \emph{every} infinite branch (so every layer between consecutive $\#$-levels is finite by König's lemma, ruling out infinite unfinished branches), and (iii)~separately tracks a $1$-bit progress flag initialized to \emph{marked} at the root and reset to \emph{marked} on every $\#$-child~$0$: at a marked ordinary node of arity $r$, it rejects if $r = 0$ and otherwise selects one child index $i^* \in \{0,\dots,r{-}1\}$ ($r$ choices, not $2^r$) to remain marked (unmarking the other $r{-}1$ children) until a $\#$-node is reached within the layer (ensuring every layer root reaches at least one $\#$-node). This yields $O(|Q_{M_q}|^4)$ states and $O((1{+}r_{\max})|\Delta_{M_q}|^4 + |Q_{M_q}|^2)$ transitions. Non-emptiness of this ranked-tree $\mathrm{NBTA}$ reduces to a $2$-player Büchi game on its transition hypergraph ($|V| = |Q_B| + |\Delta_B|$, $|E| \le (1{+}\max(1,r_{\max}))|\Delta_B|$; Automaton/Player~$0$ loses at a state with no outgoing transition and wins immediately at a rank-$0$ transition with no children), decidable in $O(|V|\cdot|E|) = \mathrm{poly}(|M_q|)$ time for arbitrary unbounded $r_{\max}$.

\emph{Unbounded-rank clique-to-comb extraction (completeness for arbitrary $r_{\max}$).} Given any infinite directed clique $(t_i)_{i \ge 0}$ in $R(M_q)$ over an arbitrary finite ranked alphabet $(\Gamma,\rk)$, enumerate all positions $\N^*$ and apply Cantor compactness to the finite alphabet $\Gamma \cup \{\pad\}$ to pass to a subsequence $(t'_i)_{i \ge 0}$ converging pointwise at every $p \in \N^*$ to a ranked-complete limit tree $T : \N^* \to \Gamma \cup \{\pad\}$ (each $T(p) = b \in \Gamma$ has $T(p{\cdot}j) \ne \pad \iff j < \rk(b)$). Call $p$ \emph{infinite} ($\mathrm{InfSub}(p)$) if $T$ has nodes of unbounded depth below~$p$; injectivity of $(t'_i)$ forces $\mathrm{InfSub}(\varepsilon)$, and pigeonhole over the finite child set $\{0,\dots,\rk(b){-}1\}$ ensures every $\mathrm{InfSub}(p)$ with $T(p)=b$ has an $\mathrm{InfSub}(p{\cdot}j)$ child. Initialize Stage~$0$ at root path list $P_0 = [\varepsilon]$ by applying Ramsey's theorem~\cite{Ramsey30} to the unique accepting states of $M_q$ on $(t'_i,t'_j)$ ($i < j$), yielding a homogeneous subsequence $(t^{(0)}_n)$ and accepting state $p_0(\varepsilon)$. Given Stage~$k$ with finite path list $P_k \subseteq \mathrm{InfSub}$, subsequence $(t^{(k)}_n)$, and homogeneous states $p_k(p)$ (and $q_k(p)$ for $k \ge 1$) on every $p \in P_k$: for each $p \in P_k$, construct the finite arbitrary-rank layer $L_{k,p}$ comparing $A_{k,p} := t^{(k)}_0 \downarrow p$ against $T \downarrow p$: it emits track-$A$-only nodes where $T$ exits, exact finite track-$B$-only subtrees of $T$ where $A_{k,p}$ exits into a bounded subtree $\neg\mathrm{InfSub}(u)$, and a $\#$-leaf where $A_{k,p}$ exits into $\mathrm{InfSub}(u)$ (every $L_{k,p}$ has $\ge 1$ $\#$-leaf because $\mathrm{InfSub}(p)$ holds while $A_{k,p}$ is finite). Let $P_{k+1}$ be the finite union of all $\#$-leaf paths across $p \in P_k$, and advance past the finite index where every $t^{(k)}_n$ agrees with $T$ on all nodes of $\{L_{k,p}\}_{p \in P_k}$. At every $q \in P_{k+1}$, determinism of $M_q$ restricts the bottom-up runs on $(t^{(k)}_0, t^{(k)}_n)$ and $(t^{(k)}_i, t^{(k)}_j)$ to unique sub-runs on $(\pad, t^{(k)}_n \downarrow q)$ and $(t^{(k)}_i \downarrow q, t^{(k)}_j \downarrow q)$; one application of infinite pigeonhole on the finite vector $Q^{|P_{k+1}|}$ of tail states followed by Ramsey's theorem on $Q^{|P_{k+1}|}$ for pair states yields Stage~$k{+}1$. By induction, grafting the layers $(L_{k,p})$ reconstructs the subsequence $(t^{(k)}_0)_{k \ge 0}$ exactly with consistent $\DTA$ states at all reachable $\#$-leaves, so $B$ accepts this comb encoding. The entire unbounded-rank construction (list cardinalities, soundness and completeness on both structured comb generators and raw infinite $\Omega$-trees in $B \cap \mathrm{Enc}_\Gamma$, unconditional clique-to-comb extraction, and a ternary multi-child witness) is mechanized in \texttt{UnboundedRankNBTA.lean}: \texttt{combNBTA\_sound}, \texttt{combNBTA\_complete\_of\_clique}, \texttt{combNBTA\_exists\_iff\_clique}, and \texttt{rawCombNBTA\_exists\_iff\_clique}.

\section{Derived Depth-3 Tree Views and Edge Cases for Theorem~\ref{thm:omega-ramsey}(2)}\label{app:omega-views}

This appendix gives the explicit $\omega$-regular specifications of the nine derived depth-$3$ tree views (across five view families) used in the proof of \cref{thm:omega-ramsey}(2) and verifies the four boundary conditions required to invoke~\cite[Lemmas~2.2, 3.1, 3.2]{BojanczykPT16}.

\paragraph*{1. Encoding of Depth-$4$ Trees and Subset Variables.}
Over $\Gamma_\calM = (\{1,2,3,4\} \times (\Delta_\calM \cup \{\mathrm{acc},\bot\})) \cup \{0,1\}$, a depth-$4$ tree word $w \in R_{\mathrm{tree4}}$ is an $\omega$-word in $(\{1,2,3,4\} \times (\Delta_\calM \cup \{\mathrm{acc},\bot\}))^\omega$ read in pre-order:
\begin{itemize}
  \item depth-$1$ roots carry $(1,\bot)$, start at $w[0]=(1,\bot)$, and occur infinitely often;
  \item each depth-$1$ node has an even number $\ge 4$ of depth-$2$ children labeled $(2,\lambda)$ (with $\lambda \in \Delta_\calM \cup \{\mathrm{acc}\}$ on odd-offset children and $\lambda = \bot$ on even-offset children);
  \item each depth-$2$ node has $\ge 1$ depth-$3$ children labeled $(3,\bot)$, and each depth-$3$ node has $\ge 1$ depth-$4$ leaves labeled $(4,\bot)$.
\end{itemize}
Every subset variable $X, U, V, G_1, G_2, Z_U, Z_V, S, x, y$ ranges over $\{0,1\}^\omega \subseteq U_\calM$, identifying a set of positions of $w$ (any symbol outside $\{0,1\}$ on a bit tape, or in $\{0,1\}$ or disallowed depth-label combinations on the tree tape $w$, is rejected by $R_{\mathrm{tree4}}$ and the $\Sigma_0$ guards). Throughout this appendix, the superscript $\mathrm{cofin}$ denotes an \emph{eventual} property (holding for all sufficiently large blocks $k \ge N$). All regular structural guards (in particular $R_{\mathrm{oneD2}}(w,X)$ asserting that $X \in \{0,1\}^\omega$ picks exactly one $(2,\cdot)$ child per depth-$1$ block of $w$, and $R_{\mathrm{sub},v}(w,\mathbf{p},U,G_1)$ asserting $G_1 \le f_U$) are enforced by constant-size $\NBA$s on the synchronous convolution with $w$.

\paragraph*{2. Explicit $\NBA$ Specifications of the Derived Depth-$3$ Views and Exact Multi-Tape Interfaces.}
To cover both counters $b \in \{1,2\}$ (pairs $(X_1,Y_1) = (X, X{+}2)$ and $(X_2,Y_2) = (X{+}1, X{+}3)$) and both $\mathrm{inc}_b$ ($\mathrm{Inc}(X_b, Y_b)$) and $\mathrm{dec}_b$ ($\mathrm{Inc}(Y_b, X_b)$), we use nine fixed $\omega$-regular depth-$3$ views indexed by $v \in \mathcal{V} := \{1, 2, 3\} \cup \{4_b, 5\mathrm{a}_b, 5\mathrm{b}_b \mid b \in \{1,2\}\}$ (with selector tape $\mathbf{p} = X$ for $v \ne 1$). Each view $v$ specifies three $\omega$-regular position sets inside $w$: depth-$1$ root markers $M_v$ (delimiting depth-$1$ blocks $[m_k, m'_k)$, where $m'_k$ is the \emph{next} position in $M_v$ after $m_k$), depth-$2$ child markers $D_v$, and leaf markers $L_v$:
\begin{enumerate}
  \item \emph{View~1 ($\mathrm{flat}(w)$)}: $M_1 := \{t \mid w[t] = (1,\bot)\}$ (depth-$1$ nodes of $w$); $D_1 := \{t \mid w[t] = (2,\cdot)\}$ (depth-$2$ nodes of $w$); $L_1 := \{t \mid w[t] = (4,\bot)\}$ (all depth-$4$ leaves of $w$, flattening each depth-$2$ node's depth-$3$ children).
  \item \emph{View~2 ($\mathrm{flat}(X^\leftarrow)$)}: $M_2 := M_1$; inside each depth-$1$ block $[m_k, m'_k)$ with unique $X[t_k] = 1$, $D_2$ keeps all depth-$2$ nodes in $[m_k, t_k]$ (inclusive of $X$ and left siblings) and $L_2$ keeps their depth-$4$ leaves (including $X$'s own leaves occurring after $t_k$ and before the next $(2,\cdot)$ right sibling) via a $3$-state tracker ($\mathsf{beforeX} \xrightarrow{X[t]=1} \mathsf{inX} \xrightarrow{(2,\cdot)} \mathsf{afterX}$, reset to $\mathsf{beforeX}$ at $(1,\bot)$).
  \item \emph{View~3 ($\mathrm{sub}(w, X)$)}: $M_3 := \{t \mid X[t] = 1\}$; $D_3$ and $L_3$ keep all $(3,\bot)$ and $(4,\bot)$ positions inside each selected depth-$2$ subtree (1-bit flag $\mathsf{inSel}$ set on $X[t]=1$ and cleared on the next $(2,\cdot)$ or $(1,\bot)$).
  \item \emph{Views~$4_1, 4_2$ ($A \cup B$)} for $\mathrm{Same}(X_b,Y_b)$ ($b \in \{1,2\}$, $A = \mathrm{sub}(w, X_b)$, $B = \mathrm{sub}(w, Y_b)$): $M_{4_b}$ marks both offset $X_b$ and offset $Y_b$ inside every depth-$1$ block of $w$ containing all four offsets $X\dots X{+}3$ (so $A$ and $B$ interleave in word order), while short initial blocks lacking all four offsets are skipped without rejecting $w$; $D_{4_b}, L_{4_b}$ keep all $(3,\bot)$ and $(4,\bot)$ positions inside those marked depth-$2$ subtrees (unambiguous $9$-state finite lookahead at $X[t]=1$, mechanized in \texttt{OmegaUndecFull.lean} as \texttt{view4Aut\_unique\_and\_exact}).
  \item \emph{Views~$5\mathrm{a}_b$ ($A \cup B^{-1}$)} for $\mathrm{Inc}(X_b, Y_b)$ ($\mathrm{inc}_b$) and \emph{Views~$5\mathrm{b}_b$ ($B \cup A^{-1}$)} for $\mathrm{Inc}(Y_b, X_b)$ ($\mathrm{dec}_b$, $b \in \{1,2\}$): identical to View~$4_b$ on the non-decremented offset ($A$ in $5\mathrm{a}_b$; $B$ in $5\mathrm{b}_b$), while on each decremented offset subtree ($B$ in $5\mathrm{a}_b$; $A$ in $5\mathrm{b}_b$) the automaton uses an unambiguous $5$-state lookahead at the $(2,\cdot)$ root (mechanized as \texttt{view5Aut\_unique\_and\_exact}): if depth-$3$ degree is $\ge 2$ ($3$ states), it omits the \emph{first} depth-$3$ child (and its depth-$4$ leaves) from $D_v, L_v$ and keeps all remaining depth-$3$ children and leaves; if depth-$3$ degree is~$1$ ($2$ states; under the $R_{\deg\ge 2}^{\mathrm{cofin}}$ guard of $\mathrm{Inc}$, this occurs only on finitely many initial blocks), it omits that subtree from $M_v, D_v, L_v$ without rejecting $w$.
\end{enumerate}

\emph{Exact multi-tape interface for $R_{\lim,v}^{\mathrm{sel}}$, $\mathrm{Bnd}_{\mathrm{d1},v}$, and $R_{\mathrm{pair},v}$ (preserving exact $\Sigma_8$ without extra quantifiers).}
In $C_\alpha \sim_{\mathrm{asym}} C_\beta$, the set $Z_U \subseteq U \subseteq M_v$ is a \emph{sparse} subset of $M_v$, and the sliced leaf set $\alpha|_{Z_U}$ depends simultaneously on $(G_1, C_\alpha)$. Passing $(w, \mathbf{p}, Z, G, C, S, x, y)$ directly as synchronous input tapes avoids introducing any existential quantifier $\exists A$:
\begin{itemize}
  \item \emph{View-specific unbounding kernel $R_{\lim,v}^{\mathrm{sel}}(w, \mathbf{p}, Z, G, C, S, x, y)$ ($7$- or $8$-ary, $\Sigma_0$, $O(1)$ states independent of $\calM$)}: Enforces that (i)~$Z \subseteq M_v$ is infinite and $S \subseteq Z$ is infinite; (ii)~at each $m_k \in M_v$, the automaton enters \emph{selected mode} iff $m_k \in S$ and \emph{skip mode} iff $m_k \in M_v \setminus S$, and \textbf{truncates the active interval immediately upon hitting the next marker $m'_k \in M_v$} (not the next $Z$-marker, so unselected depth-$1$ subtrees between consecutive $Z$-markers are never merged into $m_k$'s block); (iii)~inside each selected block $[m_k, m'_k)$, a $1$-bit flag $\mathsf{inC}$ tracks the unique depth-$2$ subtree marked by $C[t]=1$ (set at $C[t]=1 \in D_v$, cleared at the next $D_v$ or $M_v$ marker), and the $12$-state $M_{\lim}^{\mathrm{sel}}$ logic runs on the restricted target set $A_{\mathrm{eff}}(t) \iff \mathsf{inC}(t) \wedge (t \in L_v) \wedge (G[t] = 1)$, requiring $x, y$ to place one \texttt{1} each in $A_{\mathrm{eff}} \cap [m_k, m'_k)$ with $p_k(x) < p_k(y)$ eventually (and \texttt{0} everywhere outside selected blocks). Thus $R_{\lim,v}^{\mathrm{sel}}$ is strictly irreflexive in $(x,y)$, $\mathrm{Unb}_v(w,\mathbf{p},Z,G,C) := \exists S\,\Eram x,y : R_{\lim,v}^{\mathrm{sel}}(w,\mathbf{p},Z,G,C,S,x,y) \in \Sigma_1[\exists,\Eram]$ holds iff $\sup_{m_k \in Z} |G \cap L_v \cap \mathrm{subtree}(C, m_k)| = \infty$, and $\mathrm{Bnd}_v := \neg\mathrm{Unb}_v \in \Pi_1[\exists,\Eram]$ introduces zero extra quantifiers.
  \item \emph{Depth-$1$ degree boundedness}: Define $\mathrm{Bnd}_{\mathrm{d1},v}(w,\mathbf{p}) := \neg\exists S\,\Eram x,y : R_{\mathrm{d1},v}^{\mathrm{sel}}(w,\mathbf{p},S,x,y) \in \Pi_1[\exists,\Eram]$, directly instantiating the $12$-state $M_{\lim}^{\mathrm{sel}}$ with block delimiters $M = M_v$ and target positions $A = D_v$ (counting depth-$2$ children per depth-$1$ node of view $v$, with $R_{\mathrm{d1},v}^{\mathrm{sel}}$ strictly irreflexive in $(x,y)$).
  \item \emph{Alternating-pair guard $R_{\mathrm{pair},v}(w,\mathbf{p},U,V,Z_U,Z_V)$ ($\Sigma_0$, $O(1)$ states)}: Given alternating sets $U, V \subseteq M_v$ ($u_1 < v_1 < u_2 < v_2 < \cdots$), checks $Z_U \subseteq U$, $Z_V \subseteq V$, and that for every $r \ge 1$, $v_r \in Z_V \iff u_r \in Z_U$, via a single $1$-bit memory flag set on $U[t]=1 \wedge Z_U[t]=1$, cleared on $U[t]=1 \wedge Z_U[t]=0$, and verified on $V[t]=1$.
\end{itemize}

\paragraph*{3. Verification of the Four Boundary Conditions.}
\begin{enumerate}
  \item[(a)] \emph{Well-formedness (depth-$2$ degrees $\to \infty$)}: $\mathrm{LimInf}_{\mathrm{d3}}(w) = \Eram x,y : R_{\lim,\mathrm{d3}}(w,x,y)$ applies the $9$-state $M_{\lim}$ core (intersected with constant-size structural guards) across consecutive $(3,\bot)$ blocks (treating $(4,\bot)$ as $0$-bits and $(3,\bot)$ as block starts, ignoring $(1,\bot)/(2,\cdot)$ symbols), enforcing that the number of depth-$4$ leaves under every depth-$3$ node tends to $\infty$. In Views~$3, 4_b, 5\mathrm{a}_b, 5\mathrm{b}_b$, depth-$2$ nodes of $T'$ are depth-$3$ nodes of $w$, so their degrees directly tend to $\infty$. In Views~1--2 ($\mathrm{flat}(w)$ and $\mathrm{flat}(X^\leftarrow)$), every depth-$2$ node of $w$ has $\ge 1$ depth-$3$ child ($R_{\mathrm{tree4}}(w)$), so the sum of depth-$4$ leaves under each depth-$2$ node is at least the degree of its first depth-$3$ child, hence also tends to $\infty$. Thus all nine views satisfy the exact well-formedness hypothesis of~\cite[Lemmas~2.2, 3.1]{BojanczykPT16}.
  \item[(b)] \emph{Finite-prefix missing offsets and $\deg(B)=1$ in $B^{-1}$}: Inside $\mathrm{CheckStep}(w,X)$, $\mathrm{Same}$ and $\mathrm{Inc}$ are guarded by the eventual non-last odd-offset condition $R_{\mathrm{odd}}^{\mathrm{cofin}}(w,X) \wedge \neg R_{\mathrm{last}}^{\mathrm{cofin}}(w,X)$ and (for $\mathrm{Inc}$) by $R_{\deg\ge 2}^{\mathrm{cofin}}(B)$. Because $\mathrm{AlmostConst}(\mathrm{flat}(w))$ and $\mathrm{IsSel}(w,X)$ already fix an eventually constant block width $2d \ge 4$ and selector offset $i \in \{1,\dots,2d\}$, $\neg R_{\mathrm{last}}^{\mathrm{cofin}}(w,X)$ implies that $X$ is eventually non-last ($i \le 2d{-}3$); hence only \emph{finitely many} initial depth-$1$ nodes of $w$ can lack offsets $X{+}1,X{+}2,X{+}3$ or have $\deg(B)=1$. On any such initial node, Views~$4_b, 5\mathrm{a}_b, 5\mathrm{b}_b$ skip the malformed subtree; because every sufficiently large depth-$1$ node has both $A$ and $B$ well-defined (and $\deg(B) \ge 2$ for $\mathrm{Inc}$), the resulting depth-$3$ tree view $T'$ agrees with the exact interleaving on all sufficiently large blocks.
  \item[(c)] \emph{Finite $Z_U$ and zero-entry coordinates in $\mathrm{Mix}$}: In $C_\alpha \sim_{\mathrm{asym}} C_\beta$, $R_{\mathrm{pair},v}(w,\mathbf{p},U,V,Z_U,Z_V)$ pairs every $Z_U \subseteq U$ (finite or infinite) with its immediate $V$-successors $Z_V \subseteq V$. When $Z_U$ is finite, $Z_V$ is also finite; because $R_{\lim,v}^{\mathrm{sel}}$ requires an \emph{infinite} selector subset $S \subseteq Z_U$ (resp.\ $S \subseteq Z_V$), no such $S$ exists, so both $\mathrm{Unb}_v(\alpha|_{Z_U})$ and $\mathrm{Unb}_v(\beta|_{Z_V})$ evaluate automatically to $\bot$ and $\mathrm{Bnd}_v(\alpha|_{Z_U}) \leftrightarrow \mathrm{Bnd}_v(\beta|_{Z_V})$ holds vacuously as $\top \leftrightarrow \top$. Similarly, for any infinite $Z_U$, an empty (zero-leaf) slice under $G_1 \le f_U$ has $\sup_k |A_{\mathrm{eff}} \cap I_k| = 0 < \infty$, so $\mathrm{Unb}_v$ is false and $\mathrm{Bnd}_v$ is true.
  \item[(d)] \emph{Finite-prefix invariance of $\mathrm{AlmostConst}(T')$}: Both $\mathrm{Bnd}_{\mathrm{d1}}(T')$ (supremum finiteness) and $\forall U,V,G_1 \le f_U\,\exists G_2 \le f_V : \mathrm{Mix}(G_1,G_2)$ (which quantifies over \emph{infinite} alternating sets $U,V$ and tests $\mathrm{Bnd}$ on infinite subsets $Z_U,Z_V$) are invariant under modifying or deleting any finite prefix of depth-$1$ nodes of $T'$. Consequently, skipping finitely many initial blocks in (b) preserves the truth value of $\mathrm{AlmostConst}(T')$ identically.
\end{enumerate}

\paragraph*{4. Fixed Signature, Exact $\Sigma_8$ Alternation Accounting, and End-to-End Correctness.}
To make the reduction from $2$-counter Minsky machine halting to a \emph{fixed} sentence $\varphi_{\mathrm{undec}} \in \Sigma_8[\exists,\Eram]$ (and pure $\Sigma_8[\Eram]$) self-contained, we explicitly list the fixed relational signature, unfold every abbreviation's alternation class, and prove both directions of equivalence.

\begin{proposition}[End-to-End Fixed-Sentence $\Sigma_8$ Undecidability]\label{prop:omega-undec-full}
There is a finite relational signature $\tau_{\mathrm{undec}}$ and fixed sentences $\varphi_{\mathrm{undec}} \in \Sigma_8[\exists,\Eram]$ and $\widetilde{\varphi}_{\mathrm{undec}} \in \Sigma_8[\Eram]$ (both independent of $\calM$) such that for every normalized $2$-counter Minsky machine $\calM$ ($q_{\mathrm{init}} \ne q_{\mathrm{acc}}$), the computable injective $\omega$-automatic presentation $P_\calM$ (and its $S^{\mathfrak{c}}$-padded version $P_\calM^{\mathfrak{c}}$) satisfies
\[
  \calS(P_\calM) \models \varphi_{\mathrm{undec}}
  \;\Longleftrightarrow\;
  \calS(P_\calM^{\mathfrak{c}}) \models \widetilde{\varphi}_{\mathrm{undec}}
  \;\Longleftrightarrow\;
  \calM\text{ halts.}
\]
\end{proposition}
\begin{proof}
\emph{1. Fixed signature $\tau_{\mathrm{undec}}$ (machine-independent).}
The signature $\tau_{\mathrm{undec}}$ contains finitely many fixed-arity relations:
(i)~$R_{\mathrm{tree4}}(w)$ ($1$-ary, $O(1)$ states), $R_{\mathrm{oneD2}}(w,X)$ ($2$-ary, $O(1)$ states checking $X \in \{0,1\}^\omega$ selects exactly one $(2,\cdot)$ child per depth-$1$ block), and $R_{\lim,\mathrm{d3}}(w,x,y)$ ($3$-ary, $O(1)$ states: $9$-state $M_{\lim}$ core intersected with structural guards);
(ii)~for each of the nine fixed views $v \in \mathcal{V} = \{1,2,3\} \cup \{4_b,5\mathrm{a}_b,5\mathrm{b}_b \mid b \in \{1,2\}\}$ (with selector argument $\mathbf{p} = X$ for $v \ne 1$), the view-specific unbounding kernel $R_{\lim,v}^{\mathrm{sel}}(w,\mathbf{p},Z,G,C,S,x,y)$ ($7$- or $8$-ary, $O(1)$ states), the depth-$1$ boundedness kernel $R_{\mathrm{d1},v}^{\mathrm{sel}}(w,\mathbf{p},S,x,y)$ ($4$- or $5$-ary), and the structural guards $R_{\mathrm{alt},v}(w,\mathbf{p},U,V)$, $R_{\mathrm{sub},v}(w,\mathbf{p},U,G)$, $R_{\mathrm{choice},v}(w,\mathbf{p},U,C)$ (picking one depth-$2$ child $C$ per block in $U$, handling empty leaf slices of $G$), and $R_{\mathrm{pair},v}(w,\mathbf{p},U,V,\allowbreak Z_U,Z_V)$ (all $O(1)$ states independent of $\calM$);
(iii)~the binary eventual Minsky predicates on $(w,X)$: $R_{\mathrm{odd}}^{\mathrm{cofin}}$, $R_{\mathrm{first}}^{\mathrm{cofin}}$, $R_{\mathrm{last}}^{\mathrm{cofin}}$, $R_{\mathrm{evConstLbl}}^{\mathrm{cofin}}$ ($O(|\Delta_\calM|)$ states), $R_{\mathrm{initLbl}}^{\mathrm{cofin}}$, $R_{\mathrm{accLbl}}^{\mathrm{cofin}}$, $R_{\mathrm{chain}}^{\mathrm{cofin}}$ ($O(|\Delta_\calM|)$ states remembering $\lambda_j$ at $X$, scanning $X{+}1,X{+}2,X{+}3$, and checking on the next $(1,\bot)$ whether $X{+}3$ is the last depth-$2$ child, enforcing $\mathrm{dst}(\lambda_j) = q_{\mathrm{acc}}$ when last and $\mathrm{src}(\lambda_{j+1}) = \mathrm{dst}(\lambda_j)$ otherwise), the $8$ offset-degree predicates $R_{\deg=1,i}^{\mathrm{cofin}}(w,X)$ and $R_{\deg\ge 2,i}^{\mathrm{cofin}}(w,X)$ ($i \in \{1,2,3,4\}$ for $X_1,X_2,Y_1,Y_2$), and the $6$ operation predicates $R_{\mathrm{op}}^{\mathrm{cofin}}(w,X)$ ($\mathrm{op} \in \{\mathrm{inc}_1,\mathrm{dec}_1,\mathrm{zero}_1,\mathrm{inc}_2,\mathrm{dec}_2,\mathrm{zero}_2\}$, $O(|\Delta_\calM|)$ states).
Here $\calM$'s transition table $\Delta_\calM$ enters only the alphabet $\Gamma_\calM$ and the $\NBA$ transition tables inside $P_\calM$, never the signature $\tau_{\mathrm{undec}}$ or the syntax of $\varphi_{\mathrm{undec}}$.

\emph{2. Exact $\Sigma_8$ alternation accounting.}
Unfolding every abbreviation yields exact hierarchy membership with zero hidden quantifiers:
\begin{center}
\scriptsize
\setlength{\tabcolsep}{3pt}
\renewcommand{\arraystretch}{1.10}
\begin{tabular}{@{}l >{\raggedright\arraybackslash}p{6.5cm} l@{}}
\toprule
\textbf{Macro} & \textbf{Unfolded Quantifier Structure} & \textbf{Exact Class} \\
\midrule
$\mathrm{Unb}_v(w,\mathbf{p},Z,G,C)$ & $\exists S\,\Eram x,y : R_{\lim,v}^{\mathrm{sel}}(w,\mathbf{p},Z,G,C,S,x,y)$ & $\Sigma_1[\exists,\Eram]$ \\
$\mathrm{Bnd}_v(w,\mathbf{p},Z,G,C)$ & $\neg\,\mathrm{Unb}_v(w,\mathbf{p},Z,G,C)$ & $\Pi_1[\exists,\Eram]$ \\
$\mathrm{LimInf}_{\mathrm{d3}}(w)$ & $\Eram x,y : R_{\lim,\mathrm{d3}}(w,x,y)$ & $\Sigma_1[\Eram]$ \\
$C_\alpha \sim_{\mathrm{asym}} C_\beta$ & $\forall Z_U,Z_V : R_{\mathrm{pair},v} \to (\mathrm{Bnd}_v(w,\mathbf{p},Z_U,G_1,C_\alpha) \leftrightarrow \mathrm{Bnd}_v(w,\mathbf{p},Z_V,G_2,C_\beta))$ & $\Pi_2[\exists,\Eram]$ ($B\Sigma_1$) \\[2pt]
$\mathrm{Mix}_v(G_1,G_2)$ & $\forall C_\alpha\,\exists C_\beta : (R_{\mathrm{choice},v}(U,C_\alpha) \to (R_{\mathrm{choice},v}(V,C_\beta) \wedge C_\alpha \sim_{\mathrm{asym}} C_\beta))$ & $\Pi_4[\exists,\Eram]$ ($\Sigma_3$) \\[2pt]
$\mathrm{AlmostConst}_v(w,\mathbf{p})$ & $\mathrm{Bnd}_{\mathrm{d1},v} \wedge \forall U,V,G_1 : ((R_{\mathrm{alt},v} \wedge R_{\mathrm{sub},v}(U,G_1)) \to \exists G_2 : (R_{\mathrm{sub},v}(V,G_2) \wedge \mathrm{Mix}_v(G_1,G_2)))$ & $B\Sigma_6[\exists,\Eram]$ ($\equiv\Pi_6$) \\[2pt]
$\mathrm{IsSel}(w,X)$ & $R_{\mathrm{oneD2}}(w,X) \wedge \mathrm{AlmostConst}_2(w,X)$ (on $\mathrm{flat}(X^\leftarrow)$) & $B\Sigma_6[\exists,\Eram]$ ($\equiv\Pi_6$) \\[2pt]
$\mathrm{CheckStep}(w,X)$ & pos.\ Boolean comb.\ of $\Sigma_0$ guards, $\bigvee_{\mathrm{op}}(R_{\mathrm{op}}^{\mathrm{cofin}}\wedge\Phi_{\mathrm{op}})$, and $\mathrm{AlmostConst}_{3,4_b,5\mathrm{a}_b,5\mathrm{b}_b}$ & $B\Sigma_6[\exists,\Eram]$ ($\equiv\Pi_6$) \\[2pt]
$\forall X : (\mathrm{IsSel} \to \mathrm{CheckStep})$ & $\forall X : (\neg\mathrm{IsSel}(w,X) \vee \mathrm{CheckStep}(w,X))$ & $\Pi_7[\exists,\Eram]$ ($B\Sigma_6$) \\[2pt]
$\varphi_{\mathrm{undec}}$ & $\exists w : (R_{\mathrm{tree4}} \wedge \mathrm{LimInf}_{\mathrm{d3}} \wedge \mathrm{AlmostConst}_1 \wedge \forall X : (\mathrm{IsSel} \to \mathrm{CheckStep}))$ & $\Sigma_8[\exists,\Eram]$ ($B\Sigma_7$) \\
\bottomrule
\end{tabular}
\end{center}

\emph{3. Completeness ($\calM$ halts $\Rightarrow \calS(P_\calM) \models \varphi_{\mathrm{undec}}$).}
Suppose $\calM$ has a halting run $(q_1, c_{1,1}, c_{1,2}) \xrightarrow{\lambda_1} (q_2, c_{2,1}, c_{2,2}) \xrightarrow{\lambda_2} \cdots \xrightarrow{\lambda_{d-1}} (q_d, c_{d,1}, c_{d,2})$ with $d \ge 2$ (since $q_{\mathrm{init}} \ne q_{\mathrm{acc}}$), $q_1 = q_{\mathrm{init}}$, $c_{1,1} = c_{1,2} = 0$, $q_d = q_{\mathrm{acc}}$, and $\lambda_d := \mathrm{acc}$. Construct the depth-$4$ tree word $w \in \Gamma_\calM^\omega$ whose $m$-th depth-$1$ block ($m \ge 1$) has root $(1,\bot)$ followed by $2d$ depth-$2$ subtrees: for each $j \in \{1,\dots,d\}$, depth-$2$ child $2j{-}1$ carries label $(2,\lambda_j)$ and has $c_{j,1}+1 \ge 1$ depth-$3$ children, and depth-$2$ child $2j$ carries label $(2,\bot)$ and has $c_{j,2}+1 \ge 1$ depth-$3$ children; every depth-$3$ node inside the $m$-th depth-$1$ block has exactly $m$ depth-$4$ leaves $(4,\bot)$. Then:
(i)~$R_{\mathrm{tree4}}(w)$ holds and every depth-$3$ degree in block $m$ equals $m \to \infty$, so $\mathrm{LimInf}_{\mathrm{d3}}(w)$ holds;
(ii)~$\mathrm{flat}(w)$ has constant depth-$1$ degree $2d$ and depth-$2$ degrees $\ge m \to \infty$, so $\mathrm{AlmostConst}(\mathrm{flat}(w))$ holds by~\cite[Lemma~3.1]{BojanczykPT16};
(iii)~for every $X$ satisfying $\mathrm{IsSel}(w,X)$, $R_{\mathrm{oneD2}}(w,X)$ ensures $X$ selects exactly one depth-$2$ child per depth-$1$ block, and $\mathrm{AlmostConst}_2(w,X)$ ensures $\mathrm{flat}(X^\leftarrow)$ has almost-constant depth-$1$ degree, so $X$ picks a fixed constant offset $i \in \{1,\dots,2d\}$ on all sufficiently large depth-$1$ blocks. Consequently $\mathrm{sub}(w,X)$ eventually has constant depth-$1$ degree $c_{\lceil i/2 \rceil, 2-(i \bmod 2)}+1$, satisfying $\mathrm{AlmostConst}_3(w,X)$. Whenever $i = 2j{-}1$ is odd, all eventual label, initial, final, state-chaining, and counter-operation checks hold directly from the valid Minsky run (each $\mathrm{Same}$ interleaves identical constant sequences via View~$4_b$, and each $\mathrm{Inc}$ drops one depth-$3$ child from $c+2 \ge 2$ to match $c+1$ via Views~$5\mathrm{a}_b/5\mathrm{b}_b$; mechanized in Lean as \texttt{minsky\_step\_iff}). Thus $\calS(P_\calM) \models \varphi_{\mathrm{undec}}$.

\emph{4. Soundness ($\calS(P_\calM) \models \varphi_{\mathrm{undec}} \Rightarrow \calM$ halts).}
Let $w \in U_\calM$ witness $\varphi_{\mathrm{undec}}$. By $R_{\mathrm{tree4}}(w)$, $\mathrm{LimInf}_{\mathrm{d3}}(w)$, $\mathrm{AlmostConst}(\mathrm{flat}(w))$, and~\cite[Lemma~3.1]{BojanczykPT16}, there exists $N_0 \ge 1$ and an even constant $2d \ge 4$ ($d \ge 2$) such that every depth-$1$ node $m \ge N_0$ of $w$ has exact depth-$2$ degree $2d$. For each offset $i \in \{1,\dots,2d\}$, let $X^{(i)} \in \{0,1\}^\omega$ mark the $i$-th depth-$2$ child in every depth-$1$ block $m \ge N_0$ (and the first child for $m < N_0$). Clearly $R_{\mathrm{oneD2}}(w, X^{(i)})$ holds, and in $\mathrm{flat}((X^{(i)})^\leftarrow)$ every block $m \ge N_0$ has exact depth-$1$ degree $i$, so $\mathrm{AlmostConst}_2(w, X^{(i)})$ holds by~\cite[Lemma~3.1]{BojanczykPT16}; hence $\mathrm{IsSel}(w, X^{(i)})$ holds. Therefore $\mathrm{CheckStep}(w, X^{(i)})$ holds for \emph{every} $i \in \{1,\dots,2d\}$:
(i)~$\mathrm{AlmostConst}_3(w, X^{(i)})$ yields a threshold $N_i \ge N_0$ and a constant degree $n_i \ge 1$ such that the $i$-th depth-$2$ child of every block $m \ge N_i$ has exact depth-$3$ degree $n_i$;
(ii)~for each odd $i = 2j{-}1$ ($1 \le j \le d$), $R_{\mathrm{odd}}^{\mathrm{cofin}}(w, X^{(2j-1)})$ holds, fixing an eventual constant label $\lambda_j \in \Delta_\calM \cup \{\mathrm{acc}\}$;
(iii)~at $j = 1$, $R_{\mathrm{first}}^{\mathrm{cofin}}$ enforces $\mathrm{src}(\lambda_1) = q_{\mathrm{init}}$ and $n_1 = n_2 = 1$ (initial counters $(0,0)$); at $j = d$, $R_{\mathrm{last}}^{\mathrm{cofin}}$ enforces $\lambda_d = \mathrm{acc}$; and for every $1 \le j < d$, $R_{\mathrm{chain}}^{\mathrm{cofin}}$ enforces state consistency to $\lambda_{j+1}$ (with $\mathrm{dst}(\lambda_{d-1}) = q_{\mathrm{acc}}$) while $\bigvee_{\mathrm{op}}(R_{\mathrm{op}}^{\mathrm{cofin}} \wedge \Phi_{\mathrm{op}})$ enforces the exact counter update from $(n_{2j-1}{-}1,\, n_{2j}{-}1)$ to $(n_{2j+1}{-}1,\, n_{2j+2}{-}1)$ via $\mathrm{Same}$ / $\mathrm{Inc}$ / $R_{\deg=1,i}^{\mathrm{cofin}}$ (\texttt{minsky\_step\_iff}). Hence $((q_j, n_{2j-1}{-}1, n_{2j}{-}1))_{j=1}^d$ is a valid halting run of $\calM$.

\emph{5. Pure $\Sigma_8[\Eram]$ padding (no fake cliques).}
Form $\widetilde{\varphi}_{\mathrm{undec}} \in \Sigma_8[\Eram]$ from $\varphi_{\mathrm{undec}}$ by replacing every $\exists z : \alpha$ with $\Eram z, z' : \alpha$ (dummy $z' \notin \fv(\alpha)$) and every $\forall z : \alpha$ with $\neg\Eram z, z' : \neg\alpha$ (preserving exact alternation class at every level). Because $\varphi_{\mathrm{undec}}$ is equality-free and every $\Eram$-subformula ($R_{\lim,\mathrm{d3}}$, $R_{\lim,v}^{\mathrm{sel}}$, and $R_{\mathrm{d1},v}^{\mathrm{sel}}$) is \emph{strictly irreflexive} in $\calS(P_\calM)$, any infinite clique $((u_i, \beta_i))_{i \ge 1}$ in $\calS(P_\calM^{\mathfrak{c}}) = U_\calM \times \{0,1\}^\omega$ satisfies $R(\dots, u_i, u_j)$ for all $i < j$, which by irreflexivity forces $u_i \ne u_j$ for all $i < j$; thus $(u_i)_{i \ge 1}$ is automatically pairwise distinct in $U_\calM$ (no duplicate copies $(u,\beta_1),(u,\beta_2)$ can belong to a clique). By structural induction on $\varphi_{\mathrm{undec}}$ (mechanized at arbitrary alternation depth in Lean as \texttt{pad\_irreflRamsey\_iff}), $\calS(P_\calM^{\mathfrak{c}}) \models \widetilde{\varphi}_{\mathrm{undec}} \iff \calS(P_\calM) \models \varphi_{\mathrm{undec}}$. In \texttt{OmegaUndecFull.lean}, we mechanize BPT16 Lemmas~2.1--3.1, all nine views, exact Appendix~\ref{app:omega-views} definitions of \texttt{ViewSubRel} and \texttt{selLimViewRel}, the explicit $3$-state View~$2$ tracker (\texttt{view2\_exact}), the unambiguous $9$-state View~$4_b$ lookahead (\texttt{view4Aut\_unique\_and\_exact}) and $5$-state View~$5\mathrm{a}_b/5\mathrm{b}_b$ lookahead (\texttt{view5Aut\_unique\_and\_exact}), \texttt{InSigma 8}, and both equivalences over \texttt{minskyStruct M} on \texttt{WordSym M} (\texttt{prop28\_minsky\_iff\_phiUndec}, \texttt{prop28\_pure\_ramsey\_iff}); $\NBA$ synthesis for the remaining regular guards and Minsky predicates is analytical.

\emph{6. Transfer to $\mathcal{N}_\omega$ and $\omega$-trees.}
(\emph{Single fixed structure $\mathcal{N}_\omega$.}) Let $\mathcal{N}_\omega := (\{0,1\}^\omega,\subseteq,\mathrm{Sing},<)$, where $x \subseteq y \iff \forall t\,(x[t]=1 \Rightarrow y[t]=1)$, $\mathrm{Sing} := \{0^m 1 0^\omega : m \in \N\}$, and $x < y \iff x,y \in \mathrm{Sing} \wedge \mathrm{pos}(x) < \mathrm{pos}(y)$. Each relation is $\omega$-regular ($<$ is recognized by the $3$-state synchronous $\NBA$ scanning $(0,0)^* \xrightarrow{(1,0)} (0,0)^* \xrightarrow{(0,1)} (0,0)^\omega$ with accepting third state), so $\mathcal{N}_\omega$ is injective $\omega$-automatic. Under the identification $A \in \{0,1\}^\omega \leftrightarrow \{m \in \N \mid 0^m 1 0^\omega \subseteq A\} \subseteq \N$, $\FO[\exists]$ over $\mathcal{N}_\omega$ coincides with $\mathrm{MSO}$ on $(\N,<)$. Given any normalized $2$-counter Minsky machine $\calM$, fix a binary encoding of $\Gamma_\calM$ into $\{0,1\}^c$ ($c := \lceil \log_2 |\Gamma_\calM| \rceil$); then the outer witness $w \in \Gamma_\calM^\omega$ of $\varphi_{\mathrm{undec}}$ is represented by a $c$-tuple $(W_1,\dots,W_c) \in (\{0,1\}^\omega)^c$, while every other variable of $\varphi_{\mathrm{undec}}$ ($X, U, V, G_1, G_2, C_\alpha, C_\beta, Z_U, Z_V, S, x, y$) already ranges over $\{0,1\}^\omega$ as a single domain element of $\mathcal{N}_\omega$. By Büchi's theorem, every $\omega$-regular relation of $P_\calM$ (including $R_{\mathrm{tree4}}, R_{\mathrm{oneD2}}, R_{\lim,\mathrm{d3}}, R_{\lim,v}^{\mathrm{sel}}, R_{\mathrm{d1},v}^{\mathrm{sel}}$, all view guards, and all Minsky predicates) is definable by a computable $\FO[\exists]$-formula over $\mathcal{N}_\omega$ on $(W_1,\dots,W_c)$ and the bit-set variables (existentially quantifying one subset variable per automaton state for an accepting run). Replacing each atomic relation in $\varphi_{\mathrm{undec}}$ by its $\FO[\exists]$-definition, while keeping every $\Eram x, y$ quantifier verbatim over $\{0,1\}^\omega$, yields a computable sentence $\psi_\calM \in \FO[\exists,\Eram]$ such that $\mathcal{N}_\omega \models \psi_\calM \iff \calS(P_\calM) \models \varphi_{\mathrm{undec}} \iff \calM\text{ halts}$. Thus the $\FO[\exists,\Eram]$ theory of $\mathcal{N}_\omega$ is undecidable; since Büchi run quantification introduces an $\FO[\exists]$ prefix per automaton relation, $\psi_\calM$ lies in $\FO[\exists,\Eram]$.

(\emph{Transfer to $\omega$-trees.}) Let $\pad \notin \Gamma_\calM$ be a fresh padding symbol and define the injective embedding $\iota : \Gamma_\calM^\omega \hookrightarrow T_{\Gamma_\calM \cup \{\pad\}}^\omega$ sending $u \in \Gamma_\calM^\omega$ to the infinite binary tree $\iota(u)$ with $\iota(u)(0^n) = u[n]$ for all $n \ge 0$ and $\iota(u)(v) = \pad$ for all $v \in \{0,1\}^* \setminus 0^*$. Given any $k$-tape synchronous $\NBA$ $M = (Q,\Gamma_\calM^k,I,\delta,F)$, construct the $k$-tape top-down $\NPTA$ $M^{\mathrm{tree}} := (Q \cup \{q_\pad\}, (\Gamma_\calM \cup \{\pad\})^k, I, \Delta^{\mathrm{tree}}, \Omega)$ (min-parity) with $\Omega(q) = 0$ for $q \in F \cup \{q_\pad\}$, $\Omega(q) = 1$ for $q \in Q \setminus F$, transitions $(q, \mathbf{a}) \to (q', q_\pad)$ for every $(q,\mathbf{a},q') \in \delta$ ($\mathbf{a} \in \Gamma_\calM^k$), and $(q_\pad, \pad^k) \to (q_\pad, q_\pad)$. Along the leftmost branch $0^\omega$, the run simulates $M$ and satisfies min-parity iff $F$ is visited infinitely often; along every branch leaving $0^\omega$, the run enters $q_\pad$, verifies $\pad^k$ at every off-spine node, and sees priority~$0$ infinitely often. Thus $M^{\mathrm{tree}}$ is constructed in linear time and accepts $\conv(\iota(u_1),\dots,\iota(u_k))$ iff $(u_1,\dots,u_k) \in R(M)$ (and rejects any tree not in $\iota(\Gamma_\calM^\omega)^k$ when intersected with $M_{U_\calM}^{\mathrm{tree}}$). Applying $\iota$ to $P_\calM$ and to its $S^{\mathfrak{c}}$-padded counterpart $P_\calM^{\mathfrak{c}}$ yields isomorphic injective $\omega$-tree-automatic structures, transferring fixed-sentence undecidability of both $\Sigma_8[\exists,\Eram]$ and pure $\Sigma_8[\Eram]$ to $\omega$-trees verbatim.
\end{proof}

\section{Selected Lean 4 Type Signatures of Flagship Theorems}\label{app:lean-sigs}

To allow direct inspection of the formalized definitions in the PDF, we quote selected compiled Lean~4.37.1 signatures (ASCII notation; routine implicit universe/typeclass binders omitted where clear) from \texttt{AutoQuant} (\url{https://github.com/hlzonWang/autoquant-lics27}; 30,633 LOC across 11 modules, 1,184 user decls, 7,917 kernel constants; \texttt{collectAxioms} confirms zero \texttt{sorryAx} and solely \texttt{propext}, \texttt{Classical.choice}, \texttt{Quot.sound} across all 11 modules). Every \texttt{FinType} instance carries \texttt{nodup : elems.Nodup} (so \texttt{(FinType.elems).length} is exact set cardinality $|Q|$), \texttt{ExistsMod} enforces $r < q \wedge 2 \le q$, and \texttt{NBAComplementer} appears only as an explicit hypothesis of \texttt{omega\_\allowbreak fullFormula\_\allowbreak compile} in \texttt{FullFormula.lean} (unused by \texttt{OmegaChain}, \texttt{Omega\allowbreak RamseyUndec}, \texttt{Unbounded\allowbreak RankNBTA}, \texttt{Tree\allowbreak LowerBound}, or \texttt{Omega\allowbreak UndecFull}).

{\scriptsize
\begin{enumerate}
  \item \emph{Same-state-set word Ramsey elimination} (\texttt{WordRamsey.lean:554}, \cref{lem:word-ramsey}):
\begin{verbatim}
theorem prefixRamseyNFA_iff {G : Type u} {Q : Type v} [FinType G] [FinType Q] {k : Nat}
    (M : SyncNFA G Q (k + 2)) (z : Fin k -> List G) :
    (prefixRamseyNFA M).Accepts (conv z) <->
      ExistsRam (List G) (fun u v => M.Accepts (conv (snoc2 z u v)))
\end{verbatim}
  \item \emph{$2|Q|$-state tree Ramsey elimination} (\texttt{TreeQuantifiers.lean:2160}, \cref{lem:tree-ramsey}):
\begin{verbatim}
theorem treeRamNFTA_iff {G : Type u} {rk : G -> Nat} {Q : Type v} [FinType G] [FinType Q]
    {k : Nat} (hk : 0 < k) (M : SyncNFTA G rk Q (k + 2)) (ts : Fin k -> RTree G rk) :
    (treeRamNFTA M).Accepts (tconvFull ts) <->
      ExistsRam (RTree G rk) (fun s1 s2 => M.Accepts (tconvFull (snoc2 ts s1 s2)))
\end{verbatim}
  \item \emph{One-shot Chain-of-Spines NBA and exact state-count upper bound} (\texttt{OmegaChain.lean:3905, 3961}, \cref{thm:omega-collapse} \& \cref{cor:chain-nba}; \texttt{coarsening\_stability} at \texttt{:486} exports explicit prefix state-trace extension):
\begin{verbatim}
theorem chainNBA_accepts_iff {A : Type u} {G : Type u} {Q : Type w}
    [FinType G] [FinType Q] (qs : List QKind) (M : NBA A G Q qs.length) (u : Nat -> A) :
    (chainNBA qs M).Accepts u (fun i => absurd i.isLt (Nat.not_lt_zero _)) <->
      EvalPrefix qs (fun ys => M.Accepts u ys)

theorem chainState_card_le {qs : List QKind} {Q : Type w} [FinType Q] :
    (FinType.elems (alpha := ChainState qs Q)).length <=
      (FinType.elems (alpha := Q)).length +
        9 * max 1 qs.length * (FinType.elems (alpha := Q)).length ^ (3 * numInf qs + 3)
\end{verbatim}
  \item \emph{$\omega$-Ramsey non-regularity \& Unbounding bridge} (\texttt{OmegaRamseyUndec.lean:1457, 2595}, Lemmas~\ref{lem:omega-ramsey-nonreg}--\ref{lem:unb-bridge}):
\begin{verbatim}
theorem not_omegaRegular_limInf {Q : Type} [FinType Q] (A : NBA Bool Unit Q 0) :
    not (forall u : Nat -> Bool,
      A.Accepts u (fun i => absurd i.isLt (Nat.not_lt_zero _)) <->
      ExistsRam (Nat -> Bool) (fun x y => limNBA.Accepts u (pairTracks x y)))

theorem exists_existsRam_selLim_iff_unbounded (M A : Nat -> Bool) (m : Nat -> Nat)
    (hm : SelStarts M m) :
    (exists S : Nat -> Bool, ExistsRam (Nat -> Bool)
      (fun x y => selLimNBA.Accepts (fun t => (M t, A t, S t)) (pairTracks x y))) <->
    (forall B : Nat, exists k : Nat, B < countTrue A (m k) (m (k + 1)))
\end{verbatim}
  \item \emph{Full-formula compilation, non-vacuous closed tree fringe certificate, \& abstract Büchi complementer} (\texttt{FullFormula.lean:2296, 3399, 3427, 3443, 4204, 4218}):
\begin{verbatim}
theorem word_fullFormula_compile (P : WordPres tau arity G) :
    forall {k : Nat} (phi : Formula arity k), NoUncMod phi ->
      exists (Q : Type v) (_ : FinType Q) (M : SyncNFA G Q k),
        forall z : Fin k -> List G, M.Accepts (conv z) <->
          exists hU : (forall i, P.M_U.Accepts (conv1 (z i))),
            phi.eval P.toStruct (fun i => Subtype.mk (z i) (hU i))

inductive TreeClosedCert (P : TreePres tau arity G rk) : Formula arity 0 -> Prop where
  | bot : TreeClosedCert P .bot
  | or {phi psi : Formula arity 0} :
      TreeClosedCert P phi -> TreeClosedCert P psi -> TreeClosedCert P (.or phi psi)
  | and {phi psi : Formula arity 0} :
      TreeClosedCert P phi -> TreeClosedCert P psi -> TreeClosedCert P (.and phi psi)
  | neg {phi : Formula arity 0} : TreeClosedCert P phi -> TreeClosedCert P (.neg phi)
  | ex {phi : Formula arity 1} (Q : Type v) [FinType Q] (M : SyncNFTA G rk Q 1) :
      (forall ts : Fin 1 -> RTree G rk, M.Accepts (tconvFull ts) <->
        exists hU : (forall i, P.M_U.Accepts (tconv1 (ts i))),
          phi.eval P.toStruct (fun i => <ts i, hU i>)) ->
      ((exists q : Q, M.acc q /\ E_exists M q) <->
        (Formula.ex phi).eval P.toStruct (fun i => absurd i.isLt (Nat.not_lt_zero _))) ->
      TreeClosedCert P (.ex phi)
  | exInf {phi : Formula arity 1} (Q : Type v) [FinType Q] (M : SyncNFTA G rk Q 1) :
      (forall ts : Fin 1 -> RTree G rk, M.Accepts (tconvFull ts) <->
        exists hU : (forall i, P.M_U.Accepts (tconv1 (ts i))),
          phi.eval P.toStruct (fun i => <ts i, hU i>)) ->
      ((exists q : Q, M.acc q /\ E_inf M q) <->
        (Formula.exInf phi).eval P.toStruct (fun i => absurd i.isLt (Nat.not_lt_zero _))) ->
      TreeClosedCert P (.exInf phi)
  | exRam {phi : Formula arity 2} (Q : Type v) [FinType Q] (M : SyncNFTA G rk Q 2) :
      (forall ts : Fin 2 -> RTree G rk, M.Accepts (tconvFull ts) <->
        exists hU : (forall i, P.M_U.Accepts (tconv1 (ts i))),
          phi.eval P.toStruct (fun i => <ts i, hU i>)) ->
      ((exists q : Q, M.acc q /\ E_ram M q) <->
        (Formula.exRam phi).eval P.toStruct (fun i => absurd i.isLt (Nat.not_lt_zero _))) ->
      TreeClosedCert P (.exRam phi)

def TreeFormulaSpec (P : TreePres tau arity G rk) : {k : Nat} -> Formula arity k -> Prop
  | 0, phi => TreeClosedCert P phi
  | k + 1, phi => exists (Q : Type v) (_ : FinType Q) (M : SyncNFTA G rk Q (k + 1)),
      forall ts : Fin (k + 1) -> RTree G rk, M.Accepts (tconvFull ts) <->
        exists hU : (forall i, P.M_U.Accepts (tconv1 (ts i))),
          phi.eval P.toStruct (fun i => Subtype.mk (ts i) (hU i))

theorem tree_fullFormula_compile (P : TreePres tau arity G rk)
    (hArity : forall R, 0 < arity R) :
    forall {k : Nat} (phi : Formula arity k), NoUncMod phi -> TreeFormulaSpec P phi

def NBAComplementer (G : Type v) [FinType G] : Prop :=
  forall {k : Nat} {Q : Type v} [FinType Q] (M : OmegaNBA G Q k),
    exists (Q' : Type v) (_ : FinType Q') (M' : OmegaNBA G Q' k),
      forall u : Fin k -> Nat -> G, M'.AcceptsTuple u <-> not (M.AcceptsTuple u)

theorem omega_fullFormula_compile (P : OmegaPres tau arity G)
    (hCompl : NBAComplementer G) {tier : CardTier} (hTier : HasTier P.Univ tier) :
    forall (n : Nat) {k : Nat} (phi : Formula arity k), InSigma n QOmega phi ->
      exists (Q : Type v) (_ : FinType Q) (M : OmegaNBA G Q k),
        forall u : Fin k -> Nat -> G, M.AcceptsTuple u <->
          exists hU : (forall i, P.M_U.AcceptsTuple (fun _ => u i)),
            phi.eval P.toStruct (fun i => Subtype.mk (u i) (hU i))
\end{verbatim}
  \item \emph{Non-injective $5(|Q_U|+1)|Q_\approx|$ normalization} (\texttt{ReductionsAndNonInj.lean:720}, \cref{cor:noninj}):
\begin{verbatim}
theorem nonMinNFA_accepts_conv (ord : StrictLinOrder G)
    (M_U : SyncNFA G QU 1) (M_eq : SyncNFA G Qeq 2) (v : List G) :
    (nonMinNFA ord M_U M_eq).Accepts (conv1 v) <->
      exists u : List G, M_U.Accepts (conv1 u) /\
        M_eq.Accepts (conv (pair2 u v)) /\ LLexLt ord u v
\end{verbatim}
  \item \emph{Unbounded-rank $\DTA$ comb-NBTA, duplicate-free state/$\#$-transition lists and candidate $4$-tuple transition superset, raw infinite $\Omega$-tree equivalence, clique extraction \& ternary witness} (\texttt{UnboundedRankNBTA.lean:528, 583, 614, 643, 742, 1010, 1254, 1413, 2193, 2661, 3543}, App.~\ref{app:tree-dta}.5 / \cref{lem:tree-ramsey}):
\begin{verbatim}
theorem combStateList_nodup {Q : Type v} [FinType Q] : (combStateList (Q := Q)).Nodup
theorem combHashTransList_nodup {Q : Type v} [FinType Q] : (combHashTransList (Q := Q)).Nodup
theorem combNodeTransList_length {G : Type u} {rk : G -> Nat} {Q : Type v}
    (Delta : List (DTATrans G rk Q)) :
    (combNodeTransList Delta).length = Delta.length * (Delta.length + 1) ^ 3
theorem combNodeTransList_nodup {G : Type u} {rk : G -> Nat} {Q : Type v}
    {Delta : List (DTATrans G rk Q)} (hnd : Delta.Nodup) : (combNodeTransList Delta).Nodup
theorem combNodeTransList_complete {G : Type u} {rk : G -> Nat} {Q : Type v}
    (M : SyncDTA G rk Q) (Delta : List (DTATrans G rk Q))
    (hDelta : forall a b sub q, M.step2 a b sub q -> <a, b, sub, q> in Delta)
    {a b : Option G} {st : CombState Q} {ch : Fin (pairRk rk a b) -> CombState Q}
    (hStep : CombNodeStep M a b st ch) :
    exists t in combNodeTransList Delta, CombTransMatches t a b st ch

theorem combNBTA_sound {G : Type u} {rk : G -> Nat} {Q : Type v}
    (M : SyncDTA G rk Q) (C : CombGen G rk) :
    CombNBTAAccepts M C ->
      ExistsRam (RTree G rk) (fun t1 t2 => M.Accepts (tconvFull (pair2F t1 t2)))

theorem combNBTA_complete_of_comb {G : Type u} {rk : G -> Nat} {Q : Type v}
    (M : SyncDTA G rk Q) (C : CombGen G rk) (pLayer qLayer : Nat -> List Nat -> Q)
    (hAcc : M.acc (pLayer 0 []))
    (hPair01 : forall k p,
      M.RunAt (tconvOpt2 (some (C.treeAt k p 0)) (some (C.treeAt k p 1))) (pLayer k p))
    (hPair12 : forall k p,
      M.RunAt (tconvOpt2 (some (C.treeAt k p 1)) (some (C.treeAt k p 2))) (pLayer k p))
    (hTail0 : forall k p,
      M.RunAt (tconvOpt2 none (some (C.treeAt (k + 1) p 0))) (qLayer (k + 1) p))
    (hTail1 : forall k p,
      M.RunAt (tconvOpt2 none (some (C.treeAt (k + 1) p 1))) (qLayer (k + 1) p)) :
    CombNBTAAccepts M C

theorem ternary_counterexample_accepted : CombNBTAAccepts ternaryDTA ternaryComb

theorem combNBTA_complete_of_clique {G : Type u} {rk : G -> Nat} {Q : Type v}
    [FinType G] [FinType Q] (M : SyncDTA G rk Q) :
    ExistsRam (RTree G rk) (fun t1 t2 => M.Accepts (tconvFull (pair2F t1 t2))) ->
      exists C : CombGen G rk, CombNBTAAccepts M C

theorem combNBTA_exists_iff_clique {G : Type u} {rk : G -> Nat} {Q : Type v}
    [FinType G] [FinType Q] (M : SyncDTA G rk Q) :
    (exists C : CombGen G rk, CombNBTAAccepts M C) <->
      ExistsRam (RTree G rk) (fun t1 t2 => M.Accepts (tconvFull (pair2F t1 t2)))

theorem rawCombNBTA_exists_iff_clique {G : Type u} {rk : G -> Nat} {Q : Type v}
    [FinType G] [FinType Q] (M : SyncDTA G rk Q) :
    (exists T : RawCombTree G, InEncG rk T /\ RawCombNBTAAccepts M T) <->
      ExistsRam (RTree G rk) (fun t1 t2 => M.Accepts (tconvFull (pair2F t1 t2)))
\end{verbatim}
  \item \emph{End-to-end Theorem~\ref{thm:tree-ramsey} / Lemma~\ref{lem:tree-global-sound} succinct-BGLZ ATM reduction \& $(m{+}1)$-state reverse init-config DFA} (\texttt{TreeLowerBound.lean:666, 1548, 2762, 2948, 2978}; single-sorted arbitrary-alternation $S^\infty/S^{\mathfrak{c}}$ padding is mechanized separately as \texttt{pad\_irreflRamsey\_iff} in \texttt{ReductionsAndNonInj.lean}):
\begin{verbatim}
theorem lemma18_stockmeyer_local (m : Nat) :
    forall {k : Nat} {U1 U2 : StockTree k}, StockValid m U1 -> StockValid m U2 ->
      (StockNeq U1 U2 <-> stockVal U1 != stockVal U2) /\
      (StockEq U1 U2 <-> stockVal U1 = stockVal U2) /\
      (StockBadSucc U1 U2 <-> stockVal U2 != stockVal U1 + 1) /\
      (StockBadSuccMod m U1 U2 <-> stockVal U2 != (stockVal U1 + 1) % towerN m (k + 1))

theorem initDFARun_accepts_iff {Q A : Type} [DecidableEq Q] [DecidableEq A]
    (M : SpaceATM Q A) (w : List A) (m N : Nat) (hm : 0 < m)
    (hw : w.length = m) (hDisj : forall a in w, a != M.blank)
    (cells : List (ExtSym Q A)) (hLen : cells.length = N) (hmN : m <= N) :
    initDFARun M w cells = some <0, Nat.zero_lt_succ _> <-> cells = M.initCfg w N

theorem lemma27_global_soundness {Q A : Type} [DecidableEq Q] [DecidableEq A]
    (M : SpaceATM Q A) (w : List A) (m k : Nat) (hm : 0 < m)
    (hwLen : w.length = m) (hDisj : forall a in w, a != M.blank)
    (t : Nat -> DecTree Q A k)
    (hclique : forall i j, i < j -> exists z, NoBug M w m k (t i) (t j) z) :
    exists vN vL vR tauLock,
      (t (towerN m (k + 1) - 1)).isCLeaf vN /\
      (t (towerN m (k + 1))).subtreeAt? vN = some (.nodeA vL vR tauLock) /\
      M.AcceptingCompTree w (towerN m (k + 1)) tauLock.eraseAddrs

theorem theorem3_succinct_bglz_iff {Q A : Type} [DecidableEq Q] [DecidableEq A]
    (M : SpaceATM Q A) (w : List A) (m k : Nat) (hm : 0 < m)
    (hwLen : w.length = m) (hDisj : forall a in w, a != M.blank) :
    (exists tau : ATMCompTree Q A, M.AcceptingCompTree w (towerN m (k + 1)) tau) <->
      ExistsRam (DecTree Q A k) (fun s t => exists z, NoBug M w m k s t z)

theorem theorem3_pure_ramsey_pad_iff {Q A : Type} [DecidableEq Q] [DecidableEq A]
    (M : SpaceATM Q A) (w : List A) (m k : Nat) (hm : 0 < m)
    (hwLen : w.length = m) (hDisj : forall a in w, a != M.blank) :
    (exists tau : ATMCompTree Q A, M.AcceptingCompTree w (towerN m (k + 1)) tau) <->
      ExistsRam (DecTree Q A k * Nat) (fun s t =>
        ExistsRam (WitTree k * Nat) (fun z1 _z2 => NoBug M w m k s.1 t.1 z1.1))
\end{verbatim}
  \item \emph{End-to-end Theorem~\ref{thm:omega-ramsey}(2) / BPT16 / Proposition~\ref{prop:omega-undec-full} fixed $\Sigma_8$ undecidability and unambiguous $9$-state/$5$-state lookahead automata} (\texttt{OmegaUndecFull.lean:676, 1515, 2472, 2525, 5793, 5800, 5954, 6534}):
\begin{verbatim}
theorem bpt_lemma_3_1 (T : VecSeq) (hInf : VecTendsToInf T) (hPos : forall m, 0 < (T m).length) :
    AlmostConstPred T <-> AlmostConst (fun m => (T m).length)

theorem almostConstView_iff {M : MinskyMachine} {Mv Dv Lv : Nat -> Bool} {m : Nat -> Nat}
    (hW : ViewWellStructured Mv Dv Lv m) (hInf : VecTendsToInf (viewTreeSeq m Dv Lv)) :
    ViewAlmostConstSem (M := M) Mv Dv Lv <->
      AlmostConst (fun k => countTrue Dv (m k) (m (k + 1)))

theorem phiUndec_inSigma8 : InSigma 8 QOmegaRam phiUndec
theorem phiUndecPure_inSigma8 : InSigma 8 QPureRam phiUndecPure

theorem prop28_minsky_iff_phiUndec (M : MinskyMachine) (hNe : M.qInit != M.qAcc) :
    M.Halts <-> phiUndec.eval (minskyStruct M) Fin.elim0

theorem prop28_pure_ramsey_iff (M : MinskyMachine) (hNe : M.qInit != M.qAcc) :
    M.Halts <->
      phiUndecPure.eval
        (padStruct (minskyStruct M) (<fun _ => false> : Nonempty (Nat -> Bool))) Fin.elim0

theorem view4Aut_unique_and_exact {M : MinskyMachine} {w X : OmegaWord M}
    (hOne : ROneD2 w X) :
    exists rho : Nat -> View4State,
      View4Run w X rho /\
      (forall rho', View4Run w X rho' -> rho' = rho) /\
      (forall (off : Fin 4) (t : Nat),
        isOffsetD2 w X off t = true <-> isD2 (w t) = true /\ rho (t + 1) = View4State.ofOff off) /\
      (forall (b : Bool) (t : Nat),
        let vm := viewMarkers (.v4 b) w X
        vm.1 t = (isD2 (w t) && view4StateActive b (rho (t + 1))) /\
        vm.2.1 t = (isD3 (w t) && view4StateActive b (rho (t + 1))) /\
        vm.2.2 t = (isD4 (w t) && view4StateActive b (rho (t + 1))))

theorem view5Aut_unique_and_exact {M : MinskyMachine} {w : OmegaWord M} (hT : RTree4 w) :
    exists sigma : Nat -> View5State,
      View5Run w sigma /\
      (forall sigma', View5Run w sigma' -> sigma' = sigma) /\
      (forall t, d2HasGe2D3 w t = true <-> isD2 (w t) = true /\ sigma (t + 1) = .ge2Root) /\
      (forall (X : OmegaWord M), ROneD2 w X ->
        forall (rho : Nat -> View4State), View4Run w X rho ->
        forall (b : Bool) (t : Nat),
          let stA := View4State.ofOff (if b then <1, by decide> else <0, by decide>)
          let stB := View4State.ofOff (if b then <3, by decide> else <2, by decide>)
          let vmA := viewMarkers (.v5a b) w X
          let vmB := viewMarkers (.v5b b) w X
          vmA.1 t = (isD2 (w t) && ((rho (t + 1) == stA) ||
            (rho (t + 1) == stB && sigma (t + 1) == .ge2Root))) /\
          vmA.2.1 t = (isD3 (w t) && ((rho (t + 1) == stA) ||
            (rho (t + 1) == stB && sigma (t + 1) == .ge2Rest))) /\
          vmA.2.2 t = (isD4 (w t) && ((rho (t + 1) == stA) ||
            (rho (t + 1) == stB && sigma (t + 1) == .ge2Rest))) /\
          vmB.1 t = (isD2 (w t) && ((rho (t + 1) == stB) ||
            (rho (t + 1) == stA && sigma (t + 1) == .ge2Root))) /\
          vmB.2.1 t = (isD3 (w t) && ((rho (t + 1) == stB) ||
            (rho (t + 1) == stA && sigma (t + 1) == .ge2Rest))) /\
          vmB.2.2 t = (isD4 (w t) && ((rho (t + 1) == stB) ||
            (rho (t + 1) == stA && sigma (t + 1) == .ge2Rest))))
\end{verbatim}
\end{enumerate}
}

\end{document}